\documentclass[12pt, a4paper]{article}
\usepackage{graphicx} 
\usepackage{mymacros}
\usepackage{tcolorbox}

\usepackage{hyperref}
 \hypersetup{
    colorlinks=true,
    linkcolor=blue,
    citecolor=blue,
    urlcolor=blue
}

\providecommand{\secref}[1]{Section \ref{#1}}
\providecommand{\figref}[1]{Fig. \ref{#1}}

\newcommand{\D}{\mathcal D_N}
\newcommand{\F}{\mathcal F}
\newcommand{\Igl}{\mathcal I^{\mathrm{glue}}}
\newcommand{\Ahat}{\widehat{\mathcal A}}
\newcommand{\Pq}{P_q}
\providecommand{\dd}{\mathrm d}
\newcommand{\e}{\mathrm e}
\newcommand{\crosses}{\pitchfork}
\providecommand{\ket}[1]{\lvert #1\rangle}
\providecommand{\bra}[1]{\langle #1\rvert}
\title{The Baker--Coon--Romans amplitude from double-scaled SYK}
\author{Nava Gaddam,}
\author{Shradha Ramakrishnan}
\emailAdd{n.k.gaddam@uu.nl}
\emailAdd{s.ramakrishnan@uu.nl}
\affiliation{Institute for Theoretical Physics and Center for Extreme Matter and Emergent Phenomena, Utrecht University, 3508 TD Utrecht, The Netherlands.}

\abstract{
The Baker--Coon--Romans (BCR) amplitudes deform the tree amplitudes of the open string: the gaps between the masses of the resonances form a geometric sequence with ratio $Q > 1$, while dual resonance and factorisation hold for any number of particles. No worldsheet theory is known for them. We show that every BCR amplitude that is known to factorise is an observable of the double-scaled SYK model: the $N$-point amplitudes with $Q > 1$ and the four-point amplitude with $0 < Q < 1$. The averaged trace of $N$ operators that prepare coherent states of chords, which are end-of-the-world branes in the gravitational description, is a sum over chord diagrams. Once the chords between neighbouring operators are factored out, this sum is the $N$-point amplitude with $Q = 1/q$, where $q$ is the weight of a crossing of two chords. A planar channel is the set of chords between two of the operators, the integer that the amplitude assigns to it is their number, and two channels that cannot appear in the same tree diagram are two sets of chords that cross. A single Hamiltonian suffices at four and five points, and several SYK operators with correlated couplings give the amplitude for every $N$. Poles arise when the number of chords in a channel grows without bound, and at the level $r$ at most $r$ chords cross the channel, which makes the residue a polynomial. For $q \rightarrow 0$ we recover the tree amplitudes of a scalar field theory. At $q = 1$, where the model reduces to JT gravity, the four- and five-point amplitudes of the string are integrals of brane wavefunctions over the density of states. The four-point amplitude with $0 < Q < 1$ is a trace with two further operators. The amplitudes are not unitary as scattering amplitudes, but they arise as traces in a unitary quantum mechanics and not from a scattering process.
}

\begin{document}

\maketitle

\section{Introduction}\label{sec:intro}

The Veneziano amplitude has poles in two channels, but the two sets of poles are not independent contributions: the sum over the resonances exchanged in one channel already reproduces the poles of the other. With the Koba--Nielsen formula this dual resonance extends to any number of particles. Two planar channels then have poles at the same time only if they can be propagators of one planar tree, and on each pole the amplitude factorises into amplitudes with fewer particles. The physical theory behind this function is the open string, whose worldsheet produces the amplitude and accounts for these properties. A second function with the same properties at every multiplicity has been known since 1970. It is the Baker--Coon--Romans (BCR) amplitude, in which the masses of the resonances are not equally spaced but have gaps that grow geometrically. No corresponding worldsheet theory is known for it.

A question of the same kind is open in the double-scaled Sachdev--Ye--Kitaev (SYK) model. In this model the averaged moments of the Hamiltonian are sums over chord diagrams, in which every crossing of two chords costs a factor $q$. The model has a gravitational description in two dimensions, in which the number of chords is the length of the Einstein--Rosen bridge, and a coherent superposition of states with different numbers of chords is the boundary state of an end-of-the-world brane. The trace with $N$ such superpositions inserted is known exactly, as a sum over one non-negative integer for every pair of insertions. As a function of the sources of the insertions it has singularities, and neither their meaning nor a bulk description of the trace is known.

In this paper we show that these questions answer each other. The sum over the chords between $N$ coherent insertions is the BCR amplitude, with the parameter $Q$ of the amplitude equal to $1/q$. A planar channel corresponds to the set of chords that join two given insertions, and the integer that the amplitude assigns to the channel is the number of those chords. Two channels that cannot be propagators of the same tree correspond to two sets of chords that cross, and the factor by which the amplitude suppresses such a pair of channels is the weight of the crossings. A pole in a channel arises from configurations in which the number of chords in the corresponding set grows without bound. Each of these chords is crossed by every chord of a crossing set, so that such configurations are suppressed unless only a few chords cross: none at the lowest pole, where the amplitude factorises, and at most $r$ at the $r$-th pole above it. Chords between neighbouring insertions cross nothing and factor out, and they take the place of the external particles. The amplitude is an averaged trace in a quantum mechanics with a Hermitian Hamiltonian, and not a scattering process. This is how a function that is not unitary as an amplitude can still be a physical observable in a unitary theory.

The two questions come from bodies of literature that have developed independently of each other and have had almost no contact. We therefore review both in some detail, the dual resonance models and their deformation in \secref{sec:introamp} and the chord diagrams of the double-scaled SYK model in \secref{sec:introsyk}, before we summarise our results and their implications in \secref{sec:introresults}.

\subsection{Dual resonance and its deformation}\label{sec:introamp}

Dual resonance models have their origin in the scattering of hadrons. At low energies hadronic amplitudes are dominated by resonances, while at high energies and fixed momentum transfer they are described by the exchange of Regge trajectories in the crossed channel. An analysis of pion--nucleon scattering with finite-energy sum rules showed that these are not two contributions to be added, because the resonances, averaged over the energy, already account for the Regge exchange \cite{Dolen:1967jr}. The Veneziano amplitude is a function in which this property, called duality, holds exactly \cite{Veneziano:1968yb}. For a linear trajectory $\alpha$ it is built from the Euler beta function $B\left(-\alpha\left(s\right), -\alpha\left(t\right)\right)$, which can be written as a sum over its poles in $s$ alone. The residue of each pole is a polynomial in $t$, and the poles in $t$ arise from the divergence of the sum. The polynomial at the $n$-th pole has degree $n$, so that the states at the $n$-th mass level have spins up to $n$.

Amplitudes for more than four particles test whether these resonances can interact consistently with each other. The residue of a pole of the four-point amplitude contains only the couplings of a resonance to two external particles. A coupling of two resonances to an external particle first appears at five points, where the amplitude can be evaluated on two poles at once \cite{Bardakci:1968rse, Bardakci:1969ue}. The Koba--Nielsen formula gives the amplitude for any number $N$ of particles in a fixed cyclic order \cite{Chan:1969ex, Koba:1969rw}. Its poles are in the planar channels, each of which is the invariant mass of a set of consecutive particles. If the particles are drawn as the sides of a polygon, a planar channel is a diagonal. The amplitude has poles in two channels at the same time only if their diagonals do not cross, which is the case precisely when the two channels can be propagators of the same planar tree diagram. On a pole, the residue is a sum over the states at that mass level of products of two amplitudes with fewer particles, and the same states appear in every channel \cite{Bardakci:1969asw, Fubini:1969qb}. This is the property of factorisation, from which the spectrum of the model can be read off. The number of states at a given level grows rapidly with the level, and it increases further if terms with the same poles and a subleading behaviour at high energy, known as satellites, are added to the amplitude \cite{Gross:1969db}. Some of the states have negative norm. They decouple from the amplitudes if the intercept of the trajectory is one and the dimension of spacetime is at most 26 \cite{Brower:1972wj, Goddard:1972iy}. The spectrum and all of these properties were later understood to be those of a relativistic open string \cite{Cappelli:2012cto}.

It is natural to ask how much of this structure depends on the trajectories being linear. The Veneziano amplitude can be written as an infinite product. Crossing symmetry, the absence of singularities other than poles and the requirement of polynomial residues do not determine this product uniquely, and they also allow a one-parameter family of amplitudes with non-linear trajectories \cite{Coon:1969yw}. Trajectories of the same kind were found independently from a restriction on the powers of $t$ that appear in the residues \cite{Cremmer:1971yf}. The condition that an amplitude vanishes when the momentum of an external pion goes to zero, which in the Veneziano model relates the trajectories connected by the emission of a pion, can be imposed for these trajectories as well \cite{Ademollo:1969nx, Coon:1969oil}. In the convention of \cite{Geiser:2023qqq}, which we follow, the masses of the resonances are
\begin{equation}\label{eqn:introspectrum}
    m^2_n ~ = ~ m^2_0 + \mu^2\,\dfrac{Q^n - 1}{Q - 1} \, , \qquad m^2_{n+1} - m^2_n ~ = ~ \mu^2\,Q^n \, , \qquad n ~ = ~ 0, 1, 2, \ldots \, ,
\end{equation}
where $Q > 0$ is the parameter of the family, and the states at the level $n$ again have spins up to $n$. At $Q = 1$ the masses are equally spaced and the amplitude is that of Veneziano. For $Q \neq 1$ the gaps form a geometric sequence, and the spin grows logarithmically with the squared mass. This four-point amplitude is known as the Coon amplitude.

The two ranges of the parameter have different properties and were studied for different reasons \cite{Baker:1970vxk}. For $Q > 1$ the masses grow without bound, and the amplitude has an extension to any number of particles \cite{Baker:1970vxk}. Up to a factor that does not depend on the kinematics, the $N$-point amplitude is the sum
\begin{equation}\label{eqn:introbcr}
    \sum_{\{n_I\geq 0\}}\;\prod_{I}\dfrac{a^{n_I}_I}{\left(Q^{-1} ; Q^{-1}\right)_{n_I}}\;\prod_{\{I, J\}} Q^{-n_I n_J} \, , \qquad a_I ~ = ~ 1 + \left(Q - 1\right)\dfrac{s_I - m^2_0}{\mu^2} \, ,
\end{equation}
in the form given in \cite{Geiser:2023qqq}. Here $I$ runs over the planar channels and $s_I$ is the invariant mass squared of the channel $I$, the second product runs over the pairs of channels whose diagonals cross, and $\left(x ; x\right)_n = \left(1 - x\right)\cdots\left(1 - x^n\right)$. The sum thus contains one non-negative integer for each planar channel, and a pair of channels that cannot be propagators of the same tree diagram is suppressed by a factor that depends on the product of the two integers. The poles are at $a_I = Q^r$, which are the masses \eqref{eqn:introspectrum}, and the suppression ensures that two such channels do not have poles at the same time. The amplitudes factorise on their poles. This was shown with an operator formalism in which the oscillators of the dual resonance model are replaced by oscillators with a deformed commutation relation, and from which the states and their vertices were obtained \cite{Coon:1972te, Yu:1972fz, Baker:1972zv}. Rules for loop diagrams were proposed as well \cite{Baker:1971jr}. The amplitudes are, however, not those of a unitary theory. Unitarity requires that the residue of each pole, expanded in partial waves, has non-negative coefficients, and for $Q > 1$ some of the coefficients are negative \cite{Geiser:2022icl}. The behaviour at high energy and fixed angle is also unlike that of the string. The Veneziano amplitude falls off exponentially in this regime, whereas for $Q > 1$ one finds that $\log\left|A_4\right|$ grows as $\log^2\left(s/\mu^2\right)/\log Q$ away from the poles and zeros \cite{Cheung:2024uhn}.

For $0 < Q < 1$ the gaps decrease, and the infinitely many poles accumulate below the finite value $m^2_\ast = m^2_0 + \mu^2/\left(1 - Q\right)$. This range was first used to describe elastic proton--proton scattering at large angles, where an amplitude with a linear trajectory falls too steeply with the energy \cite{Coon:1972qz}, and the accumulation of poles was interpreted as a threshold for the production of constituents \cite{Baker:1976en, GonzalezMestres:1975ord}. In this range the four-point amplitude is not an infinite product alone. It contains a further factor, which is needed for the residues to be polynomials and which is not meromorphic: it has a branch cut that starts at $m^2_\ast$ \cite{Coon:1972qz, Geiser:2022icl}. The more recent interest in this range is due to unitarity. The partial-wave coefficients of the residues at the poles are positive in a part of the space of parameters \cite{Coon:1974iu, Fairlie:1994ad, Figueroa:2022onw, Chakravarty:2022vrp, Bhardwaj:2022lbz}. Unitarity requires the same of the discontinuity across the cut, and this fails in a small region above the threshold for a wide range of $Q$ \cite{Jepsen:2023sia}. An amplitude for more than four particles is not known in this range. An integral that was proposed for it reproduces the four-point amplitude, but its analytic continuation and its discontinuity at the threshold were left undetermined \cite{GonzalezMestres:1975ord}. The continuation of the sum \eqref{eqn:introbcr} to $0 < Q < 1$ does not give an amplitude either. At five points it is finite at the lowest pole of one of the five channels, where factorisation requires a pole whose residue is the four-point amplitude \cite{Geiser:2023qqq}.

Since the Veneziano amplitude is the amplitude of a string, several attempts have been made to obtain the Coon and BCR amplitudes from a modification of the string. The $N$-point amplitude was in fact found a second time in this way, as a deformation of the Veneziano model \cite{Romans:1988qs, Romans:1989di}, which is the origin of its name. Deformations of the conformal Ward identities of the worldsheet and of the oscillator algebra were proposed \cite{Bernard:1989jq, Chaichian:1992hr}, and more recently the four-point amplitude was reproduced from vertex operators with a $Q$-deformed integral \cite{Li:2023hce}. On the other hand, a study of worldsheet correlators with a deformed symmetry found that the correlators that would be needed for the amplitude do not satisfy the Ward identities of that symmetry \cite{Bhardwaj:2023eus}. A worldsheet theory has since been constructed for a different family of generalised Veneziano amplitudes, whose extensions to more than four particles cannot be made fully crossing symmetric \cite{Komatsu:2025onf}. A worldsheet theory of the BCR amplitude has not been found.

The Coon and BCR amplitudes have also played a role in the recent effort to determine which assumptions single out the string amplitudes. If an amplitude has only poles, is unitary and has a controlled behaviour in the Regge limit, its leading trajectory must become linear at large masses \cite{Caron-Huot:2016icg}. The argument assumes that a finite interval of masses contains finitely many resonances, which is not the case for the accumulating spectrum at $0 < Q < 1$. At four points the conditions of dual resonance leave a great deal of freedom. There are amplitudes that satisfy them with modified masses or couplings \cite{Cheung:2022mkw, Cheung:2023adk}, and even with an almost arbitrary spectrum \cite{Cheung:2023uwn}. Much of this freedom disappears once the amplitudes with more particles are required to factorise. For the simplest amplitude with a prescribed spectrum, the couplings determined from the six-point amplitude are inconsistent with those determined at lower points \cite{Arkani-Hamed:2023jwn}, and unitarity of the amplitudes with more particles excludes the simplest satellite \cite{Basile:2026gnd}. The spectrum \eqref{eqn:introspectrum} can also be derived rather than assumed. In the Veneziano amplitude the residues of all poles from the $k$-th on vanish at a particular value of the momentum transfer. If this property is imposed together with crossing symmetry and a decaying behaviour in the Regge limit, the masses have to be of the form \eqref{eqn:introspectrum}, and positivity of the residues then requires $Q = 1$ \cite{Cheung:2024uhn}. If instead the zeros of the residues are placed where the Coon amplitude has them, the Coon and BCR amplitudes at four and five points follow \cite{Cheung:2025tbr}. The string amplitudes for any number of particles have also been derived from two different sets of assumptions on the spectrum, the residues and the behaviour at high energy \cite{Cao:2026ytl, Remmen:2026zmd}.

Finally, three results bear on the dynamics that could underlie these amplitudes. An accumulation of poles below a threshold, together with scattering at high energy that is harder than that of a string in flat space, occurs for open strings that end on a D-brane in anti-de Sitter space, although the states of highest spin have a different spectrum from that of the Coon amplitude \cite{Maldacena:2022ckr}. In the limit $Q \rightarrow \infty$ with $\mu^2/Q$ fixed, the BCR amplitudes become the tree amplitudes of a field theory, that of a scalar field in the adjoint representation of a global symmetry group with single-trace interactions of all orders \cite{Geiser:2023qqq}. And the four-point amplitude is reproduced by a half-index of a supersymmetric gauge theory in three dimensions, in which the crossing symmetry of the amplitude is mirror symmetry \cite{Ambrosino:2026ddt}. None of these is a system whose observables are the BCR amplitudes for general $Q$ and $N$. The amplitude with $Q > 1$ has the structure of the string amplitudes at every multiplicity, but it is not unitary, and it is not known what it describes.

\subsection{Chord diagrams and the double-scaled SYK model}\label{sec:introsyk}

From here on we write $q = 1/Q$, with $0 < q < 1$.

The SYK model is a quantum mechanical model of $M$ Majorana fermions. Its Hamiltonian is a sum over all products of $p$ of the fermions, with independent Gaussian random coefficients \cite{Sachdev:1992fk, Kitaev}. Since the average of a product of Gaussian coefficients is a sum over the ways of pairing them, the averaged moments $\mathbb{E}\operatorname{tr} H^{2k}$ are sums over the pairings of the $2k$ factors of $H$. A pairing can be drawn as a set of chords between $2k$ points on a circle. To evaluate its contribution the paired terms have to be brought next to each other, and two products of $p$ fermions commute up to a sign that depends on the number of fermions they have in common. In the double-scaled limit, in which $M$ and $p$ go to infinity with $\lambda = 2p^2/M$ fixed, the average of this sign is $q = \e^{-\lambda}$, and one such factor appears for every crossing of two chords \cite{Cotler:2016fpe, Berkooz:2018qkz, Berkooz:2018jqr, Lin:2022rbf}. The moments are therefore
\begin{equation}\label{eqn:intromoments}
    \lim_{\mathrm{DS}}\,\mathbb{E}\operatorname{tr} H^{2k} ~ = ~ \sum_{\pi}\,q^{\operatorname{cr}\left(\pi\right)} \, , \qquad q ~ = ~ \e^{-\lambda} \, ,
\end{equation}
where $\pi$ runs over the pairings and $\operatorname{cr}\left(\pi\right)$ is the number of crossings in the chord diagram of $\pi$.

This sum over chord diagrams is older than the SYK model, and it is not special to fermions. It goes back to a question in nuclear physics. The density of states of a random matrix is a semicircle, whereas shell-model Hamiltonians with two-body forces have a density of states that is nearly Gaussian \cite{French:1970ztu, Bohigas:1971vpj}, and for a random interaction among $k$ out of $m$ particles the density changes from one to the other as $k$ increases \cite{Mon:1975kf}. In terms of chord diagrams, all diagrams contribute equally if two terms of the Hamiltonian typically commute, which gives the moments of a Gaussian, and only the diagrams without crossings contribute if they do not, which gives those of a semicircle. For interactions among $p$ out of $M$ spins the transition takes place at $p \sim \sqrt{M}$, where every crossing has a fixed weight between zero and one \cite{Erdos:2014zgc}. The density of states is then the measure with respect to which the continuous $q$-Hermite polynomials are orthogonal, and \eqref{eqn:intromoments} is a known result on its moments \cite{ISMAIL1987379}. The same weights describe $p$-spin models \cite{Erdos:2014zgc, Berkooz:2018qkz}, a particle on a hypercube with a random magnetic flux through each face \cite{Parisi:1994jg}, and ensembles of random interactions among bosons or fermions \cite{Tall:2026trg}. In non-commutative probability they define the $q$-Gaussian random variables. The moments \eqref{eqn:intromoments} are the vacuum expectation values of the powers of $a + a^\dagger$ for an oscillator with $a\,a^\dagger - q\,a^\dagger a = 1$ \cite{Bozejko:1996yv, BS91}, and such variables arise, as in the central limit theorem, from sums of variables that pairwise commute or anticommute at random \cite{Sp92}. This oscillator is the one on which the operator formalism of the BCR amplitude is built \cite{Coon:1972te}, and its coherent states, which we use below, were constructed shortly afterwards \cite{Arik:1973vg}.

The renewed interest in the SYK model is due to its relation with gravity. At low energies the model is governed by the Schwarzian action, which also describes Jackiw--Teitelboim (JT) gravity in a nearly anti-de Sitter spacetime in two dimensions \cite{Kitaev, Maldacena:2016hyu, Maldacena:2016upp}. This description is limited to low energies, and the double-scaled limit is of interest because in it the model can be solved at all energies \cite{Berkooz:2024lgq}. The solution uses a transfer matrix. If the circle of a chord diagram is cut open and its points are read in order, the only information that has to be carried from one point to the next is the number $n$ of open chords, those of which one end has been passed and the other has not. The moments are then $\bra{0} T^{k}\ket{0}$, where $T = a + a^\dagger$ acts on the states $\ket{n}$ with $n$ open chords by opening a chord or closing one \cite{Berkooz:2018qkz, Berkooz:2018jqr}. Other operators of the model are included in the same way. A random operator that is a sum of products of $p_A$ fermions is represented by a chord of its own. It crosses a chord of the Hamiltonian with the weight $q^{\Delta_A}$, where $\Delta_A = p_A/p$, and the chord of a second such operator with the weight $q^{\Delta_A\Delta_B}$. With these rules the correlation functions of such operators are obtained exactly, and as $q \rightarrow 1$ at low energies they reduce to those of the Schwarzian theory \cite{Berkooz:2018jqr}.

The states $\ket{n}$ have a direct meaning in the gravitational description. Cutting a chord diagram along a line defines a state of two copies of the system, and the state $\ket{0}$ without chords is the maximally entangled state of the two copies. In the bulk the two copies are the two boundaries of a spacetime with an Einstein--Rosen bridge, the operator $T$ is the Hamiltonian, and $\lambda n$ is the length of the bridge, which therefore takes discrete values \cite{Berkooz:2018qkz, Lin:2022rbf}. As $\lambda \rightarrow 0$ at low energies the length becomes continuous and $T$ becomes the Hamiltonian of the Liouville quantum mechanics that describes JT gravity. In the same limit the length is the Krylov complexity of the state \cite{Rabinovici:2023yex}. Several further results support this picture. When chords of other operators are present, the Hamiltonians of the two sides and the chord number generate an algebra that contains a quantum group \cite{Lin:2023trc}, and the operators that act on one side form a von Neumann algebra of type II$_1$ \cite{Xu:2024hoc}. A dilaton gravity in two dimensions with a sine potential has $T$ as its Hamiltonian when it is quantised canonically \cite{Blommaert:2024ymv}. It has also been proposed that at infinite temperature the model describes de Sitter space rather than anti-de Sitter space \cite{Susskind:2022bia, Narovlansky:2023lfz}.

For this paper we need operators that insert a definite number of chords. A power $H^n$ in the trace does not do this, because its $n$ factors can also be paired among themselves. Subtracting these pairings defines a polynomial $P_n\left(H\right)$ of degree $n$, which satisfies $P_n\left(T\right)\ket{0} = \ket{n}$ and can be regarded as the operator that inserts exactly $n$ chords. These polynomials appear in the literature in several ways. They are the powers of the Hamiltonian orthogonalised with respect to the state $\ket{0}$ \cite{Lin:2022rbf, Rabinovici:2023yex}, the normal-ordered powers in the type II$_1$ algebra \cite{Xu:2024hoc}, and the Wick products of $q$-Gaussian variables, which are the $q$-Hermite polynomials up to a rescaling \cite{Bozejko:1996yv, Tall:2026trg}. The double-scaled SYK model is also related to the Schur half-index of a four-dimensional supersymmetric gauge theory with the gauge group $SU(2)$. In this relation the Hamiltonian is a Wilson line and the $P_n$ generate the states with $n$ chords \cite{Gaiotto:2024kze}, and the analogous rules for chords are known for $SU(N)$, although a corresponding model of the SYK type is not \cite{Lewis:2025qjq}. In the bulk, the overlap of $\ket{n}$ with the thermal state is the Hartle--Hawking wavefunction of a bridge of fixed length \cite{Okuyama:2022szh}.

The trace of a product of several of these polynomials is given by the chord diagrams in which no chord has both ends in the same factor \cite{Effros:2003js}. Such diagrams can be organised by the number $m_{ij}$ of chords that run between the factors $i$ and $j$. Two of these sets of chords cross if the four factors alternate around the circle, and then every chord of one set crosses every chord of the other. The sum over all diagrams with given numbers $m_{ij}$ can be carried out, which gives a closed formula for the trace as a sum over the $m_{ij}$ \cite{ISMAIL1987379}. Sums of the same form appear when the thermal circle of the model is divided into segments \cite{Berkooz:2024ofm}, in the moments of a Hamiltonian perturbed by a fixed matrix \cite{Wu:2023kin}, and in Schur half-indices with several line operators \cite{Berkooz:2025ydg}.

The insertions that we use are not the $P_n$ themselves but coherent sums of them, which we denote by $\mathcal{B}_z\left(H\right)$. The sum runs over $n$ with fixed coefficients and the weight $z^n$, and we call the parameter $z$ the source. Acting on $\ket{0}$, such a sum produces an eigenstate of the annihilation operator $a$, that is, a coherent state of the deformed oscillator. In the gravitational description it is the boundary state of an end-of-the-world brane, a boundary of the spacetime on which the bridge can end, and $z$ determines the tension of the brane \cite{Okuyama:2023byh}. The same state is found in sine-dilaton gravity with a brane \cite{Blommaert:2025avl}. Traces with one and with two branes are well understood. They correspond to known families of orthogonal polynomials, and the trace with two branes is also the normalisation of the stationary state of the asymmetric exclusion process with open boundaries \cite{Okuyama:2023byh, Watanabe:2025rwp}. Up to four parameters of this kind also arise from gauge theories with matter \cite{Berkooz:2025ydg} and from deformations of the SYK Hamiltonian \cite{Aguilar-Gutierrez:2026nmd}.

With a single Hamiltonian all chords are of one kind. Chords of different kinds arise if several SYK Hamiltonians, built from the same fermions with independent couplings, are inserted in the trace. A chord can then only join two insertions of the same Hamiltonian, while every crossing still has the weight $q$ \cite{Berkooz:2018jqr, Pluma:2019pnc}. For linear combinations of such Hamiltonians, a chord between two insertions is weighted by the scalar product of the two vectors of coefficients \cite{Bozejko:1996yv}. If the Hamiltonians have different values of $p$ the weights of the crossings differ as well \cite{Berkooz:2024ofm}. Much less is known about the transfer matrix when there are many kinds of chords \cite{Berkooz:2024lgq}.

The object of this paper is the trace of $N$ coherent insertions. When the closed formula for the trace of a product of the $P_n$ is summed with the weights of the coherent sums, the numbers $m_{ij}$ become independent of each other, and one finds \cite{ISMAIL1987379}
\begin{equation}\label{eqn:introcoh}
    \lim_{\mathrm{DS}}\,\mathbb{E}\operatorname{tr}\left[\mathcal{B}_{z_1}\left(H\right)\cdots\mathcal{B}_{z_N}\left(H\right)\right] ~ = ~ \sum_{\{m_{ij}\geq 0\}}\;q^{\,\sum_{i<k<j<l} m_{ij} m_{kl}}\;\prod_{i<j}\dfrac{\left(z_i z_j\right)^{m_{ij}}}{\left(q ; q\right)_{m_{ij}}} \, ,
\end{equation}
with $\left(q ; q\right)_m = \left(1 - q\right)\cdots\left(1 - q^m\right)$. There is one non-negative integer for every pair of insertions, and the power of $q$ counts the crossings. For $N = 4$ the sum is the Askey--Wilson integral, which is a ratio of infinite products, and for $N = 5$ it reduces to a single basic hypergeometric series. For larger $N$ no closed form is known \cite{ISMAIL1987379}. As a physical quantity this function has not been studied. A bulk description is not known even for three and four brane parameters \cite{Aguilar-Gutierrez:2026nmd}, and the singularities of the function in its sources have not been interpreted.

\subsection{Results and implications}\label{sec:introresults}

The sums \eqref{eqn:introbcr} and \eqref{eqn:introcoh} have the same form, and our main result is that they are the same function. More precisely, for every known tree amplitude of this family we find a trace in the double-scaled SYK model that is equal to it. These are the $N$-point amplitudes with $Q > 1$, for every $N$, and the four-point amplitude with $0 < Q < 1$. The continuation of the $N$-point formula to $0 < Q < 1$ is not among them, since at five points it lacks the poles of one channel \cite{Geiser:2023qqq}.

\emph{The amplitude from a single Hamiltonian.} Place the $N$ insertions at the vertices of a polygon. The chords between two insertions $i$ and $j$ that are not neighbours run along the diagonal $\left(i, j\right)$, which is a planar channel of an amplitude whose external particles are the sides of the polygon. With this identification the integer $m_{ij}$ in \eqref{eqn:introcoh} is the integer $n_I$ of the channel in \eqref{eqn:introbcr}, the product $z_i z_j$ is the channel variable $a_I$, and two sets of chords cross exactly when the two channels cannot be propagators of the same tree diagram. The chords between neighbouring insertions run along the sides of the polygon. They cross no other chords, so that their sums factor out of \eqref{eqn:introcoh}, and what remains is the BCR amplitude with $Q = 1/q$, \eqref{eqn:ident}. Because the coherent states are known explicitly in the basis in which the Hamiltonian is diagonal, the same amplitude is also a single integral over the energy of a product of $N$ brane wavefunctions, \eqref{eqn:spectral}.

\emph{Independent channel variables.} With a single Hamiltonian the channel variables are the products $z_i z_j$ of $N$ sources, whereas the amplitude depends on $N\left(N-3\right)/2$ independent variables, one for each planar channel. For $N = 4$ and $N = 5$ the sources are sufficient, in the sense that every value of the channel variables can be reached. From $N = 6$ on a single Hamiltonian is not sufficient. The reason is that the sources only record how many chords end on each insertion, and not which insertions a chord joins, so that configurations which the amplitude distinguishes enter the trace with the same weight. To obtain the amplitude for all values of its variables we replace the single Hamiltonian by $N$ SYK operators on the same fermions whose random couplings are correlated. If the correlations are given by the scalar products $v_i\cdot v_j$ of $N$ unit vectors, a chord between the insertions $i$ and $j$ acquires the factor $v_i\cdot v_j$, and the channel variables become independent. If, in addition, the vectors of neighbouring insertions are orthogonal, there are no chords between neighbours, and the trace is the BCR amplitude at every $N$ with nothing removed, \eqref{eqn:gramBCR}. The cyclic order of the particles in the amplitude is the order of the operators in the trace.

\emph{Poles, levels and factorisation.} The identification gives a simple picture of the singularities of the amplitude. Consider one channel with the variable $a$, and suppose that $K$ chords cross it. Each chord of the channel then crosses these $K$ chords, so that the sum over the number of chords in the channel is a series in $a\,q^K$. This series has poles where $a\,q^K$ is one of $1, Q, Q^2, \ldots$, and therefore the pole of the amplitude at $a = Q^r$ only receives contributions from configurations with $K \leq r$. The poles are at the masses \eqref{eqn:introspectrum}, and the ratio $Q$ of successive gaps in the spectrum is the inverse of the weight of a crossing. Since a configuration with $K$ crossing chords contains $K$ powers of the variables of the crossing channels, the coefficient of the pole at the level $r$ is a polynomial of degree $r$ in these variables, \eqref{eqn:polecoef}. This is the property that limits the spins at the level $r$ to at most $r$. At the lowest pole no chord crosses the channel. The chord diagram then falls into two parts, one on each side of the diagonal, and the coefficient of the pole is the product of the amplitudes of the two smaller polygons, \eqref{eqn:factor}. The sides of the polygon behave like a channel on which the diagram has been cut in this way. The chords along a side contribute the same function, with poles at the same positions, and the amplitude is the coefficient of the lowest pole of the trace in each of the $N$ sides, \eqref{eqn:amputate}. In this sense the chords between neighbouring insertions represent the external particles. At five points all but one of the sums can be carried out. The result is a product of two four-point amplitudes and a basic hypergeometric series, \eqref{eqn:five}, which is the five-point formula of Romans \cite{Romans:1988qs, Romans:1989di, Geiser:2023qqq}. It can be written in five equivalent ways, one for each channel, and their equality, which is not obvious from the formula, is manifest in the sum over chords.

\emph{The limit $q \rightarrow 0$.} In this limit a crossing has no weight, and only the chord diagrams without crossings contribute. For the SYK model this is the limit in which the moments of the Hamiltonian become those of a random matrix. For the amplitude it is the limit $Q \rightarrow \infty$, and the sum over the sets of diagonals that do not cross is the sum over the planar tree diagrams of the scalar field theory of \cite{Geiser:2023qqq}. In this way we recover the amplitudes of that theory for every $N$, \eqref{eqn:fieldtheory}.

\emph{The four-point amplitude with $0 < Q < 1$.} In this range the four-point amplitude is given by the same function of two variables as for $Q > 1$, but with the Coon parameter equal to the weight of a crossing, $Q = q$, instead of its inverse, with the channel variables replaced by their inverses, and multiplied by the factor that is not meromorphic, \eqref{eqn:lessF}. This factor has a meaning in terms of chords as well. It is the weight of the crossing of two additional chords, which belong to two further operators inserted in the trace, and the numbers of fermions in these two operators take the role of the two kinematic invariants, \eqref{eqn:mattertrace}.

These results have three implications that we would like to emphasise. The first concerns unitarity. The BCR amplitude with $Q > 1$ is not a unitary scattering amplitude, since some of the partial-wave coefficients of its residues are negative \cite{Geiser:2022icl}. The double-scaled SYK model, on the other hand, is an ensemble of quantum mechanical systems with Hermitian Hamiltonians. There is no contradiction, because the amplitude does not arise as a scattering amplitude of the model. It is the trace of a product of operators, and its poles are singularities in the sources of these operators. The energy of the model is integrated over and plays no role in the kinematics of the amplitude.

The second concerns the string. As $Q \rightarrow 1$ the Coon amplitude becomes the Veneziano amplitude, and in the same limit, at low energies, the double-scaled SYK model reduces to JT gravity. Together with our identification this means that the Veneziano amplitude is, up to a normalisation, the limit $q \rightarrow 1$ of the trace with four coherent insertions. We show that at $q = 1$ the Veneziano amplitude and the five-point amplitude of Bardak\c{c}{\i} and Ruegg are integrals over the density of states of JT gravity of a product of four or five brane wavefunctions \cite{Gao:2021uro, Okuyama:2023byh}, divided by one gamma function for each external particle, \eqref{eqn:jtfour} and \eqref{eqn:jtfive}. At four points this is a classical integral due to Wilson \cite{Wilson}. The deformation that takes the string amplitudes to the BCR amplitudes is therefore the one that takes JT gravity to the double-scaled SYK model. We should add that at five points we have not shown that the limit can be exchanged with the sum, and that the limit of the $N$-point amplitude is treated separately \cite{GS2027}.

The third concerns the bulk. With a single Hamiltonian the trace is a well-defined quantity in the Hilbert space of the gravitational theory, the energy integral of a product of $N$ brane wavefunctions, \eqref{eqn:bulk}. It is not yet a gravitational path integral. For that one needs a rule for joining the $N$ branes in the bulk that explains the cyclic order of the amplitude, and a bulk interpretation of the correlations $v_i\cdot v_j$ between the operators, and we have neither. Two further questions remain open. One is whether there is an amplitude for more than four particles with $0 < Q < 1$, and what takes the place of the additional factor there. The other is whether the relation of the four-point amplitude to a supersymmetric half-index \cite{Ambrosino:2026ddt} is connected with the relation of the double-scaled SYK model to Schur half-indices \cite{Gaiotto:2024kze}.

\paragraph{Organisation of the paper.} In \secref{sec:syk}, we review the chord diagrams of the model and the polynomials of the Hamiltonian that fix the number of chords. In \secref{sec:count}, we organise the traces of these polynomials by the number of chords between each pair of intervals. We derive the BCR amplitude from a single Hamiltonian in \secref{sec:bcr}, and obtain all the channel variables from several SYK operators in \secref{sec:probe}. In \secref{sec:poles}, we study the poles of the amplitude, its factorisation and the five-point case. In \secref{sec:physical}, we discuss unitarity, the four-point amplitude with $0 < Q < 1$ and the bulk. In \secref{sec:limitingregimes}, we take the limits $q \rightarrow 0$ and $q \rightarrow 1$, which give a scalar field theory and the amplitudes of the string. We conclude with some pressing questions for the future in \secref{sec:outlook}.

\section{The double-scaled SYK model and chord diagrams}\label{sec:syk}
We begin by recalling how the averaged moments of the SYK Hamiltonian become sums over chord diagrams in the double-scaled limit \cite{Berkooz:2018jqr, Berkooz:2024lgq}. We then construct the polynomials of the Hamiltonian that fix the number of chords ending on an interval, and compute the averaged trace of a product of them.

The SYK model is a quantum mechanics of $M$ Majorana fermions $\psi_a$, with $\{\psi_a, \psi_b\} = 2\delta_{ab}$, in which every set of $p$ fermions interacts through a random coupling \cite{Sachdev:1992fk, Kitaev, Maldacena:2016hyu}. We write $M$ for the number of fermions and $p$ for the number in one interaction, and take both to be even. The letter $N$ is reserved for the number of intervals introduced in \secref{sec:count}. For an increasing $p$-tuple $I = \left(i_1, \ldots, i_p\right)$ of fermion labels we define
\begin{equation}\label{eqn:syk}
    \Gamma_I ~ \coloneqq ~ i^{p/2}\,\psi_{i_1}\cdots\psi_{i_p} \, , \qquad H ~ \coloneqq ~ \sum_{I} J_I\,\Gamma_I \, , \qquad \mathbb{E}\left[J_I J_K\right] ~ = ~ \binom{M}{p}^{-1}\delta_{IK} \, .
\end{equation}
The sum runs over all $\binom{M}{p}$ index sets $I$. The couplings $J_I$ are independent real Gaussian variables of zero mean, and $\mathbb{E}$ denotes the average over them.

The phase in $\Gamma_I$ is chosen such that $\Gamma_I$ is Hermitian and squares to one. Reversing the order of $p$ anticommuting fermions gives the sign $(-1)^{p(p-1)/2}$. Therefore
\begin{equation}
    \Gamma^\dagger_I ~ = ~ (-i)^{p/2}\,\psi_{i_p}\cdots\psi_{i_1} ~ = ~ (-1)^{p^2/2}\,\Gamma_I \, , \qquad \Gamma^2_I ~ = ~ i^{p}\,(-1)^{p(p-1)/2} ~ = ~ (-1)^{p^2/2} \, ,
\end{equation}
and $p^2/2$ is even for even $p$. Since the couplings are real, $H$ is Hermitian for every choice of them.

We write $\operatorname{tr}$ for the trace over the Hilbert space of the fermions, normalised such that $\operatorname{tr} 1 = 1$. With \eqref{eqn:syk},
\begin{equation}
    \mathbb{E}\operatorname{tr} H^2 ~ = ~ \sum_{I} \mathbb{E}\big[J^2_I\big]\,\operatorname{tr}\Gamma^2_I ~ = ~ 1 \, ,
\end{equation}
which fixes the unit of energy. The usual model has $p = 4$. Here we let $p$ grow with $M$, in which case the averaged moments $\mathbb{E}\operatorname{tr} H^k$ can be computed exactly. They are the coefficients in the expansion of the averaged partition function $\mathbb{E}\operatorname{tr}\e^{-\beta H}$ in powers of $\beta$. We will need traces of products of polynomials of $H$, for which the moments suffice.

\subsection{Moments and chord diagrams}\label{sec:moments}
As mentioned in the introduction, one of the remarkable features of the double-scaled SYK (DSSYK) model is that its disorder-averaged observables admit a description in terms of chord diagrams. The microscopic fermionic degrees of freedom are replaced by a combinatorial problem, in which the contribution of a diagram is determined by the number of intersections between its chords. The combinatorial formulation admits an equivalent operator description in terms of an auxiliary Hilbert space, whose states are labelled by the number of open chords. To understand how this combinatorial description emerges from the microscopic theory, we consider the disorder-averaged moments of the SYK Hamiltonian. These moments encode the spectral properties of the model and provide a natural starting point for computing observables. We now compute the averaged moments in three steps.

First, we average over the couplings. Expanding each factor of $H$ with \eqref{eqn:syk},
\begin{equation}
    \mathbb{E}\operatorname{tr} H^{k} ~ = ~ \sum_{I_1, \ldots, I_{k}} \mathbb{E}\left[J_{I_1}\cdots J_{I_{k}}\right]\,\operatorname{tr}\left(\Gamma_{I_1}\cdots\Gamma_{I_{k}}\right) \, .
\end{equation}
The couplings are Gaussian with zero mean. The average therefore vanishes for odd $k$, and for even $k$ Wick's theorem writes it as a sum over the ways of dividing the positions $1, \ldots, k$ into pairs. We call such a division a pairing and denote it by $\pi$. For $2k$ positions,
\begin{equation}
    \mathbb{E}\left[J_{I_1}\cdots J_{I_{2k}}\right] ~ = ~ \sum_{\pi}\,\prod_{\{r, s\}\in\pi}\mathbb{E}\left[J_{I_r}J_{I_s}\right] ~ = ~ \binom{M}{p}^{-k}\,\sum_{\pi}\,\prod_{\{r, s\}\in\pi}\delta_{I_r I_s} \, .
\end{equation}
Each pair sets two index sets equal, so that
\begin{equation}\label{eqn:wick}
    \mathbb{E}\operatorname{tr} H^{2k} ~ = ~ \sum_{\pi}\;\binom{M}{p}^{-k}\sum_{\substack{I_1, \ldots, I_{2k} \\ I_r = I_s \text{ for } \{r, s\}\in\pi}} \operatorname{tr}\left(\Gamma_{I_1}\cdots\Gamma_{I_{2k}}\right) \, .
\end{equation}
For each pairing, the inner sum with its normalisation is an average over $k$ index sets, one for each pair, drawn independently and uniformly from the $\binom{M}{p}$ possible sets.

Second, we evaluate the trace for a given pairing and given index sets. The trace is cyclic, so we place the $2k$ positions on a circle, in the order in which they appear in the product, and join the two positions of each pair by a chord. This is a chord diagram. Two chords cross if their endpoints alternate around the circle. We write $\operatorname{cr}\left(\pi\right)$ for the number of pairs of chords of $\pi$ that cross. To evaluate the trace we need the sign from exchanging two factors. Each of the $p$ fermions in $\Gamma_K$ anticommutes with each of the $p$ fermions in $\Gamma_I$, unless the two are the same fermion, in which case they commute. If $I$ and $K$ have $s = \left|I\cap K\right|$ fermions in common,
\begin{equation}\label{eqn:commute}
    \Gamma_I\,\Gamma_K ~ = ~ (-1)^{p^2 - s}\,\Gamma_K\,\Gamma_I ~ = ~ (-1)^{\left|I\cap K\right|}\,\Gamma_K\,\Gamma_I
\end{equation}
for even $p$. Now take a pair $\{r, s\}$ of $\pi$ and move the factor at the position $s$ through the product until it stands next to the factor at the position $r$. It is exchanged once with every factor between the two positions. A chord with both endpoints between $r$ and $s$ is passed twice, and gives no sign. A chord with one endpoint between them is passed once, and these are the chords that cross the chord $\{r, s\}$. The two equal factors then stand next to each other and square to one. Removing them leaves a product with $k - 1$ pairs, in which the remaining chords cross each other as before. Repeating this for all pairs, every pair of crossing chords contributes one sign \eqref{eqn:commute}, and
\begin{equation}\label{eqn:tracesign}
    \operatorname{tr}\left(\Gamma_{I_1}\cdots\Gamma_{I_{2k}}\right) ~ = ~ \prod_{\substack{\text{pairs of chords } c, c' \\ \text{that cross}}} (-1)^{\left|I_c\cap I_{c'}\right|} \, ,
\end{equation}
where $I_c$ is the index set of the chord $c$. For four positions there are three pairings. The patterns $\Gamma_I\Gamma_I\Gamma_K\Gamma_K$ and $\Gamma_I\Gamma_K\Gamma_K\Gamma_I$ have no crossing and trace one. The alternating pattern $\Gamma_I\Gamma_K\Gamma_I\Gamma_K$ has one crossing and trace $(-1)^{\left|I\cap K\right|}$.

\begin{figure}[h!]
\centering
\begin{tikzpicture}[scale=0.93, line cap=round, font=\small]
  \begin{scope}[shift={(3.9,0)}]
    \draw[gray] (143:1.35) arc (143:-203:1.35);
    \draw[gray, semithick, densely dashed] (150:0.95) -- (150:1.75);
    \draw[thick] (120:1.35) -- (-60:1.35) (60:1.35) -- (180:1.35) (0:1.35) -- (-120:1.35);
    \foreach \i in {1,...,6}{
      \fill (180-60*\i:1.35) circle (1.5pt);
      \node at (180-60*\i:1.68) {$\i$};
    }
    \foreach \p in {120,-60} \fill[red!65!black] (\p:0.675) circle (2pt);
    \node[red!65!black] at (-0.03,0.50) {$q$};
    \node[red!65!black] at (0.03,-0.50) {$q$};
  \end{scope}
  \node at (3.9,-2.2) {(a)};
  \begin{scope}[shift={(6.75,-0.6)}, x=1.15cm, y=0.72cm]
    \draw[gray] (0.4,0) -- (6.6,0);
    \draw[gray, semithick, densely dashed] (0.4,-0.55) -- (0.4,0.55) (6.6,-0.55) -- (6.6,0.55);
    \draw[thick] (1,0) arc (180:0:1.5) (2,0) arc (180:0:2) (3,0) arc (180:0:1);
    \foreach \i/\s in {1/1, 2/2, 3/3, 4/1, 5/3, 6/2}{
      \fill (\i,0) circle (1.5pt);
      \node at (\i,-0.5) {$\i$};
      \node at (\i,-1.45) {$\Gamma_{I_{\s}}$};
    }
    \node[anchor=east] at (0.72,-1.45) {$\operatorname{tr}\big($};
    \node[anchor=west] at (6.3,-1.45) {$\big)$};
    \foreach \x/\cnt in {0.7/0, 1.5/1, 2.5/2, 3.5/3, 4.5/2, 5.5/1, 6.3/0} \node[gray] at (\x,0.33) {$\cnt$};
    \fill[red!65!black] (2.667,1.491) circle (2pt) (3.667,0.943) circle (2pt);
    \node[red!65!black] at (2.42,1.93) {$q$};
    \node[red!65!black] at (3.667,1.42) {$q$};
  \end{scope}
  \node at (10.78,-2.2) {(b)};
  \foreach \g/\ia/\ib/\ja/\jb/\ka/\kb [count=\n] in {
      0/1/2/3/4/5/6, 0/1/2/3/6/4/5, 0/1/4/2/3/5/6, 0/1/6/2/3/4/5, 0/1/6/2/5/3/4,
      1/1/2/3/5/4/6, 1/1/3/2/4/5/6, 1/1/3/2/6/4/5, 1/1/5/2/3/4/6, 1/1/5/2/6/3/4, 1/1/6/2/4/3/5,
      2/1/3/2/5/4/6, 2/1/4/2/6/3/5, 2/1/5/2/4/3/6,
      3/1/4/2/5/3/6}{
    \begin{scope}[shift={({0.96*\n + 0.45*\g},-3.75)}]
      \draw[gray!60] (0,0) circle (0.4);
      \draw[semithick] (180-60*\ia:0.4) -- (180-60*\ib:0.4) (180-60*\ja:0.4) -- (180-60*\jb:0.4) (180-60*\ka:0.4) -- (180-60*\kb:0.4);
      \foreach \p in {0,60,...,300} \fill (\p:0.4) circle (0.9pt);
    \end{scope}
  }
  \foreach \xl/\xr/\term in {0.56/5.20/5, 5.81/11.41/6q, 12.02/14.74/3q^2, 15.35/16.15/q^3}{
    \draw[gray] (\xl,-4.32) -- (\xl,-4.42) -- (\xr,-4.42) -- (\xr,-4.32);
    \node at ({(\xl+\xr)/2},-4.78) {$\term$};
  }
  \foreach \x in {5.505, 11.715, 15.045} \node at (\x,-4.78) {$+$};
  \node at (8.36,-5.45) {(c)};
\end{tikzpicture}
\caption{Chord diagrams for the sixth moment. (a) The six factors of $H$ in $\operatorname{tr} H^6$ are six positions on a circle, numbered clockwise, and the pairing $\{1, 4\}$, $\{2, 6\}$, $\{3, 5\}$ is drawn as three chords. The chord $\{1, 4\}$ crosses the other two, which do not cross each other, so that $\operatorname{cr}\left(\pi\right) = 2$. Each crossing carries a factor $q$. (b) The same diagram, with the circle cut at the dashed mark between the positions $6$ and $1$. The positions stand in the order of the factors in the trace, and each chord joins two equal factors. The grey number in each gap is the number of chords that are open there. By \eqref{eqn:tracesign} this trace is $(-1)^{\left|I_1\cap I_2\right| + \left|I_1\cap I_3\right|}$, and its average in the double-scaled limit is $q^2$. (c) All fifteen pairings of six positions, arranged by the number of crossings. Five have no crossing, six have one, three have two, and in the last one the three chords cross each other. By \eqref{eqn:moments} the sixth moment is $5 + 6q + 3q^2 + q^3$.}
\label{fig:chords}
\end{figure}
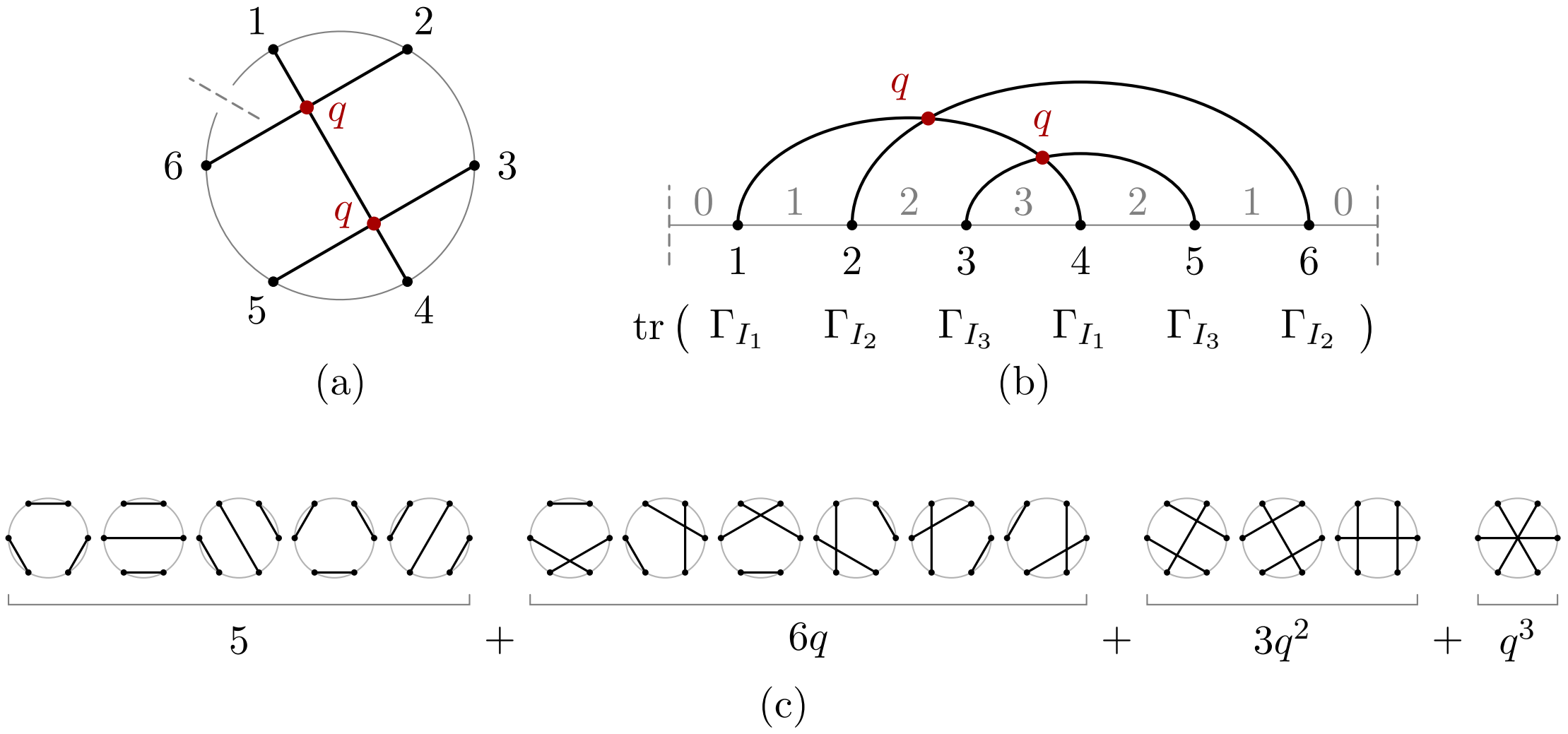

Third, we take the double-scaled limit \cite{Cotler:2016fpe, Berkooz:2018qkz, Berkooz:2018jqr},
\begin{equation}\label{eqn:DS}
    M \, , ~ p ~ \rightarrow ~ \infty \qquad \text{with} \qquad \lambda ~ \coloneqq ~ \dfrac{2p^2}{M} \qquad \text{fixed} \, ,
\end{equation}
which we denote by $\lim_{\mathrm{DS}}$. Let $s$ be the number of fermions common to two index sets that are drawn independently and uniformly. The number of ordered $h$-tuples of distinct fermions of the first set is $p\left(p-1\right)\cdots\left(p-h+1\right)$, and the probability that a given $h$-tuple lies in the second set is $p\left(p-1\right)\cdots\left(p-h+1\right)/M\left(M-1\right)\cdots\left(M-h+1\right)$. The $h$-th factorial moment of $s$ is their product,
\begin{equation}
    \mathbb{E}\big[s\left(s-1\right)\cdots\left(s-h+1\right)\big] ~ = ~ \dfrac{\big[p\left(p-1\right)\cdots\left(p-h+1\right)\big]^2}{M\left(M-1\right)\cdots\left(M-h+1\right)} ~ \longrightarrow ~ \left(\dfrac{\lambda}{2}\right)^{h} \, .
\end{equation}
These are the factorial moments of a Poisson variable of mean $\lambda/2$. The average of the sign in \eqref{eqn:commute} is therefore
\begin{equation}\label{eqn:crossweight}
    q ~ \coloneqq ~ \lim_{\mathrm{DS}}\,\mathbb{E}\left[(-1)^{s}\right] ~ = ~ \sum_{s \geq 0} (-1)^{s}\,\e^{-\lambda/2}\,\dfrac{\left(\lambda/2\right)^{s}}{s!} ~ = ~ \e^{-\lambda} \, ,
\end{equation}
so that $0 < q < 1$. For a fixed number of index sets, the numbers of fermions common to different pairs of sets become independent Poisson variables in the limit, because the expected number of fermions common to three sets is $p^3/M^2$, which tends to zero \cite{Berkooz:2018jqr, Berkooz:2024lgq}. The average of the product of signs \eqref{eqn:tracesign} is then a factor $q$ for each crossing, and \eqref{eqn:wick} becomes
\begin{equation}\label{eqn:moments}
    \lim_{\mathrm{DS}}\,\mathbb{E}\operatorname{tr} H^{2k} ~ = ~ \sum_{\pi}\, q^{\operatorname{cr}\left(\pi\right)} \, ,
\end{equation}
where the sum runs over all pairings of $2k$ positions. The odd moments vanish. The fourth moment, for example, is $2 + q$. The pairings that contribute to the sixth moment are shown in \figref{fig:chords}.

\subsection{The transfer operator}\label{sec:transfer}

The sum \eqref{eqn:moments} can be built up one position at a time. Cut the circle at a point between two positions, and read the positions in order, starting from the cut. At each position a chord either opens or closes. Suppose that $n$ chords are open. If the next position opens a chord, there are $n + 1$ open chords. If it closes one of the $n$ open chords, the weight depends on which one. We assign each crossing to the step at which the first of the two crossing chords closes. A chord that closes crosses exactly those open chords that were opened after it. Closing the chord that was opened last therefore costs no crossing, closing the one before it costs one, and so on. The total weight for closing a chord is
\begin{equation}\label{eqn:qnumber}
    [n]_q ~ \coloneqq ~ 1 + q + \cdots + q^{n-1} ~ = ~ \dfrac{1 - q^n}{1 - q} \, , \qquad [0]_q ~ = ~ 0 \, .
\end{equation}
Only the number of open chords has to be kept. Let $\ket{n}$, with $n = 0, 1, 2, \ldots$, be a basis of states labelled by this number, and define
\begin{equation}\label{eqn:transfer}
    a^\dagger\ket{n} ~ = ~ \ket{n+1} \, , \qquad a\ket{n} ~ = ~ [n]_q\,\ket{n-1} \, , \qquad T ~ \coloneqq ~ a + a^\dagger \, .
\end{equation}
The operator $T$ adds one position. We use the inner product in which $a^\dagger$ is the adjoint of $a$ and $\langle 0 | 0 \rangle = 1$. Then $\langle n+1 | n+1 \rangle = \bra{n} a\,a^\dagger\ket{n} = [n+1]_q\,\langle n | n \rangle$, so that
\begin{equation}\label{eqn:norm}
    \langle m | n \rangle ~ = ~ \delta_{mn}\,[n]_q! \, , \qquad [n]_q! ~ \coloneqq ~ \prod_{k=1}^{n}[k]_q \, , \qquad [0]_q! ~ = ~ 1 \, .
\end{equation}
These are the chord-number states of \cite{Berkooz:2018jqr, Lin:2022rbf}, in the normalisation in which adding a chord has unit coefficient. A diagram starts and ends with no open chord at the cut, and therefore
\begin{equation}\label{eqn:transfermoments}
    \lim_{\mathrm{DS}}\,\mathbb{E}\operatorname{tr} H^{k} ~ = ~ \bra{0} T^{k}\ket{0} \, , \qquad \text{and} \qquad \lim_{\mathrm{DS}}\,\mathbb{E}\operatorname{tr} f\left(H\right) ~ = ~ \bra{0} f\left(T\right)\ket{0}
\end{equation}
for any polynomial $f$, by linearity. The Hamiltonian $H$ acts on the fermions and $T$ acts on the chord states. These are different spaces, and \eqref{eqn:transfermoments} states which of their matrix elements agree.

\subsection{Wick polynomials and their products}\label{sec:wickpoly}
So far we cut the circle open into a single long interval to study the chord diagrams and crossing rules. Partitioning the circle into several intervals allows for the definition of a more interesting set of operators. These are operators that create a prescribed number of chord endpoints within each interval. For the number of chords that leave an interval to be fixed, contractions within the same interval have to be excluded. As we show below, this is naturally achieved through a suitable polynomial basis of the SYK Hamiltonian. 

A product of $n$ consecutive factors of $H$ does not produce $n$ chords that leave the product, because its positions can also be paired among themselves. In terms of the transfer operator, $T^2\ket{0} = \ket{2} + \ket{0}$: two positions either open two chords, or open and close one. To prepare the state $\ket{n}$ we define the polynomials
\begin{equation}\label{eqn:block}
    P_0\left(t\right) ~ = ~ 1 \, , \qquad P_1\left(t\right) ~ = ~ t \, , \qquad P_{n+1}\left(t\right) ~ = ~ t\,P_n\left(t\right) - [n]_q\,P_{n-1}\left(t\right) \, .
\end{equation}
By \eqref{eqn:transfer}, $T\ket{n} = \ket{n+1} + [n]_q\ket{n-1}$, and induction on $n$ gives
\begin{equation}\label{eqn:blockstate}
    P_n\left(T\right)\ket{0} ~ = ~ \ket{n} \, .
\end{equation}
The first two non-trivial polynomials are $P_2\left(t\right) = t^2 - 1$ and $P_3\left(t\right) = t^3 - \left(2 + q\right)t$. In $P_2\left(H\right) = H^2 - 1$ the subtraction removes the pairing of the two positions with each other. In $P_3\left(H\right)$ it removes the three ways of pairing two of the three positions, of which the pairing of the first with the third is crossed by the chord from the second and has the weight $q$. We call $P_n\left(H\right)$ a Wick polynomial \cite{Bozejko:1996yv, Xu:2024hoc, Tall:2026trg}. The $P_n$ are the continuous $q$-Hermite polynomials in a rescaled variable, as we show in \secref{sec:spectral}. With \eqref{eqn:transfermoments}, \eqref{eqn:blockstate} and \eqref{eqn:norm},
\begin{equation}\label{eqn:orthogonality}
    \lim_{\mathrm{DS}}\,\mathbb{E}\operatorname{tr}\big[P_m\left(H\right)P_n\left(H\right)\big] ~ = ~ \langle m | n \rangle ~ = ~ \delta_{mn}\,[n]_q! \, .
\end{equation}

\paragraph{Products of Wick polynomials.} We now compute the averaged trace of a product of $N$ Wick polynomials. Place $n_1 + \cdots + n_N$ positions on the circle, in $N$ consecutive blocks of sizes $n_1, \ldots, n_N$. The result is
\begin{equation}\label{eqn:bridge}
    \lim_{\mathrm{DS}}\,\mathbb{E}\operatorname{tr}\left[P_{n_1}\left(H\right)\cdots P_{n_N}\left(H\right)\right] ~ = ~ \sum_{\substack{\pi \\ \text{no pair inside a block}}} q^{\operatorname{cr}\left(\pi\right)} \, ,
\end{equation}
where the sum runs over the pairings of the positions in which the two positions of every pair lie in different blocks. It is the $q$-analogue of Wick's theorem for products of normal-ordered operators, and is known from the combinatorics of the $q$-Hermite polynomials \cite{Effros:2003js, ISMAIL1987379}. We give a direct proof here.

We write $\mathcal{L}\left(n_1, \ldots, n_N\right)$ for the left-hand side of \eqref{eqn:bridge} and $\mathcal{R}\left(n_1, \ldots, n_N\right)$ for its right-hand side. If all blocks have size one, $P_1\left(H\right) = H$, no pair can lie inside a block, and $\mathcal{L} = \mathcal{R}$ by \eqref{eqn:moments}. A block of size zero is absent on both sides. We show that the two sides obey the same recursion in the size of any one block.

For the left-hand side, \eqref{eqn:block} gives $P_{n+1}\left(H\right) = P_n\left(H\right)H - [n]_q\,P_{n-1}\left(H\right)$, and therefore
\begin{equation}\label{eqn:recursion}
    \mathcal{L}\left(\ldots, n+1, \ldots\right) ~ = ~ \mathcal{L}\left(\ldots, n, 1, \ldots\right) - [n]_q\,\mathcal{L}\left(\ldots, n-1, \ldots\right) \, ,
\end{equation}
where $n, 1$ stands for a block of size $n$ followed by a block of size one, and the other blocks are the same in all three terms.

For the right-hand side, consider the pairings counted by $\mathcal{R}\left(\ldots, n, 1, \ldots\right)$, and call the position in the block of size one the single position. There are two kinds of pairings. In the first kind, the single position is not paired with any of the $n$ positions of the block next to it. Merging the single position into that block gives a block of size $n + 1$ without internal pairs, and every pairing of the blocks $\left(\ldots, n+1, \ldots\right)$ without internal pairs arises in this way. The crossings are not changed. These pairings sum to $\mathcal{R}\left(\ldots, n+1, \ldots\right)$. In the second kind, the single position is paired with a position of the block, say with the $k$-th position counted from the single position, where $1 \leq k \leq n$. The $k - 1$ positions between the two all belong to the block. Their partners lie outside the block and are different from the single position, so each of their chords crosses this pair exactly once. No other chord crosses it, because no other chord has an endpoint between its two positions. Removing the pair leaves a pairing counted by $\mathcal{R}\left(\ldots, n-1, \ldots\right)$, with $k - 1$ fewer crossings, and every such pairing arises once for each $k$. The pairings of the second kind therefore sum to $\left(1 + q + \cdots + q^{n-1}\right)\mathcal{R}\left(\ldots, n-1, \ldots\right)$. Together,
\begin{equation}
    \mathcal{R}\left(\ldots, n, 1, \ldots\right) ~ = ~ \mathcal{R}\left(\ldots, n+1, \ldots\right) + [n]_q\,\mathcal{R}\left(\ldots, n-1, \ldots\right) \, ,
\end{equation}
which is the recursion \eqref{eqn:recursion}. It expresses a block of size $n + 1 \geq 2$ through smaller blocks, and each use lowers $\sum_i n^2_i$. Applying it repeatedly reduces every block to size one, where the two sides agree. This proves \eqref{eqn:bridge}.

As an example, for two blocks of size two the left-hand side is $\lim_{\mathrm{DS}}\mathbb{E}\operatorname{tr}\left(H^2 - 1\right)^2 = \left(2 + q\right) - 2 + 1 = 1 + q$ by \eqref{eqn:moments}. On the right-hand side there are two pairings of two blocks of two positions without internal pairs, one without a crossing and one with a single crossing.

The $N$ factors in \eqref{eqn:bridge} define $N$ consecutive intervals of the circle of a single averaged trace. In the language of chord states, each factor $P_{n_i}(H)$ prepares the state $\ket{n_i}$, and the trace glues the $N$ states
together. While the chord number $n_i$ specifies the number of endpoints within the $i$-th interval, it does not resolve the connectivity between the different intervals. A more refined description is therefore required to keep track of the number of chords connecting each pair of intervals. In the following section, we develop such a description and derive the corresponding gluing.

\section{Chords between intervals}\label{sec:count}
The natural generalisation to an arbitrary number of intervals requires distinguishing not only the number of chords ending on each interval, but also the intervals that they connect. We introduce a set of pairwise multiplicities that encodes this connectivity and organise the chord diagram expansion in terms of these variables. This allows us to separate the contributions arising from the microscopic arrangements of endpoints from those determined entirely by the connectivity between intervals. In this section we develop this further in three steps. We organise the sum \eqref{eqn:bridge} by the number of chords between each pair of intervals. Then, we carry out the sum over all pairings with given numbers in closed form. Finally, we sum over the numbers of chords that end on each interval with the weights of a coherent state in that interval.

\subsection{Multiplicities}\label{sec:mult}

Divide the circle into $N$ intervals $A_1, \ldots, A_N$, numbered clockwise. On the interval $A_i$ there are $n_i$ positions, which we call its endpoints, and we consider the pairings in which every chord joins two different intervals. Let $m_{ij} = m_{ji}$ be the number of chords between $A_i$ and $A_j$. We call the set of these chords the bundle $ij$, and $m_{ij}$ its multiplicity. The multiplicities obey
\begin{equation}\label{eqn:flux}
    m_{ii} ~ = ~ 0 \, , \qquad n_i ~ = ~ \sum_{j \neq i} m_{ij} \, , \qquad \sum_{i} n_i ~ = ~ 2\sum_{i<j} m_{ij} \, .
\end{equation}
For $N = 2$ there is one bundle, and $m_{12} = n_1 = n_2$. For $N = 3$ the multiplicities are fixed by the $n_i$. Solving \eqref{eqn:flux} gives $m_{12} = \left(n_1 + n_2 - n_3\right)/2$ and its cyclic images, which requires that $n_1 + n_2 + n_3$ is even and that no $n_i$ exceeds the sum of the other two. From $N = 4$ on, several sets of multiplicities are compatible with the same $n_i$. For $N = 4$ and $n_i = 1$ there are three: $m_{12} = m_{34} = 1$, or $m_{14} = m_{23} = 1$, or $m_{13} = m_{24} = 1$. They are the three pairings of four positions.

\subsection{Crossings}\label{sec:crossings}

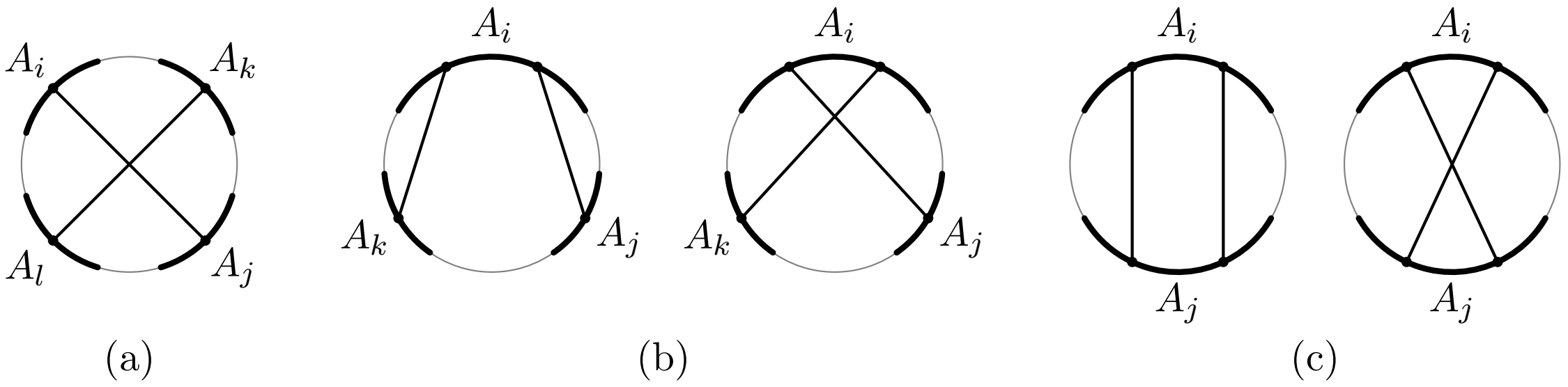
\begin{figure}[h!]
\centering
\begin{tikzpicture}[scale=0.93, line cap=round, font=\small]
  \begin{scope}
    \draw[gray] (0,0) circle (1.1);
    \foreach \c/\lab in {135/i, 45/k, -45/j, -135/l}{
      \draw[line width=1.6pt] (\c+28:1.1) arc (\c+28:\c-28:1.1);
      \node at (\c:1.5) {$A_{\lab}$};
    }
    \draw[thick] (135:1.1) -- (-45:1.1);
    \draw[thick] (45:1.1) -- (-135:1.1);
    \foreach \p in {135,45,-45,-135} \fill (\p:1.1) circle (1.5pt);
    \node at (0,-2.0) {(a)};
  \end{scope}
  \begin{scope}[xshift=3.7cm]
    \draw[gray] (0,0) circle (1.1);
    \draw[line width=1.6pt] (150:1.1) arc (150:30:1.1);
    \draw[line width=1.6pt] (-5:1.1) arc (-5:-55:1.1);
    \draw[line width=1.6pt] (235:1.1) arc (235:185:1.1);
    \node at (90:1.42) {$A_i$};
    \node at (-30:1.5) {$A_j$};
    \node at (210:1.5) {$A_k$};
    \draw[thick] (115:1.1) -- (210:1.1);
    \draw[thick] (65:1.1) -- (-30:1.1);
    \foreach \p in {115,65,-30,210} \fill (\p:1.1) circle (1.5pt);
  \end{scope}
  \begin{scope}[xshift=7.2cm]
    \draw[gray] (0,0) circle (1.1);
    \draw[line width=1.6pt] (150:1.1) arc (150:30:1.1);
    \draw[line width=1.6pt] (-5:1.1) arc (-5:-55:1.1);
    \draw[line width=1.6pt] (235:1.1) arc (235:185:1.1);
    \node at (90:1.42) {$A_i$};
    \node at (-30:1.5) {$A_j$};
    \node at (210:1.5) {$A_k$};
    \draw[thick] (115:1.1) -- (-30:1.1);
    \draw[thick] (65:1.1) -- (210:1.1);
    \foreach \p in {115,65,-30,210} \fill (\p:1.1) circle (1.5pt);
  \end{scope}
  \node at (5.45,-2.0) {(b)};
  \begin{scope}[xshift=10.7cm]
    \draw[gray] (0,0) circle (1.1);
    \draw[line width=1.6pt] (150:1.1) arc (150:30:1.1);
    \draw[line width=1.6pt] (-30:1.1) arc (-30:-150:1.1);
    \node at (90:1.42) {$A_i$};
    \node at (-90:1.42) {$A_j$};
    \draw[thick] (115:1.1) -- (-115:1.1);
    \draw[thick] (65:1.1) -- (-65:1.1);
    \foreach \p in {115,65,-65,-115} \fill (\p:1.1) circle (1.5pt);
  \end{scope}
  \begin{scope}[xshift=13.5cm]
    \draw[gray] (0,0) circle (1.1);
    \draw[line width=1.6pt] (150:1.1) arc (150:30:1.1);
    \draw[line width=1.6pt] (-30:1.1) arc (-30:-150:1.1);
    \node at (90:1.42) {$A_i$};
    \node at (-90:1.42) {$A_j$};
    \draw[thick] (115:1.1) -- (-65:1.1);
    \draw[thick] (65:1.1) -- (-115:1.1);
    \foreach \p in {115,65,-65,-115} \fill (\p:1.1) circle (1.5pt);
  \end{scope}
  \node at (12.1,-2.0) {(c)};
\end{tikzpicture}
\caption{The three classes of pairs of chords. The thick arcs are intervals, and clockwise is the direction from left to right along the top of each circle. (a) The four endpoints lie on four different intervals. The chords cross if and only if the two bundles alternate around the circle. (b) The chords share the interval $A_i$. Going clockwise from $A_i$, the interval $A_j$ is met before $A_k$. The chords do not cross if the first endpoint on $A_i$ belongs to the chord to $A_k$ (left), and they cross otherwise (right). (c) The chords join the same two intervals. They do not cross if the first endpoint on $A_i$ is joined to the last endpoint on $A_j$ (left), and they cross otherwise (right).}
\label{fig:classes}
\end{figure}

For given multiplicities, a pairing is specified by two kinds of data. The first is, for each interval $A_i$, the sequence of the intervals to which its $n_i$ endpoints are joined, read clockwise. We call this sequence the word $w_i$. The letter $j$ appears $m_{ij}$ times in $w_i$. The second is, for each bundle $ij$, the way in which the $m_{ij}$ endpoints on $A_i$ that are joined to $A_j$ are matched with the $m_{ij}$ endpoints on $A_j$ that are joined to $A_i$. Conversely, every set of words and matchings defines a pairing. We now count the crossings of a pairing in terms of these data. Two chords belong to one of three classes, which are shown in \figref{fig:classes}.

\paragraph{Four different intervals.} Let one chord join $A_i$ and $A_j$ and the other $A_k$ and $A_l$, with all four intervals different. We name them such that $i < j$, $k < l$ and $i < k$. The chords cross if the two pairs of intervals alternate around the circle, $i < k < j < l$, and they do not cross otherwise. In the first case every chord of the bundle $ij$ crosses every chord of the bundle $kl$. The number of crossings of this class is therefore
\begin{equation}\label{eqn:C}
    C_N\left(m\right) ~ \coloneqq ~ \sum_{i<k<j<l} m_{ij}\,m_{kl} \, ,
\end{equation}
and it depends on the multiplicities alone.

\paragraph{One interval in common.} Let one chord join $A_i$ and $A_j$ and the other $A_i$ and $A_k$, with $j \neq k$. Their endpoints on $A_j$ and $A_k$ lie on different intervals, so whether the chords cross depends only on the order of their two endpoints on $A_i$. Going clockwise around the circle from $A_i$, suppose that $A_j$ is met before $A_k$. The chords do not cross if, on $A_i$, the endpoint of the chord to $A_k$ comes first. They cross if the endpoint of the chord to $A_j$ comes first. Accordingly, we call a pair of different letters of the word $w_i$ an inversion if the letter that stands first is the interval that is met first going clockwise from $A_i$, and we write $\operatorname{inv}\left(w_i\right)$ for the number of inversions. This is the number of crossings between chords that share the interval $A_i$ and no other. The word without inversions lists the intervals in the order opposite to the one in which they are met, $i-1, i-2, \ldots, i+1$.

\paragraph{The same two intervals.} Let both chords join $A_i$ and $A_j$, and let $m = m_{ij}$. Denote the endpoints on $A_i$ that are joined to $A_j$ by $x_1, \ldots, x_m$ and the endpoints on $A_j$ that are joined to $A_i$ by $y_1, \ldots, y_m$, both in clockwise order. The matching is a permutation $\sigma$ of $1, \ldots, m$, with $x_b$ joined to $y_{\sigma\left(b\right)}$. Two chords that start at $x_b$ and $x_c$ with $b < c$ cross if $\sigma\left(b\right) < \sigma\left(c\right)$, and do not cross if $\sigma\left(b\right) > \sigma\left(c\right)$. We write $\operatorname{inv}\left(\sigma\right)$ for the number of pairs $b < c$ with $\sigma\left(b\right) < \sigma\left(c\right)$. The matching without crossings joins $x_b$ to $y_{m+1-b}$.

\medskip

Adding the three classes, the number of crossings of a pairing with the words $w_i$ and the matchings $\sigma_{ij}$ is
\begin{equation}\label{eqn:crdecomp}
    \operatorname{cr}\left(\pi\right) ~ = ~ C_N\left(m\right) + \sum_{i}\operatorname{inv}\left(w_i\right) + \sum_{i<j}\operatorname{inv}\left(\sigma_{ij}\right) \, .
\end{equation}

\subsection{The sum over pairings}\label{sec:sum}

The words and the matchings can be chosen independently. By \eqref{eqn:crdecomp} the sum of $q^{\operatorname{cr}\left(\pi\right)}$ over all pairings with given multiplicities is then a product of sums, one for each word and one for each matching. We need two results.

The first is the sum over the permutations of $m$ objects,
\begin{equation}\label{eqn:qfact}
    \sum_{\sigma} q^{\operatorname{inv}\left(\sigma\right)} ~ = ~ [m]_q! \, .
\end{equation}
To derive it, build the list $\sigma\left(1\right), \ldots, \sigma\left(m\right)$ by inserting the values $1, \ldots, m$ in increasing order. When the value $k$ is inserted into the list of the $k - 1$ smaller values, it can be placed in $k$ positions. If $j$ entries stand before it, it adds $j$ pairs of the kind counted by $\operatorname{inv}$, and $j$ takes each of the values $0, \ldots, k-1$ once. This gives the factor $[k]_q$, and the product over $k$ is $[m]_q!$.

The second is the sum over the words $w$ of length $n$ in which the letter $j$ appears $m_j$ times, with $\sum_j m_j = n$,
\begin{equation}\label{eqn:qmultinomial}
    \sum_{w} q^{\operatorname{inv}\left(w\right)} ~ = ~ \dfrac{[n]_q!}{\prod_{j}[m_j]_q!} \, .
\end{equation}
To derive it, distinguish the $m_j$ copies of the letter $j$ by a label that runs from $1$ to $m_j$, and order the labelled letters first by their letter and then by their label. An arrangement of the $n$ labelled letters is a word $w$ together with an order of the copies of each letter. Its number of inversions is $\operatorname{inv}\left(w\right)$ plus the number of inversions among the copies of each letter. The sum over all arrangements is $[n]_q!$ by \eqref{eqn:qfact}, and the sum over the orders of the copies of the letter $j$ is $[m_j]_q!$. Hence $[n]_q! = \big(\sum_w q^{\operatorname{inv}\left(w\right)}\big)\prod_j [m_j]_q!$.

With \eqref{eqn:crdecomp}, \eqref{eqn:qfact} and \eqref{eqn:qmultinomial}, the sum over all pairings with the multiplicities $m$ is
\begin{align}\label{eqn:raw}
    W\left(m\right) ~ &\coloneqq ~ \sum_{\pi \text{ with multiplicities } m} q^{\operatorname{cr}\left(\pi\right)} \nonumber \\
    &= ~ q^{C_N\left(m\right)}\left(\prod_{i}\dfrac{[n_i]_q!}{\prod_{j\neq i}[m_{ij}]_q!}\right)\prod_{i<j}[m_{ij}]_q! \nonumber \\ 
    &= ~ q^{C_N\left(m\right)}\,\dfrac{\prod_{i}[n_i]_q!}{\prod_{i<j}[m_{ij}]_q!} \, .
\end{align}
In the second line, the bracket is the sum over the words and the last product is the sum over the matchings. Each $[m_{ij}]_q!$ appears twice in the denominator of the bracket, once for each end of the bundle, and the sum over the matchings cancels one of the two. 

Note that expression \eqref{eqn:raw} separates two distinct combinatorial contributions. The ratio of $q$-factorials accounts for the different microscopic arrangements of chord endpoints and their matchings, while the factor of $q^{C_N(m)}$ accounts for the crossings that are determined entirely by the connectivity between intervals. The latter is independent of the arrangement of endpoints within any individual interval. This distinction will be important in establishing the connection with the BCR amplitude. 

\begin{figure}[h!]
\centering
\begin{tikzpicture}[scale=0.93, line cap=round, font=\small]
  \begin{scope}[shift={(7.0,3.9)}]
    \draw[gray] (0,0) circle (1.1);
    \foreach \s/\t/\m/\lab in {117/63/90/1, 10/-10/0/2, -33/-147/-90/3, 190/170/180/4}{
      \draw[line width=1.6pt] (\s:1.1) arc (\s:\t:1.1);
      \node at (\m:1.5) {$A_{\lab}$};
    }
    \foreach \i/\t in {1/105, 2/75, 3/0, 4/-45, 5/-135, 6/180}{
      \fill (\t:1.1) circle (1.5pt);
      \node at (\t:0.8) {$\i$};
    }
  \end{scope}
  \node at (7.0,1.85) {(a)};
  \foreach \x/\ia/\ib/\ja/\jb/\ka/\kb/\w in {
      0.54/1/4/2/3/5/6/1, 1.82/1/3/2/4/5/6/q, 3.10/1/5/2/3/4/6/q, 4.38/1/3/2/5/4/6/q^2,
      6.36/1/6/2/5/3/4/1, 7.64/1/5/2/6/3/4/q, 8.92/1/6/2/4/3/5/q, 10.20/1/4/2/6/3/5/q^2,
      12.18/1/5/2/4/3/6/q^2, 13.46/1/4/2/5/3/6/q^3}{
    \begin{scope}[shift={(\x,0)}]
      \draw[gray!60] (0,0) circle (0.54);
      \foreach \s/\t in {117/63, 10/-10, -33/-147, 190/170} \draw[line width=1pt] (\s:0.54) arc (\s:\t:0.54);
      \foreach \i/\t in {1/105, 2/75, 3/0, 4/-45, 5/-135, 6/180}{
        \coordinate (p\i) at (\t:0.54);
        \fill (p\i) circle (1pt);
      }
      \draw[semithick] (p\ia) -- (p\ib) (p\ja) -- (p\jb) (p\ka) -- (p\kb);
      \node at (0,-0.92) {$\w$};
    \end{scope}
  }
  \foreach \xl/\xr/\mult/\W in {
      0/4.92/{m_{12} = m_{13} = m_{34} = 1}/{\left(1+q\right)^2},
      5.82/10.74/{m_{13} = m_{14} = m_{23} = 1}/{\left(1+q\right)^2},
      11.64/14.00/{m_{13} = 2, \ m_{24} = 1}/{q^2\left(1+q\right)}}{
    \node at ({(\xl+\xr)/2},1.0) {$\mult$};
    \draw[gray] (\xl,-1.25) -- (\xl,-1.35) -- (\xr,-1.35) -- (\xr,-1.25);
    \node at ({(\xl+\xr)/2},-1.72) {$\W$};
  }
  \foreach \x in {5.37, 11.19} \node at (\x,-1.72) {$+$};
  \node at (7.0,-2.35) {(b)};
\end{tikzpicture}
\caption{The pairings that contribute to \eqref{eqn:bridgeW} for four intervals with $\left(n_1, n_2, n_3, n_4\right) = \left(2, 1, 2, 1\right)$. (a) The intervals and their endpoints, numbered as the positions of \figref{fig:chords}. (b) The ten pairings without a pair inside an interval, arranged by their multiplicities, each with its weight $q^{\operatorname{cr}\left(\pi\right)}$. In the first two sets each of the words $w_1$ and $w_3$ has two different letters, and contributes $1$ or $q$ independently of the other. In the third set the two chords of the bundle $13$ cross the chord of the bundle $24$, so that $C_4\left(m\right) = 2$, and the two matchings of the bundle $13$ contribute $1$ and $q$. The sum over each set is $W\left(m\right)$ of \eqref{eqn:raw}.}
\label{fig:multiplicities}
\end{figure}
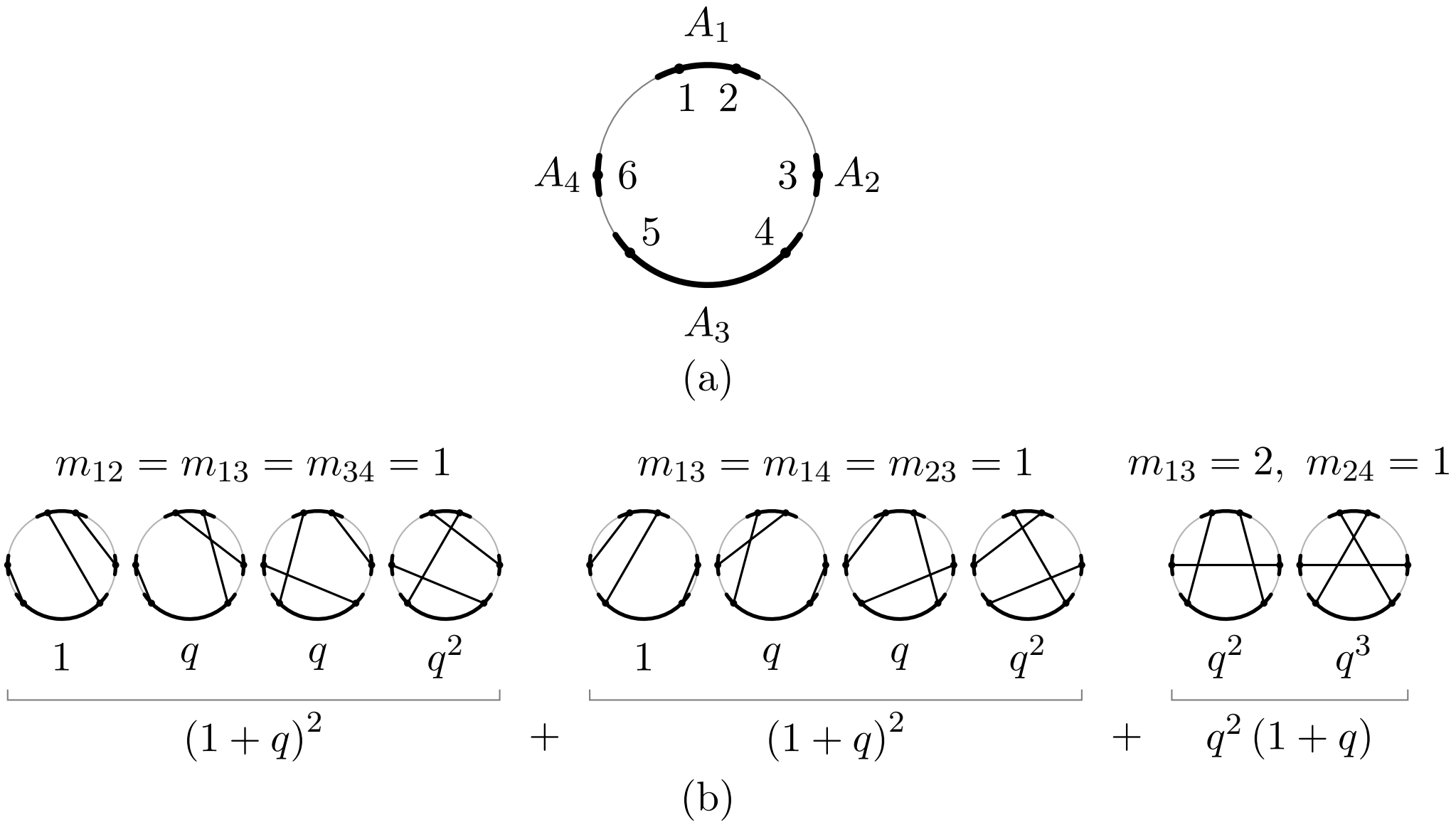

With \eqref{eqn:bridge}, we therefore find the closed formula of \cite{ISMAIL1987379}, of which related forms appear in \cite{Wu:2023kin, Berkooz:2024ofm},
\begin{equation}\label{eqn:bridgeW}
    \lim_{\mathrm{DS}}\,\mathbb{E}\operatorname{tr}\left[P_{n_1}\left(H\right)\cdots P_{n_N}\left(H\right)\right] ~ = ~ \sum_{m \, : \, \sum_{j} m_{ij} = n_i} W\left(m\right) \, .
\end{equation}
For two intervals $W = [n]_q!$ with $n = n_1 = n_2$, in agreement with \eqref{eqn:orthogonality}. For four intervals with $n_i = 1$ the three sets of multiplicities of \secref{sec:mult} have $W = 1$, $1$ and $q$, and their sum is the fourth moment $2 + q$. A case in which the words and the matchings also contribute is $\left(n_1, n_2, n_3, n_4\right) = \left(2, 1, 2, 1\right)$, shown in \figref{fig:multiplicities}. There are three sets of multiplicities, with $W = \left(1+q\right)^2$, $\left(1+q\right)^2$ and $q^2\left(1+q\right)$, and their sum is $2 + 4q + 3q^2 + q^3$. The left-hand side of \eqref{eqn:bridgeW} is $\lim_{\mathrm{DS}}\mathbb{E}\operatorname{tr}\big[\left(H^2 - 1\right)H\left(H^2 - 1\right)H\big]$, which by \eqref{eqn:moments} is $\left(5 + 6q + 3q^2 + q^3\right) - 2\left(2 + q\right) + 1$, the same polynomial.

\paragraph{Normalised insertions.} By \eqref{eqn:norm} the state $\ket{n}$ has the squared norm $[n]_q!$. A state of unit norm on each interval corresponds to the insertion $P_{n_i}\left(H\right)/\sqrt{[n_i]_q!}$. We define the gluing of $N$ intervals with fixed numbers of chords by
\begin{align}\label{eqn:normbridge}
    \Igl_N\left(n_1, \ldots, n_N\right) ~ &\coloneqq ~ \lim_{\mathrm{DS}}\,\mathbb{E}\operatorname{tr}\left[\prod_{i=1}^{N}\dfrac{P_{n_i}\left(H\right)}{\sqrt{[n_i]_q!}}\right] \nonumber \\
    &= ~ \sum_{m \, : \, \sum_j m_{ij} = n_i} q^{C_N\left(m\right)}\,\dfrac{\sqrt{\prod_i [n_i]_q!}}{\prod_{i<j}[m_{ij}]_q!} \, .
\end{align}
The second form follows from \eqref{eqn:bridgeW} and \eqref{eqn:raw}. For two intervals it is $\delta_{n_1 n_2}$.

\subsection{Coherent sources}\label{sec:coherent}

The observables constructed above describe chord diagrams with a fixed number of endpoints in each interval. We now seek a generating function that simultaneously encodes all such configurations. A particularly interesting choice is introducing coherent superpositions of chord-number states, with a source associated with each interval. Summing over the number of endpoints with the corresponding coherent state weights removes the constraints on the bundle multiplicities. As we will see, the resulting generating function admits a simple expression in terms of the numbers of chords connecting pairs of intervals. In short, multiplicities in \eqref{eqn:normbridge} are constrained by \eqref{eqn:flux}. The constraints are removed by summing over the $n_i$ with suitable weights. We use the $q$-Pochhammer symbols
\begin{subequations}\label{eqn:qpoch}
\begin{align}
    \left(x ; q\right)_n ~ &\coloneqq ~ \prod_{k=0}^{n-1}\left(1 - x q^k\right) \, , \\
    \left(x ; q\right)_\infty ~ &\coloneqq ~ \prod_{k=0}^{\infty}\left(1 - x q^k\right) \, , \\
    \left(q ; q\right)_n ~ &= ~ \left(1-q\right)^n\,[n]_q! \, ,
\end{align}
\end{subequations}
and define, for a complex number $z$, the insertion
\begin{equation}\label{eqn:micB}
    \mathcal{B}_z\left(H\right) ~ \coloneqq ~ \sum_{n \geq 0}\dfrac{z^n\left(1-q\right)^{n/2}}{\left(q ; q\right)_n}\,P_n\left(H\right) \, .
\end{equation}
Acting with the same function of $T$ on the state without chords gives, by \eqref{eqn:blockstate},
\begin{equation}\label{eqn:cohstate}
    \ket{B_z} ~ \coloneqq ~ \mathcal{B}_z\left(T\right)\ket{0} ~ = ~ \sum_{n\geq 0}\dfrac{z^n\left(1-q\right)^{n/2}}{\left(q ; q\right)_n}\,\ket{n} \, , \qquad \sqrt{1-q}\;a\ket{B_z} ~ = ~ z\ket{B_z} \, .
\end{equation}
The second relation follows from 
\begin{equation}
    a\ket{n} ~ = ~ [n]_q\ket{n-1} \qquad \text{and} \qquad \dfrac{[n]_q}{\left(q ; q\right)_n} ~ = ~ \dfrac{1}{\left(1-q\right)\left(q ; q\right)_{n-1}} \, .
\end{equation}
The state $\ket{B_z}$ is the coherent state of the $q$-deformed oscillator, which Okuyama identified with the boundary state of an end-of-the-world brane in the double-scaled SYK model \cite{Okuyama:2023byh}. In terms of states of unit norm its coefficients are $z^n/\sqrt{\left(q ; q\right)_n}$.

We define the coherent gluing of $N$ intervals by
\begin{equation}\label{eqn:cohdef}
    \Igl_N\left(z_1, \ldots, z_N\right) ~ \coloneqq ~ \lim_{\mathrm{DS}}\,\mathbb{E}\operatorname{tr}\left[\mathcal{B}_{z_1}\left(H\right)\cdots\mathcal{B}_{z_N}\left(H\right)\right] \, .
\end{equation}
Here the double-scaled limit is taken in each coefficient of the expansion in the $z_i$, and the series is summed afterwards. With this definition nothing needs to be assumed about the spectrum of $H$ for a given set of couplings at finite $M$.

To evaluate \eqref{eqn:cohdef} we insert \eqref{eqn:micB} and use \eqref{eqn:bridgeW} and \eqref{eqn:raw}. The coefficient of $\prod_i z^{n_i}_i$ is
\begin{align}
    \prod_{i}\dfrac{\left(1-q\right)^{n_i/2}}{\left(q ; q\right)_{n_i}}\sum_{m}W\left(m\right) ~ &= ~ \sum_{m} q^{C_N\left(m\right)}\,\dfrac{\prod_{i}\left(1-q\right)^{-n_i/2}}{\prod_{i<j}[m_{ij}]_q!} \nonumber \\
    &= ~ \sum_{m} q^{C_N\left(m\right)}\prod_{i<j}\dfrac{1}{\left(q ; q\right)_{m_{ij}}} \, ,
\end{align}
where the sums run over the multiplicities with $\sum_j m_{ij} = n_i$. The first step uses $[n_i]_q!/\left(q ; q\right)_{n_i} = \left(1-q\right)^{-n_i}$, so that the factorials of the $n_i$ cancel. The second uses $\sum_i n_i/2 = \sum_{i<j} m_{ij}$ from \eqref{eqn:flux} and $\left(1-q\right)^{m}[m]_q! = \left(q ; q\right)_m$. By the same relation \eqref{eqn:flux} the sources combine as $\prod_i z^{n_i}_i = \prod_{i<j}\left(z_i z_j\right)^{m_{ij}}$. The sum over the $n_i$ then removes the constraints, and one obtains the generating function of \cite{ISMAIL1987379},
\begin{equation}\label{eqn:coh}
    \Igl_N\left(z\right) ~ = ~ \sum_{\{m_{ij} \geq 0\}} q^{C_N\left(m\right)}\prod_{i<j}\dfrac{\left(z_i z_j\right)^{m_{ij}}}{\left(q ; q\right)_{m_{ij}}} \, .
\end{equation}
The multiplicities now range independently over the non-negative integers, one for each pair of intervals. Every chord between the intervals $i$ and $j$ carries $z_i z_j$, one factor for each of its ends. For example, the three sets of multiplicities of \figref{fig:multiplicities} are the terms of \eqref{eqn:coh} proportional to $z^2_1 z_2 z^2_3 z_4$. Since $\left(q ; q\right)_m \geq \left(q ; q\right)_\infty > 0$ and $q^{C_N\left(m\right)} \leq 1$, the sum converges absolutely if $\left|z_i z_j\right| < 1$ for all pairs, and in particular for $\left|z_i\right| < 1$. 

A noteworthy feature of \eqref{eqn:coh} is that the coherent state weights cancel the $q$-factorials associated with the total number of endpoints in each interval. The remaining coupling between the bundle multiplicities is determined entirely by the crossings of bundles whose intervals alternate along the circle. In particular, bundles connecting adjacent intervals do not participate in this coupling and can be summed independently. In the following section, we show that removing their contributions leaves precisely the combinatorial structure of the BCR amplitude.

\section{The Baker--Coon--Romans amplitude}\label{sec:bcr}

In this section we review the Baker--Coon--Romans amplitude \cite{Baker:1970vxk, Romans:1988qs, Romans:1989di} in the form given by Geiser \cite{Geiser:2023qqq}, and show that the coherent gluing \eqref{eqn:coh} is this amplitude at $Q = 1/q$ with the channel variables $a_{ij} = z_i z_j$, once the chords between adjacent intervals are removed. We then write it as an integral over the energy of the model.

\subsection{The amplitude}\label{sec:amplitude}

An ordered tree amplitude of $N$ particles depends on the Mandelstam invariants of its planar channels. We label the channels with a convex $N$-gon whose vertices are numbered $1, \ldots, N$ clockwise. The momentum $p_i$ of the $i$-th particle is placed on the side between the vertices $i$ and $i + 1$, with the vertex $N + 1$ identified with the vertex $1$, and $\sum_i p_i = 0$. A diagonal $d = \left(i, j\right)$ with $i < j$ divides the sides into two consecutive sets. We associate with it the planar channel with the invariant
\begin{equation}\label{eqn:channel}
    s_d ~ \coloneqq ~ - \left(p_i + p_{i+1} + \cdots + p_{j-1}\right)^2
\end{equation}
in mostly-plus signature. By momentum conservation the complementary set of sides gives the same invariant. There are $N\left(N-3\right)/2$ diagonals, and we denote their set by $\D$.\footnote{In \cite{Geiser:2023qqq} the channel of the consecutive particles $i, \ldots, j$ is labelled $\left(i, j\right)$. It is our diagonal $\left(i, j+1\right)$.} Two channels can appear as propagators of the same planar tree if and only if their diagonals do not cross in the interior of the polygon. We write $d \crosses e$ if the diagonals $d$ and $e$ cross, which is the case if their endpoints alternate around the polygon, and we then say that the two channels overlap.

The BCR amplitude has poles in every channel at the masses of the Coon amplitude \cite{Coon:1969yw},
\begin{equation}\label{eqn:masslevels}
    m^2_r ~ = ~ m^2_0 + \mu^2\,\dfrac{Q^r - 1}{Q - 1} \, , \qquad r ~ = ~ 0, 1, 2, \ldots \, ,
\end{equation}
where $m_0$ is the lowest mass and $\mu$ sets the scale of the spacing. It depends on the invariants through the variables
\begin{equation}\label{eqn:mand}
    a_d ~ \coloneqq ~ 1 + \left(Q - 1\right)\dfrac{s_d - m^2_0}{\mu^2} \, ,
\end{equation}
which take the values $a_d = Q^r$ at $s_d = m^2_r$. In the form given by Geiser, Eq.~(3.1) of \cite{Geiser:2023qqq}, the amplitude for $Q > 1$ is a prefactor that does not depend on the kinematics, times the sum
\begin{equation}\label{eqn:bcrsum}
    \Ahat^{(N)}_Q\left(\mathbf{a}\right) ~ \coloneqq ~ \sum_{\{m_d \geq 0\}}\;\prod_{d\in\D}\dfrac{a^{m_d}_d}{\left(Q^{-1} ; Q^{-1}\right)_{m_d}}\prod_{\{d, e\} \, : \, d\crosses e} Q^{-m_d m_e} \, .
\end{equation}
There is one non-negative integer $m_d$ for each channel, and every unordered pair of overlapping channels appears once in the last product. We work with the sum \eqref{eqn:bcrsum}, and treat the $a_d$ as independent variables. The relations among the $s_d$ that hold for momenta in a given number of dimensions play no role in what follows.

With $q = 1/Q$ we define the function
\begin{equation}\label{eqn:master}
    \F_N\left(\mathbf{a} ; q\right) ~ \coloneqq ~ \sum_{\{m_d \geq 0\}}\;\prod_{d\in\D}\dfrac{a^{m_d}_d}{\left(q ; q\right)_{m_d}}\prod_{\{d, e\} \, : \, d\crosses e} q^{m_d m_e} \, ,
\end{equation}
so that $\Ahat^{(N)}_{1/q}\left(\mathbf{a}\right) = \F_N\left(\mathbf{a} ; q\right)$. For $0 < q < 1$ and $\left|a_d\right| < 1$ the sum converges absolutely, because $\left(q ; q\right)_m \geq \left(q ; q\right)_\infty > 0$ and the last product is at most one. It defines an analytic function of the $a_d$ in this polydisk. A triangle has no diagonals, and $\F_3 = 1$.

\subsection{Adjacent intervals}\label{sec:adjacent}

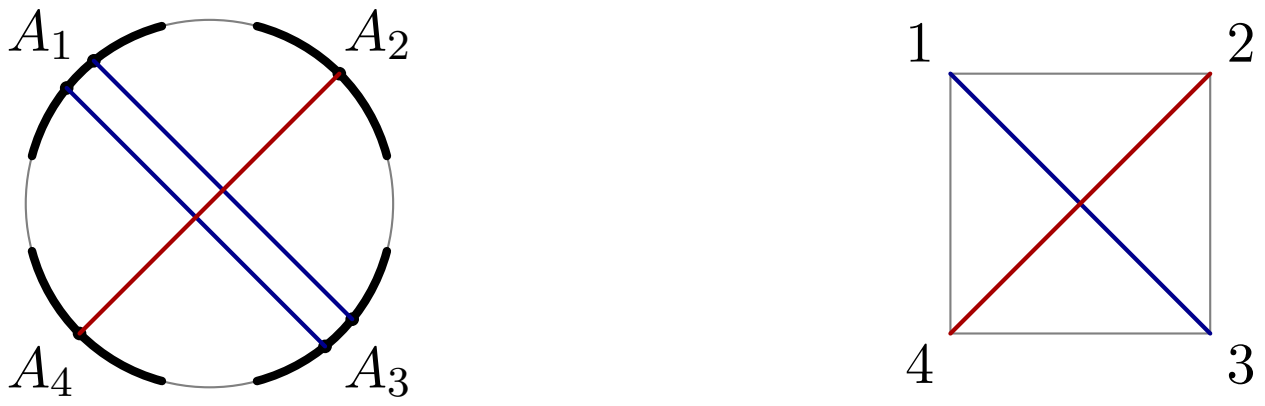
\begin{figure}[h!]
\centering
\begin{tikzpicture}[scale=.9, line cap=round, font=\small]
\begin{scope}[xshift=-3.4cm]
\draw[gray] (0,0) circle (1.35);
\foreach \p/\lab in {135/1,45/2,-45/3,-135/4}{
  \draw[line width=1.6pt] (\p+30:1.35) arc (\p+30:\p-30:1.35);
  \node at (\p:1.75){$A_{\lab}$};
}
\foreach \p in {129,141,45,-39,-51,-135}{\fill (\p:1.35) circle (.05);}
\draw[blue!55!black,thick] (141:1.35)--(-51:1.35) (129:1.35)--(-39:1.35);
\draw[red!65!black,thick] (45:1.35)--(-135:1.35);
\end{scope}
\begin{scope}[xshift=3.0cm]
\foreach \p/\lab in {135/1,45/2,-45/3,-135/4}{\coordinate (p\lab) at (\p:1.35);\node at (\p:1.67){$\lab$};}
\draw[gray] (p1)--(p2)--(p3)--(p4)--cycle;
\draw[blue!55!black,thick] (p1)--(p3);
\draw[red!65!black,thick] (p2)--(p4);
\end{scope}
\end{tikzpicture}
\caption{Left: four intervals, with two chords in the bundle $13$ and one chord in the bundle $24$. Each chord of one bundle crosses each chord of the other, and the weight is $q^{2\cdot 1}$. Right: the intervals are the vertices of a polygon, and the two bundles run along its two diagonals.}
\label{fig:bundles}
\end{figure}

We now compare the coherent gluing \eqref{eqn:coh} with \eqref{eqn:master}. Identify the interval $A_i$ with the vertex $i$ of the polygon. The bundle $ij$ is then drawn along the side or the diagonal between the vertices $i$ and $j$, as in \figref{fig:bundles}. The number of crossings \eqref{eqn:C} is a sum over the pairs of bundles whose labels alternate, and these are the pairs of diagonals that cross.

A bundle between adjacent intervals runs along a side of the polygon, and crosses no other bundle. The sides are $\left(i, i+1\right)$ for $i = 1, \ldots, N-1$ and $\left(N, 1\right)$. For $N \geq 3$ the sums over the $N$ multiplicities $m_{i, i+1}$ therefore factor out of \eqref{eqn:coh}. Each of them is evaluated with Euler's identity \cite{gasper},
\begin{equation}\label{eqn:euler}
    \sum_{m\geq 0}\dfrac{x^m}{\left(q ; q\right)_m} ~ = ~ \dfrac{1}{\left(x ; q\right)_\infty} \, , \qquad \left|x\right| < 1 \, .
\end{equation}
To derive it, call the left-hand side $f\left(x\right)$. Since $\left(1 - q^m\right)/\left(q ; q\right)_m = 1/\left(q ; q\right)_{m-1}$, we have $f\left(x\right) - f\left(qx\right) = x f\left(x\right)$, that is $f\left(x\right) = f\left(qx\right)/\left(1 - x\right)$. Iterating this and using $f\left(0\right) = 1$ gives \eqref{eqn:euler}. Hence, with $z_{N+1} \equiv z_1$,
\begin{equation}
    \Igl_N\left(z\right) ~ = ~ \prod_{i=1}^{N}\dfrac{1}{\left(z_i z_{i+1} ; q\right)_\infty}\;\sum_{\{m_d\geq 0\}}\;\prod_{d = \left(i, j\right)\in\D}\dfrac{\left(z_i z_j\right)^{m_d}}{\left(q ; q\right)_{m_d}}\prod_{\{d, e\} \, : \, d\crosses e} q^{m_d m_e} \, .
\end{equation}
Each factor in front is the coherent gluing of two intervals, $\Igl_2\left(z_i, z_{i+1}\right) = 1/\left(z_i z_{i+1} ; q\right)_\infty$. We define the reduced gluing by removing these factors,
\begin{equation}\label{eqn:red}
    \Igl_{N, \mathrm{red}}\left(z\right) ~ \coloneqq ~ \Igl_N\left(z\right)\prod_{i=1}^{N}\left(z_i z_{i+1} ; q\right)_\infty \, .
\end{equation}

\subsection{The identification}\label{sec:ident}

If we now compare with \eqref{eqn:master}, we find that the reduced gluing is exactly the BCR sum at $Q = 1/q$, with the channel variable of the diagonal $\left(i, j\right)$ equal to $z_i z_j$,
\begin{equation}\label{eqn:ident}
    \Igl_{N, \mathrm{red}}\left(z\right) ~ = ~ \F_N\left(\{a_{ij} = z_i z_j\} ; q\right) ~ = ~ \Ahat^{(N)}_{1/q}\left(\{a_{ij} = z_i z_j\}\right) \, .
\end{equation}
This holds for every $N \geq 3$. It is an equality of the coefficients of the expansions in the $z_i$, and of analytic functions for $\left|z_i\right| < 1$. Every factor of the BCR sum has an origin in the chord diagrams. The integer $m_d$ of a channel is the number of chords in the bundle along its diagonal. The factor $Q^{-m_d m_e}$ of two overlapping channels is the weight $q$ of each crossing between two bundles. The denominator $\left(q ; q\right)_{m_d}$ is what remains of the sums over the words and the matchings of \secref{sec:sum}, after the coherent sums have removed the factorials of the $n_i$.

The reduction \eqref{eqn:red} removes only the chords between adjacent intervals. In the amplitude a side of the polygon carries an external momentum and is not a channel. Applied to the side $\left(i, i+1\right)$, \eqref{eqn:channel} gives $- p^2_i$, the squared mass of the $i$-th particle. The bundle along a side is the only bundle of two intervals, and its sum is the coherent gluing of two intervals, $\Igl_2 = 1/\left(z_i z_{i+1} ; q\right)_\infty$. The coherent gluing of $N$ intervals is thus the reduced gluing times one function of two intervals for each external particle. Every channel of the amplitude and every integer in its sum is kept. What \eqref{eqn:ident} does restrict is the set of channel variables, which are products of one source for each interval. We return to this in \secref{sec:probe}.

\subsection{The integral over the energy}\label{sec:spectral}

With a single Hamiltonian all the insertions in \eqref{eqn:cohdef} are functions of the same operator. The trace can then be written as one integral over its spectrum.

By \eqref{eqn:transfermoments} the averaged trace of a polynomial of $H$ is the expectation value of the same polynomial of $T$ in the state $\ket{0}$. The operator $T$ is self-adjoint with respect to \eqref{eqn:norm}. Its spectrum is the interval $\left|T\right| \leq 2/\sqrt{1-q}$, which we parametrise by an angle, $T = 2\cos\theta/\sqrt{1-q}$ with $0 \leq \theta \leq \pi$. The spectral measure of $T$ in the state $\ket{0}$ is \cite{Berkooz:2018jqr, Okuyama:2023byh}
\begin{equation}\label{eqn:measure}
    \dd\mu_q\left(\theta\right) ~ = ~ \dfrac{\dd\theta}{2\pi}\,\left(q ; q\right)_\infty\big(\e^{2i\theta} ; q\big)_\infty\big(\e^{-2i\theta} ; q\big)_\infty \, , \qquad \int_0^\pi \dd\mu_q\left(\theta\right) ~ = ~ 1 \, ,
\end{equation}
so that for any polynomial $f$
\begin{equation}\label{eqn:spectralf}
    \lim_{\mathrm{DS}}\,\mathbb{E}\operatorname{tr} f\left(H\right) ~ = ~ \int_0^\pi \dd\mu_q\left(\theta\right)\,f\!\left(\dfrac{2\cos\theta}{\sqrt{1-q}}\right) \, .
\end{equation}
In this variable the Wick polynomials are the continuous $q$-Hermite polynomials. Define
\begin{equation}\label{eqn:hermite}
    H_n\left(\cos\theta \,|\, q\right) ~ \coloneqq ~ \left(1-q\right)^{n/2}\,P_n\!\left(\dfrac{2\cos\theta}{\sqrt{1-q}}\right) \, .
\end{equation}
Multiplying the recursion \eqref{eqn:block} by $\left(1-q\right)^{\left(n+1\right)/2}$ gives
\begin{equation}\label{eqn:hermiterecursion}
    H_0 ~ = ~ 1 \, , \qquad H_1 ~ = ~ 2\cos\theta \, , \qquad 2\cos\theta\,H_n ~ = ~ H_{n+1} + \left(1 - q^n\right)H_{n-1} \, ,
\end{equation}
which is the recursion of these polynomials \cite{ISMAIL1987379}. The insertion \eqref{eqn:micB} becomes their generating function,
\begin{equation}\label{eqn:wave}
    B_z\left(\theta\right) ~ \coloneqq ~ \sum_{n\geq 0}\dfrac{z^n\,H_n\left(\cos\theta \,|\, q\right)}{\left(q ; q\right)_n} ~ = ~ \dfrac{1}{\left(z\,\e^{i\theta} ; q\right)_\infty\left(z\,\e^{-i\theta} ; q\right)_\infty} \, .
\end{equation}
To derive the second form, call the sum $g\left(z\right)$, multiply \eqref{eqn:hermiterecursion} by $z^n/\left(q ; q\right)_n$ and sum over $n$. With $\left(1 - q^n\right)/\left(q ; q\right)_n = 1/\left(q ; q\right)_{n-1}$ the last term gives $z\,g\left(z\right)$, and the term with $H_{n+1}$ gives $\big(g\left(z\right) - g\left(qz\right)\big)/z$. Therefore $g\left(qz\right) = \left(1 - 2z\cos\theta + z^2\right)g\left(z\right) = \left(1 - z\,\e^{i\theta}\right)\left(1 - z\,\e^{-i\theta}\right)g\left(z\right)$, and iterating with $g\left(0\right) = 1$ gives \eqref{eqn:wave}. The function $B_z\left(\theta\right)$ is the wavefunction of the coherent state \eqref{eqn:cohstate} in the basis that diagonalises $T$.

With \eqref{eqn:spectralf}, applied to each coefficient of the expansion in the $z_i$, the coherent gluing \eqref{eqn:cohdef} is $\int\dd\mu_q\prod_i B_{z_i}$, and \eqref{eqn:ident} becomes
\begin{equation}\label{eqn:spectral}
    \Ahat^{(N)}_{1/q}\left(\{z_i z_j\}\right) ~ = ~ \prod_{i=1}^{N}\left(z_i z_{i+1} ; q\right)_\infty\int_0^\pi \dd\mu_q\left(\theta\right)\,\prod_{i=1}^{N}\dfrac{1}{\left(z_i\,\e^{i\theta} ; q\right)_\infty\left(z_i\,\e^{-i\theta} ; q\right)_\infty} \, .
\end{equation}
The integral is symmetric under permutations of the $z_i$, as it must be, since functions of the same Hamiltonian commute. The cyclic order of the amplitude enters only through the factor in front, which removes the chords between the intervals that are adjacent in that order.

Two cases can be checked against known integrals. For $N = 2$, \eqref{eqn:orthogonality} and \eqref{eqn:hermite} give $\int\dd\mu_q\,B_{z_1}B_{z_2} = \sum_n\left(z_1 z_2\right)^n/\left(q ; q\right)_n = 1/\left(z_1 z_2 ; q\right)_\infty$. For $N = 4$ the integral is the Askey--Wilson integral \cite{ISMAIL1987379},
\begin{equation}\label{eqn:askeywilson}
    \int_0^\pi \dd\mu_q\left(\theta\right)\,\prod_{i=1}^{4}B_{z_i}\left(\theta\right) ~ = ~ \dfrac{\left(z_1 z_2 z_3 z_4 ; q\right)_\infty}{\prod_{i<j}\left(z_i z_j ; q\right)_\infty} \, .
\end{equation}
The four factors of adjacent pairs cancel against the prefactor of \eqref{eqn:spectral}, which leaves $\left(z_1 z_2 z_3 z_4 ; q\right)_\infty/\left(z_1 z_3 ; q\right)_\infty\left(z_2 z_4 ; q\right)_\infty$. This is the closed form of $\F_4$ at $a_{13} = z_1 z_3$ and $a_{24} = z_2 z_4$, which we derive from the chord sum in \eqref{eqn:four}. For fixed numbers of chords, \eqref{eqn:bridgeW} reads in the same variables
\begin{equation}\label{eqn:moment}
    \int_0^\pi \dd\mu_q\left(\theta\right)\,\prod_{i=1}^{N} H_{n_i}\left(\cos\theta \,|\, q\right) ~ = ~ \left(1-q\right)^{\sum_i n_i/2}\sum_{m \, : \, \sum_j m_{ij} = n_i} W\left(m\right) \, ,
\end{equation}
which is the formula for the integral of a product of $q$-Hermite polynomials \cite{ISMAIL1987379}.

\section{Independent channel variables}\label{sec:probe}

With a single Hamiltonian, the reduced gluing \eqref{eqn:red} is the BCR amplitude at the channel variables $a_{ij} = z_i z_j$, which are products of one source for each interval. We first show that this is no restriction at four and five points, where the channel variables can still be varied independently. From six points on there are more channels than sources, and the products $z_i z_j$ obey relations that the channel variables of the amplitude do not.

We then insert on each interval a linear combination of several SYK operators, which act on the same fermions and have independent couplings. A chord between two intervals acquires an additional weight, the scalar product of the two vectors of coefficients. With a suitable choice of these vectors, we show that the trace is the BCR amplitude with independent channel variables in a neighbourhood of the origin, for any number of particles.

\subsection{The locus $a_{ij} = z_i z_j$}\label{sec:locus}

The amplitude \eqref{eqn:bcrsum} has one variable for each of the $N\left(N-3\right)/2$ diagonals of the polygon. The trace \eqref{eqn:ident} has one source for each of the $N$ intervals. Given channel variables $a_{ij}$, we ask whether there are sources with $a_{ij} = z_i z_j$. This is the question whether a symmetric $N\times N$ matrix whose entries are prescribed on the diagonals of the polygon can be completed to a matrix of rank one, $z z^{\mathsf{T}}$. The entries on the sides of the polygon and on the diagonal of the matrix are not prescribed.

\paragraph{Four points.} There are two channel variables, $a_{13} = z_1 z_3$ and $a_{24} = z_2 z_4$. They involve different sources and can be chosen independently.

\paragraph{Five points.} There are five channel variables and five sources. The diagonals $13$, $35$, $52$, $24$, $41$ form a closed cycle through the five vertices. For positive channel variables the equations $a_{ij} = z_i z_j$ are solved by
\begin{equation}\label{eqn:fivesolve}
    z^2_1 ~ = ~ \dfrac{a_{13}\,a_{14}\,a_{25}}{a_{24}\,a_{35}}
\end{equation}
and its four cyclic images, as one checks by inserting $a_{ij} = z_i z_j$ on the right. The solution is unique up to an overall sign of the $z_i$. In terms of logarithms the relation is linear, $\ln a_{ij} = \ln z_i + \ln z_j$. If all $a_{ij}$ are held fixed, a variation of $\ln z_1$ forces the opposite variation of $\ln z_3$, and so on around the cycle $1, 3, 5, 2, 4$. After five steps it returns to $\ln z_1$ with the opposite sign, and therefore vanishes. Around any point with $0 < z_i < 1$ the five channel variables can thus be varied independently. The reduced gluing then determines $\F_5$ on an open set of its five variables, and with it the analytic function.

\begin{figure}[h!]
\centering
\begin{tikzpicture}[scale=.9, line cap=round, font=\small]
\begin{scope}[xshift=-3.0cm]
\foreach \p/\lab in {120/1,60/2,0/3,-60/4,-120/5,180/6}{\coordinate (p\lab) at (\p:1.35);\node at (\p:1.68){$\lab$};}
\draw[gray] (p1)--(p2)--(p3)--(p4)--(p5)--(p6)--cycle;
\draw[blue!55!black,thick] (p1)--(p4);
\draw[red!65!black,thick] (p2)--(p5);
\node at (0,-2.2) {$q\,a_{14}\,a_{25}$};
\end{scope}
\begin{scope}[xshift=3.0cm]
\foreach \p/\lab in {120/1,60/2,0/3,-60/4,-120/5,180/6}{\coordinate (p\lab) at (\p:1.35);\node at (\p:1.68){$\lab$};}
\draw[gray] (p1)--(p2)--(p3)--(p4)--(p5)--(p6)--cycle;
\draw[blue!55!black,thick] (p1)--(p5);
\draw[red!65!black,thick] (p2)--(p4);
\node at (0,-2.2) {$a_{15}\,a_{24}$};
\end{scope}
\end{tikzpicture}
\caption{Two configurations at six points with the same endpoints, one on each of the intervals $1$, $2$, $4$ and $5$. Left: one chord in each of the bundles $14$ and $25$, which cross. Right: one chord in each of the bundles $15$ and $24$, which do not. With one source for each interval both carry $z_1 z_2 z_4 z_5$.}
\label{fig:six}
\end{figure}
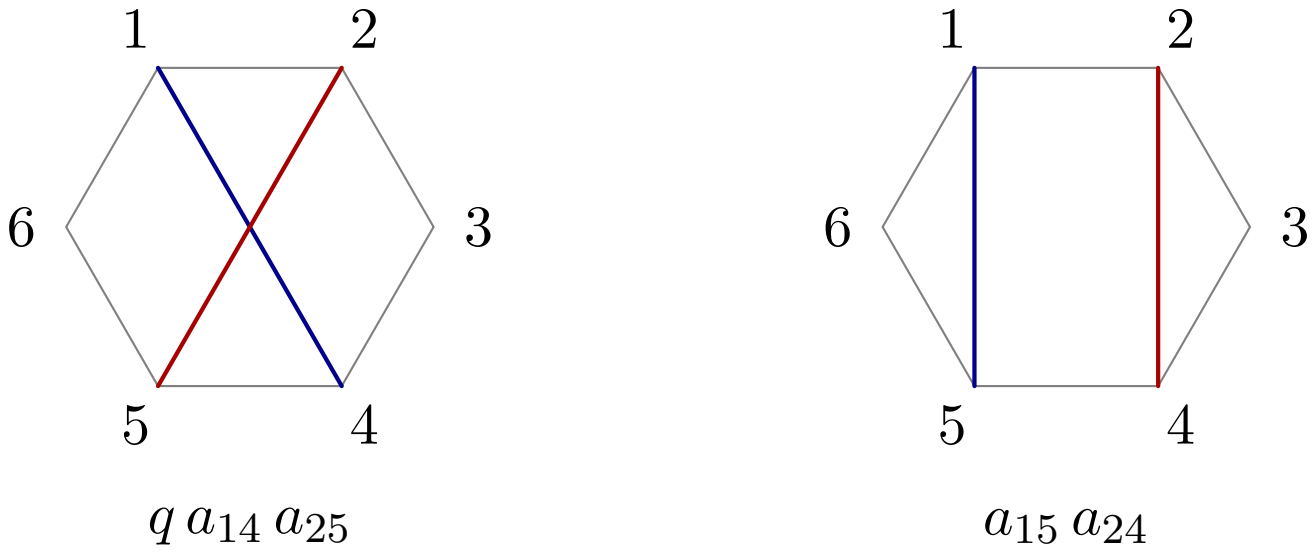

\paragraph{Six points.} There are nine channel variables and six sources, so the products $z_i z_j$ obey relations. For the four vertices $1, 2, 4, 5$,
\begin{equation}\label{eqn:sixlocus}
    a_{14}\,a_{25} - a_{15}\,a_{24} ~ = ~ 0 \, ,
\end{equation}
since both products equal $z_1 z_2 z_4 z_5$. The BCR amplitude imposes no such relation on its channel variables. To see what is lost, consider the two configurations of \figref{fig:six}. In the first there is one chord in each of the bundles $14$ and $25$, which cross. In the second there is one chord in each of the bundles $15$ and $24$, which do not cross. Their contributions to \eqref{eqn:master} are
\begin{equation}\label{eqn:six}
    \dfrac{q\,a_{14}\,a_{25}}{\left(1-q\right)^2} \qquad \text{and} \qquad \dfrac{a_{15}\,a_{24}}{\left(1-q\right)^2} \, .
\end{equation}
With independent channel variables these are the coefficients of two different monomials. Both configurations have one endpoint on each of the intervals $1$, $2$, $4$ and $5$. On the locus $a_{ij} = z_i z_j$ the two monomials become $z_1 z_2 z_4 z_5$, and the trace contains only their sum, with the coefficient $\left(1 + q\right)/\left(1-q\right)^2$. The crossing has its correct weight $q$ in this sum. But the sources record how many chords end on each interval, and not which endpoints are joined. No choice of the $z_i$ removes the second configuration while it keeps the first.

For $N \geq 6$ the number of diagonals exceeds the number of vertices, and relations of the form \eqref{eqn:sixlocus} hold for any four vertices $i, j, k, l$ for which $\left(i, k\right)$, $\left(j, l\right)$, $\left(i, l\right)$ and $\left(j, k\right)$ are diagonals, $a_{ik}\,a_{jl} = a_{il}\,a_{jk}$. The trace with a single Hamiltonian contains the BCR weights at every $N$, but it gives the amplitude only on this locus. Even complete knowledge of the trace as a function of the $z_i$ does not determine the amplitude away from it. Six points is the first multiplicity at which this matters.

\subsection{Several SYK operators}\label{sec:several}

To give every pair of intervals its own weight we let the intervals carry different operators. Take $L$ operators of the form \eqref{eqn:syk} on the same $M$ fermions,
\begin{equation}\label{eqn:multisyk}
    H_\alpha ~ \coloneqq ~ \sum_{I} J^\alpha_I\,\Gamma_I \, , \qquad \mathbb{E}\left[J^\alpha_I J^\beta_K\right] ~ = ~ \binom{M}{p}^{-1}\delta_{IK}\,\delta^{\alpha\beta} \, , \qquad \alpha, \beta ~ = ~ 1, \ldots, L \, ,
\end{equation}
with real Gaussian couplings of zero mean. The couplings of different operators are independent. The Hilbert space and the operators $\Gamma_I$ are those of \secref{sec:syk}. For a real vector $v \in \mathbb{R}^L$ we define
\begin{equation}\label{eqn:probeH}
    H\left(v\right) ~ \coloneqq ~ \sum_{\alpha=1}^{L} v^\alpha H_\alpha ~ = ~ \sum_{I} J_I\left(v\right)\Gamma_I \, , \qquad J_I\left(v\right) ~ \coloneqq ~ \sum_{\alpha=1}^{L} v^\alpha J^\alpha_I \, .
\end{equation}
The couplings $J_I\left(v\right)$ are Gaussian with zero mean, and by \eqref{eqn:multisyk}
\begin{equation}\label{eqn:probecov}
    \mathbb{E}\left[J_I\left(v\right)J_K\left(w\right)\right] ~ = ~ \binom{M}{p}^{-1}\delta_{IK}\;v\cdot w \, .
\end{equation}
For a unit vector $v$ the operator $H\left(v\right)$ therefore has the same distribution as the Hamiltonian $H$ of \eqref{eqn:syk}. Two operators $H\left(v\right)$ and $H\left(w\right)$ have correlated couplings, and the correlation is the overlap $v\cdot w$. We call $H\left(v\right)$ a probe.

The joint moments of the probes follow from the three steps of \secref{sec:moments}. In the first step, Wick's theorem with \eqref{eqn:probecov} gives for each pair $\{r, s\}$ the overlap $w_r\cdot w_s$ of the vectors at the two positions, in addition to the factor of \eqref{eqn:wick}. The index sets are again summed independently and uniformly, one for each pair. The second and the third step involve only the operators $\Gamma_I$, and are unchanged. Hence
\begin{equation}\label{eqn:joint}
    \lim_{\mathrm{DS}}\,\mathbb{E}\operatorname{tr}\left[H\left(w_1\right)\cdots H\left(w_{2k}\right)\right] ~ = ~ \sum_{\pi}\,q^{\operatorname{cr}\left(\pi\right)}\prod_{\{r, s\}\in\pi}\left(w_r\cdot w_s\right) \, .
\end{equation}
For an orthonormal set of vectors this is the limit theorem of Pluma and Speicher for independent SYK operators on the same fermions \cite{Pluma:2019pnc}, and \eqref{eqn:joint} follows from it for arbitrary vectors by linearity. It is the formula for the moments of $q$-Gaussian variables with a given covariance \cite{Bozejko:1996yv}. The product of overlaps comes from the contraction of the couplings, and the factor $q^{\operatorname{cr}\left(\pi\right)}$ from the fermions. Probes with different vectors do not commute, so the order of the factors in the trace matters.

\subsection{Wick polynomials and coherent sums of probes}\label{sec:probewick}

On the interval $i$ we now insert a Wick polynomial of a probe, $P_{n_i}\left(H\left(v_i\right)\right)$, with a unit vector $v_i$. We write
\begin{equation}\label{eqn:gram}
    G_{ij} ~ \coloneqq ~ v_i\cdot v_j \, , \qquad G_{ii} ~ = ~ 1 \, ,
\end{equation}
for the Gram matrix of the $N$ vectors. The result \eqref{eqn:bridge} generalises to
\begin{equation}\label{eqn:probebridge}
    \lim_{\mathrm{DS}}\,\mathbb{E}\operatorname{tr}\left[P_{n_1}\left(H\left(v_1\right)\right)\cdots P_{n_N}\left(H\left(v_N\right)\right)\right] = \sum_{\substack{\pi \\ \text{no pair inside a block}}} q^{\operatorname{cr}\left(\pi\right)}\prod_{\{r, s\}\in\pi} G_{i\left(r\right) i\left(s\right)} \, ,
\end{equation}
where $i\left(r\right)$ is the block of the position $r$. The proof is that of \secref{sec:wickpoly}. If all blocks have size one, \eqref{eqn:probebridge} is \eqref{eqn:joint}. The recursion \eqref{eqn:recursion} for the left-hand side is an identity between polynomials of the one operator $H\left(v_i\right)$, and holds as before, with the single position carrying the same vector as the block next to it. On the right-hand side, a pairing in which the single position is paired with a position of its block carries the factor $G_{ii} = 1$ for this pair. The sum of these pairings is therefore again $[n]_q$ times the sum for a block of size $n - 1$. In the remaining pairings, merging the single position into the block changes no overlap. The two sides then obey the same recursion.

All pairings with the multiplicities $m$ carry the same product of overlaps, $\prod_{i<j}G^{m_{ij}}_{ij}$. The sum of $q^{\operatorname{cr}\left(\pi\right)}$ over these pairings is $W\left(m\right)$ of \eqref{eqn:raw}, and \eqref{eqn:probebridge} becomes
\begin{equation}\label{eqn:probeW}
    \lim_{\mathrm{DS}}\,\mathbb{E}\operatorname{tr}\left[P_{n_1}\left(H\left(v_1\right)\right)\cdots P_{n_N}\left(H\left(v_N\right)\right)\right] ~ = ~ \sum_{m \, : \, \sum_j m_{ij} = n_i} W\left(m\right)\prod_{i<j}G^{m_{ij}}_{ij} \, .
\end{equation}
The coherent sums of \secref{sec:coherent} are carried out as before. With $b_{ij} \coloneqq z_i z_j\,G_{ij}$ they give
\begin{equation}\label{eqn:probe}
    \lim_{\mathrm{DS}}\,\mathbb{E}\operatorname{tr}\left[\mathcal{B}_{z_1}\left(H\left(v_1\right)\right)\cdots\mathcal{B}_{z_N}\left(H\left(v_N\right)\right)\right] ~ = ~ \sum_{\{m_{ij}\geq 0\}} q^{C_N\left(m\right)}\prod_{i<j}\dfrac{b^{m_{ij}}_{ij}}{\left(q ; q\right)_{m_{ij}}} \, .
\end{equation}
As in \eqref{eqn:cohdef}, the limit is taken in each coefficient of the expansion in the $z_i$, and the sum converges for $\left|b_{ij}\right| < 1$. If all vectors are equal, $G_{ij} = 1$ and \eqref{eqn:probe} is \eqref{eqn:coh}. In general every pair of intervals has its own weight $b_{ij}$, which depends on the overlap of the two probes as well as on the two sources.

\subsection{The choice of probes}\label{sec:gram}

We now choose the probes such that \eqref{eqn:probe} is the BCR sum with prescribed channel variables. Set all sources to the same value, $z_i = t$ with $0 < t < 1$. Given real numbers $a_{ij}$ for the diagonals of the polygon, prescribe the symmetric matrix
\begin{equation}\label{eqn:gramchoice}
    G_{ii} ~ = ~ 1 \, , \qquad G_{i, i+1} ~ = ~ 0 \, , \qquad G_{ij} ~ = ~ \dfrac{a_{ij}}{t^2} \quad \text{for} \quad \left(i, j\right)\in\D \, ,
\end{equation}
where the second condition includes $G_{N1} = 0$. This is the Gram matrix of $N$ real unit vectors if and only if it is positive semi-definite. A sufficient condition is
\begin{equation}\label{eqn:gramdomain}
    \max_{i}\sum_{j \, : \, \left(i, j\right)\in\D}\left|a_{ij}\right| ~ < ~ t^2 \, .
\end{equation}
Every diagonal entry of $G$ then exceeds the sum of the absolute values of the other entries in its row, and such a matrix is positive definite. Writing $G = \Lambda\Lambda^{\mathsf{T}}$ with its Cholesky factor $\Lambda$, the rows of $\Lambda$ are $N$ unit vectors $v_i\in\mathbb{R}^N$ with $v_i\cdot v_j = G_{ij}$. Thus $L = N$ operators suffice at any multiplicity.

With these probes $b_{i, i+1} = 0$, so that only $m_{i, i+1} = 0$ contributes to \eqref{eqn:probe}, and $b_{ij} = a_{ij}$ on the diagonals. The sum \eqref{eqn:probe} is then the sum \eqref{eqn:master},
\begin{equation}\label{eqn:gramBCR}
    \lim_{\mathrm{DS}}\,\mathbb{E}\operatorname{tr}\left[\mathcal{B}_{t}\left(H\left(v_1\right)\right)\cdots\mathcal{B}_{t}\left(H\left(v_N\right)\right)\right] ~ = ~ \F_N\left(\mathbf{a} ; q\right) ~ = ~ \Ahat^{(N)}_{1/q}\left(\mathbf{a}\right) \, .
\end{equation}
No factor has to be removed. Adjacent intervals carry orthogonal probes, whose couplings are independent, and no chord joins them. The cyclic order of the amplitude is the order of the operators in the trace.

The condition \eqref{eqn:gramdomain}, for some $t < 1$, defines the open neighbourhood $\max_i\sum_j\left|a_{ij}\right| < 1$ of the origin in the space of real channel variables. In this neighbourhood all channel variables are independent. The values of $\F_N$ there determine all coefficients of its expansion in the $a_d$, and with them the analytic function in the polydisk $\left|a_d\right| < 1$ and its continuation. The coefficients can also be read off directly. The trace \eqref{eqn:probeW} with fixed numbers of chords is a polynomial in the overlaps, and the coefficient of $\prod_{i<j}G^{m_{ij}}_{ij}$ is $W\left(m\right)$.

Real unit vectors do not reach every value of the channel variables. Their Gram matrix is positive semi-definite, and $\left|G_{ij}\right| \leq 1$ gives $\left|a_{ij}\right| \leq t^2 < 1$. The poles of the amplitude, which lie at $a_d \geq 1$, and its behaviour as all $a_d$ approach one, are properties of the function that the traces determine. This is no different for a single Hamiltonian, where the poles lie outside $\left|z_i\right| < 1$.

The six-point example of \secref{sec:locus} shows what the probes add. The two configurations \eqref{eqn:six} have the same endpoints, but they now carry the different products $G_{14}G_{25}$ and $G_{15}G_{24}$. Within \eqref{eqn:gramdomain} one may choose $v_1$ orthogonal to $v_5$, so that $G_{15} = 0$, while $G_{14}$ and $G_{25}$ are not zero. The second configuration is then absent and the first remains.

For comparison, the result \eqref{eqn:ident} for a single Hamiltonian reads
\begin{equation}\label{eqn:ordinaryBCR}
    \left[\prod_{i=1}^{N}\left(z_i z_{i+1} ; q\right)_\infty\right]\lim_{\mathrm{DS}}\,\mathbb{E}\operatorname{tr}\left[\mathcal{B}_{z_1}\left(H\right)\cdots\mathcal{B}_{z_N}\left(H\right)\right] ~ = ~ \Ahat^{(N)}_{1/q}\left(\{z_i z_j\}\right) \, .
\end{equation}
Here the factor in front is needed, because adjacent intervals carry the same couplings and chords join them. In both \eqref{eqn:gramBCR} and \eqref{eqn:ordinaryBCR} the couplings that are averaged over and the operators that are inserted are specified before the trace is computed. The two can be combined. With general sources and general probes, and with the adjacent bundles removed as in \eqref{eqn:red}, the channel variables are $a_{ij} = z_i z_j\,G_{ij}$.

In this general case the weights $b_{i, i+1}$ of the sides are independent of the weights of the diagonals. We write $\Igl_N\left(\mathbf{b}\right)$ for the trace \eqref{eqn:probe} as a function of the weights of all pairs of intervals. The sums over the multiplicities of the sides factor out as in \secref{sec:adjacent}, and
\begin{equation}\label{eqn:legs}
    \Igl_N\left(\mathbf{b}\right) ~ = ~ \prod_{i=1}^{N}\dfrac{1}{\left(b_{i, i+1} ; q\right)_\infty}\;\F_N\left(\{b_{ij}\}_{\left(i, j\right)\in\D} ; q\right) \, .
\end{equation}
The function $\F_N$ does not depend on the weights of the sides. For equal vectors \eqref{eqn:legs} is the factorisation of \secref{sec:adjacent}. The choice \eqref{eqn:gramchoice} sets $b_{i, i+1} = 0$, where the factors in front are one, and \eqref{eqn:legs} is then \eqref{eqn:gramBCR}.

\section{Analytic structure from chord diagrams}\label{sec:poles}

We now derive the poles of the amplitude from the sum over chords. Only the configurations in which at most $r$ chords cross a channel contribute to its pole at the level $r$, and we compute the coefficient of this pole in \eqref{eqn:polecoef}. At the lowest pole the amplitude factorises, as in \eqref{eqn:factor}, and at four and five points the sums can be carried out in closed form. Throughout, the $a_d$ are independent variables. We keep all of them but one inside the unit disk, and continue analytically in the remaining one.

\subsection{The sum over one channel}\label{sec:onechannel}

Choose a diagonal $d$. For given multiplicities of the other channels, define
\begin{equation}\label{eqn:Kd}
    K_d ~ \coloneqq ~ \sum_{e \, : \, e\crosses d} m_e \, .
\end{equation}
This is the number of chords in the bundles that cross $d$. Each of them crosses every chord of the bundle $d$. In \eqref{eqn:master} the multiplicity $m_d$ therefore appears in the factor $a^{m_d}_d/\left(q ; q\right)_{m_d}$ and in the weight $q^{m_d K_d}$ of the crossings, and nowhere else. The sum over $m_d$ is of the form \eqref{eqn:euler},
\begin{equation}\label{eqn:onesum}
    \sum_{m_d\geq 0}\dfrac{\left(a_d\,q^{K_d}\right)^{m_d}}{\left(q ; q\right)_{m_d}} ~ = ~ \dfrac{1}{\left(a_d\,q^{K_d} ; q\right)_\infty} \, ,
\end{equation}
so that
\begin{equation}\label{eqn:Fsummed}
    \F_N\left(\mathbf{a} ; q\right) ~ = ~ \sum_{\{m_e\geq 0\}, \, e\neq d}\;\left[\,\prod_{e\neq d}\dfrac{a^{m_e}_e}{\left(q ; q\right)_{m_e}}\prod_{\substack{\{e, e'\} \, : \, e\crosses e' \\ e, e' \neq d}} q^{m_e m_{e'}}\right]\dfrac{1}{\left(a_d\,q^{K_d} ; q\right)_\infty} \, .
\end{equation}
While the original chord sum is defined for $|a_d|<1$, the resummation in \eqref{eqn:Fsummed} allows us to extend the function beyond this domain. For $0<q<1$, the infinite product $\left(a_d q^{K_d};q\right)_\infty$ defines an entire function of $a_d$, whose inverse is meromorphic. Keeping the remaining channel variables inside the unit disk, the sum in \eqref{eqn:Fsummed} converges locally uniformly away from the poles, and hence provides a meromorphic continuation of $\F_N$ in the variable $a_d$. The factor
\begin{equation}
    \frac{1}{\left(a_d q^{K_d};q\right)_\infty}
    =
    \prod_{h\geq 0}
    \left(1-a_d q^{K_d+h}\right)^{-1}
\end{equation}
has simple poles at $a_d=q^{-K_d-h}$, with $h=0,1,\ldots$. The poles of $\F_N$ in $a_d$ are therefore at
\begin{equation}\label{eqn:polepositions}
    a_d ~ = ~ q^{-r} \, , \qquad r ~ = ~ 0, 1, 2, \ldots \, .
\end{equation}
By \eqref{eqn:mand} with $Q = 1/q$ these are the mass levels $s_d = m^2_r$ of \eqref{eqn:masslevels}. A term with $K_d$ chords crossing the channel has poles only at the levels $r \geq K_d$. In other words, the pole at the level $r$ receives contributions only from the configurations with
\begin{equation}\label{eqn:bound}
    K_d ~ \leq ~ r \, .
\end{equation}
At the level $r$ at most $r$ chords cross the channel. In terms of the summation indices this restriction was noted by Romans \cite{Romans:1988qs, Romans:1989di}. It is the reason that the residue at the level $r$ is a polynomial of degree $r$ in the invariants of the overlapping channels, Eqs.~(3.7)--(3.10) of \cite{Geiser:2023qqq}.

\subsection{The coefficient of a pole}\label{sec:polecoef}

We define the coefficient of the pole at the level $r$ by
\begin{equation}\label{eqn:Rdef}
    \mathcal{R}_{d, r} ~ \coloneqq ~ \lim_{a_d\rightarrow q^{-r}}\left(1 - a_d\,q^r\right)\F_N\left(\mathbf{a} ; q\right) \, .
\end{equation}
The residue of $\F_N$ in the variable $a_d$ is $- q^{-r}\,\mathcal{R}_{d, r}$. Consider a term of \eqref{eqn:Fsummed} with $K_d = K \leq r$, and write $j = r - K$. In the product $\left(a_d\,q^K ; q\right)_\infty = \prod_{h\geq 0}\left(1 - a_d\,q^{K+h}\right)$ the factor with $h = j$ vanishes at the pole. At $a_d = q^{-r}$ the factors with $h < j$ are $1 - q^{-\left(j-h\right)}$, and the factors with $h > j$ are $1 - q^{h-j}$. With $1 - q^{-h} = - q^{-h}\left(1 - q^h\right)$,
\begin{equation}\label{eqn:coef}
    \lim_{a_d\rightarrow q^{-r}}\dfrac{1 - a_d\,q^r}{\left(a_d\,q^K ; q\right)_\infty} ~ = ~ \dfrac{1}{\prod_{h=1}^{j}\left(1 - q^{-h}\right)\,\left(q ; q\right)_\infty} ~ = ~ \dfrac{(-1)^j\,q^{j\left(j+1\right)/2}}{\left(q ; q\right)_j\,\Pq} \, , \qquad \Pq ~ \coloneqq ~ \left(q ; q\right)_\infty \, .
\end{equation}
The terms with $K > r$ have no pole at $a_d = q^{-r}$. They are bounded uniformly near it, since $\left|1/\left(a_d\,q^K ; q\right)_\infty\right| \leq 1/\left(\left|a_d\right| q^{r+1} ; q\right)_\infty$ for $K \geq r + 1$ and $\left|a_d\right| q^{r+1} < 1$, and the sum over the other multiplicities converges as before. They do not contribute to \eqref{eqn:Rdef}. Therefore
\begin{equation}\label{eqn:polecoef}
    \mathcal{R}_{d, r} ~ = ~ \dfrac{1}{\Pq}\sum_{\substack{\{m_e\geq 0\}, \, e\neq d \\ K_d\leq r}}\dfrac{(-1)^{r-K_d}\,q^{\left(r-K_d\right)\left(r-K_d+1\right)/2}}{\left(q ; q\right)_{r-K_d}}\;\prod_{e\neq d}\dfrac{a^{m_e}_e}{\left(q ; q\right)_{m_e}}\prod_{\substack{\{e, e'\} \, : \, e\crosses e' \\ e, e' \neq d}} q^{m_e m_{e'}} \, .
\end{equation}
The condition $K_d \leq r$ limits the total power of the variables of the channels that cross $d$ to $r$. In these variables $\mathcal{R}_{d, r}$ is a polynomial of degree at most $r$. Its coefficients are functions of the variables of the channels that do not cross $d$, whose multiplicities are not restricted.

\subsection{The lowest pole}\label{sec:lowest}

The combinatorial restriction on the residues becomes transparent at the lowest pole. At $r = 0$ only the configurations with $K_d = 0$ contribute, in which no chord crosses $d$. The diagonal $d = \left(i, j\right)$ cuts the polygon into two polygons, with the vertices $i, i+1, \ldots, j$ and $j, j+1, \ldots, i$. Their numbers of vertices $N_L$ and $N_R$ add up to $N + 2$. The diagonals of the $N$-gon that do not cross $d$ are the diagonals of the two smaller polygons, of which $d$ itself is a side. A diagonal of one does not cross a diagonal of the other. With $m_e = 0$ for all $e\crosses d$, the sum in \eqref{eqn:polecoef} therefore factorises into the sums \eqref{eqn:master} of the two polygons, and
\begin{equation}\label{eqn:factor}
    \Pq\,\lim_{a_d\rightarrow 1}\left(1 - a_d\right)\F_N\left(\mathbf{a} ; q\right) ~ = ~ \F_{N_L}\left(\mathbf{a}_L ; q\right)\,\F_{N_R}\left(\mathbf{a}_R ; q\right) \, , \qquad N_L + N_R ~ = ~ N + 2 \, ,
\end{equation}
where $\mathbf{a}_L$ and $\mathbf{a}_R$ are the channel variables of the diagonals of the two polygons. This is the factorisation of the amplitude on its lowest pole into two amplitudes with fewer particles. The cut channel is an external leg of each of them.

The sides of the polygon have the same poles as the channels. Each factor in front of \eqref{eqn:legs} is of the form $1/\left(x ; q\right)_\infty$, with simple poles at $x = q^{-r}$, the values \eqref{eqn:polepositions}. By \eqref{eqn:coef} with $K = 0$ and $r = 0$, the coefficient of its lowest pole is $\lim_{x\rightarrow 1}\left(1 - x\right)/\left(x ; q\right)_\infty = 1/\Pq$, which is the constant in \eqref{eqn:factor}. The function $\F_N$ is therefore the coefficient of the lowest pole of the trace in all $N$ sides,
\begin{equation}\label{eqn:amputate}
    \F_N\left(\{b_{ij}\}_{\left(i, j\right)\in\D} ; q\right) ~ = ~ \Pq^{N}\,\lim_{b_{12}, \ldots, b_{N1}\rightarrow 1}\;\prod_{i=1}^{N}\left(1 - b_{i, i+1}\right)\,\Igl_N\left(\mathbf{b}\right) \, ,
\end{equation}
where the limit is taken in the continuation \eqref{eqn:legs} of the trace in the weights of the sides. More generally, by \eqref{eqn:Fsummed} the variable of a channel $d$ enters $\F_N$ only through the function of two intervals at the argument $a_d\,q^{K_d}$. Every diagonal carries this function, with its variable multiplied by $q$ for each chord that crosses it. A side cannot be crossed, which is why the sides factor out in \eqref{eqn:legs}. Near $a_d = 1$, \eqref{eqn:factor} reads $\F_N \simeq \F_{N_L}\left(\mathbf{a}_L ; q\right)\,\Igl_2\left(a_d\right)\,\F_{N_R}\left(\mathbf{a}_R ; q\right)$ with $\Igl_2\left(x\right) = 1/\left(x ; q\right)_\infty$: two amplitudes joined by the function of two intervals of the cut channel. The comparison of the sides with external particles holds at the lowest level only. The higher poles of a side in \eqref{eqn:legs} multiply the same function $\F_N$, whereas the coefficient \eqref{eqn:polecoef} of a higher pole of a diagonal involves the chords that cross it.

At $r = 1$ there are two kinds of configurations, with $K_d = 0$ and with $K_d = 1$. Their coefficients in \eqref{eqn:polecoef} are $- q/\left(1-q\right)$ and $1$, of opposite sign. The coefficient of the pole at a level $r \geq 1$ is thus a sum over the allowed numbers of crossing chords, and a level does not correspond to a definite number of them.

\subsection{Four and five points}\label{sec:fourfive}

\paragraph{Four points.} Write $a = a_{13}$ and $b = a_{24}$. The two diagonals cross, as in \figref{fig:bundles}, and $K_{13} = m_{24}$. Summing over $m_{13}$ with \eqref{eqn:onesum}, and using $1/\left(a\,q^n ; q\right)_\infty = \left(a ; q\right)_n/\left(a ; q\right)_\infty$,
\begin{equation}\label{eqn:four}
    \F_4\left(a, b ; q\right) ~ = ~ \dfrac{1}{\left(a ; q\right)_\infty}\sum_{n\geq 0}\dfrac{\left(a ; q\right)_n\,b^n}{\left(q ; q\right)_n} ~ = ~ \dfrac{\left(ab ; q\right)_\infty}{\left(a ; q\right)_\infty\left(b ; q\right)_\infty} \, .
\end{equation}
The last step is the $q$-binomial theorem \cite{gasper}, $\sum_n\left(a ; q\right)_n b^n/\left(q ; q\right)_n = \left(ab ; q\right)_\infty/\left(b ; q\right)_\infty$. To derive it, call the sum $f\left(b\right)$. Then $f\left(b\right) - f\left(qb\right) = \sum_{n\geq 1}\left(a ; q\right)_n b^n/\left(q ; q\right)_{n-1}$, and with $\left(a ; q\right)_{n+1} = \left(a ; q\right)_n\left(1 - a\,q^n\right)$ this is $b\,f\left(b\right) - ab\,f\left(qb\right)$. Hence $f\left(b\right) = f\left(qb\right)\left(1 - ab\right)/\left(1 - b\right)$, and iterating with $f\left(0\right) = 1$ gives the result. The closed form \eqref{eqn:four} agrees with the Askey--Wilson integral \eqref{eqn:askeywilson}. At the first two levels, \eqref{eqn:polecoef} gives
\begin{equation}\label{eqn:fourres}
    \Pq\,\mathcal{R}_{13, 0} ~ = ~ 1 \, , \qquad \Pq\,\mathcal{R}_{13, 1} ~ = ~ - \dfrac{q}{1-q} + \dfrac{b}{1-q} \, .
\end{equation}
The same values follow from \eqref{eqn:four} directly. At the level one, the constant term comes from the diagrams without a chord in the bundle $24$, and the term linear in $b$ from the diagrams with exactly one.

The first form of \eqref{eqn:four} is also the expansion of the half-index of three-dimensional SQED in the monopole charge, Eq.~(2.8) of \cite{Ambrosino:2026ddt}, with $a$ and $b$ the fugacities of the axial and the topological symmetry, and the closed form is its mirror dual, Eq.~(2.16) there.

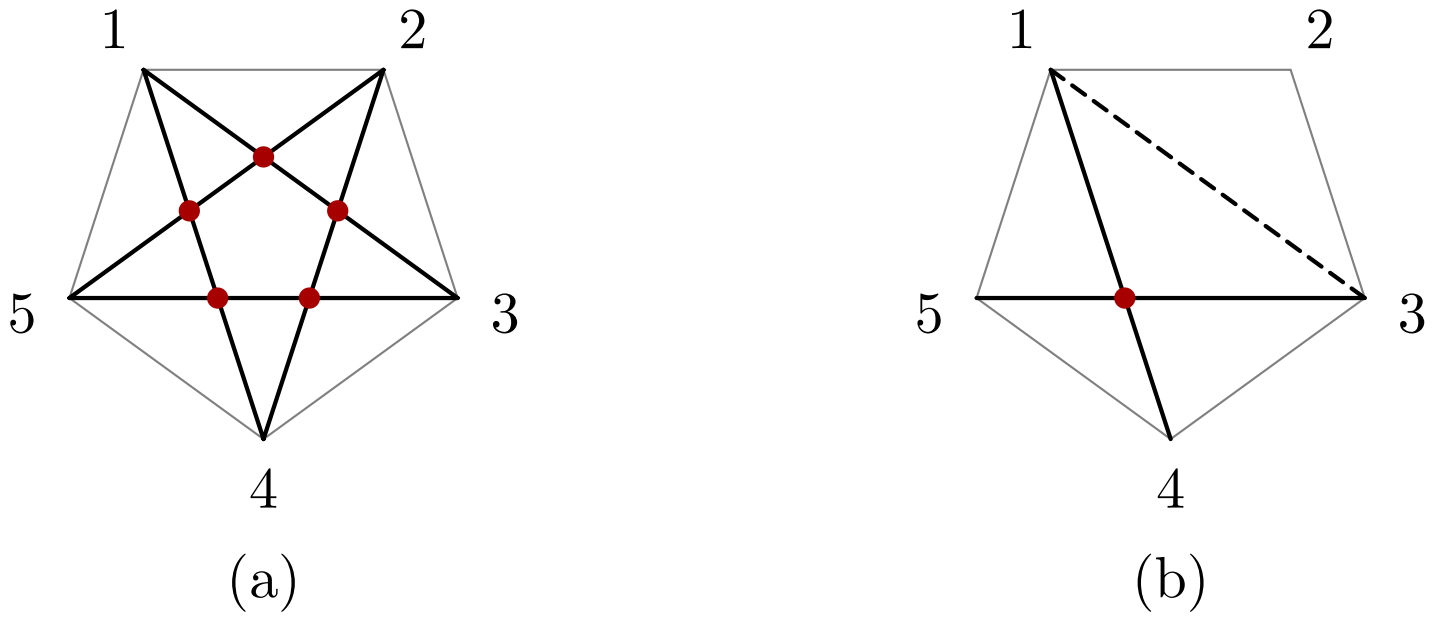
\begin{figure}[h!]
\centering
\begin{tikzpicture}[scale=1, line cap=round, font=\small]
\begin{scope}[xshift=-3.0cm]
\foreach \i in {1,...,5}{\coordinate (p\i) at (198-72*\i:1.35);\node at (198-72*\i:1.68){$\i$};}
\draw[gray] (p1)--(p2)--(p3)--(p4)--(p5)--cycle;
\draw[thick] (p1)--(p3) (p2)--(p4) (p3)--(p5) (p1)--(p4) (p2)--(p5);
\foreach \p in {90,18,-54,-126,162}{\fill[red!65!black] (\p:0.516) circle (2pt);}
\node at (0,-2.3) {(a)};
\end{scope}
\begin{scope}[xshift=3.0cm]
\foreach \i in {1,...,5}{\coordinate (p\i) at (198-72*\i:1.35);\node at (198-72*\i:1.68){$\i$};}
\draw[gray] (p1)--(p2)--(p3)--(p4)--(p5)--cycle;
\draw[thick, densely dashed] (p1)--(p3);
\draw[thick] (p1)--(p4) (p3)--(p5);
\fill[red!65!black] (-126:0.516) circle (2pt);
\node at (0,-2.3) {(b)};
\end{scope}
\end{tikzpicture}
\caption{The diagonals of the pentagon. (a) Each diagonal crosses two of the others. The five crossings, marked by dots, are the five terms in the exponent of \eqref{eqn:fivecycle}, and the diagonal $13$ is crossed by $24$ and $25$. (b) The lowest pole in the channel $13$. The bundles $24$ and $25$ are empty, and the diagonal $13$, drawn dashed, cuts the pentagon into the triangle $123$ and the quadrilateral $1345$. The diagonals $14$ and $35$ of the quadrilateral remain, and the sum over their multiplicities is $\F_4\left(a_{14}, a_{35} ; q\right)$.}
\label{fig:pentagon}
\end{figure}

\paragraph{Five points.} Take the channel $13$. The diagonals that cross it are $24$ and $25$, as shown in \figref{fig:pentagon}(a). At the lowest pole both bundles are empty, and the cut leaves the triangle $123$ and the quadrilateral $1345$, whose diagonals are $14$ and $35$, as in \figref{fig:pentagon}(b). With $\F_3 = 1$, \eqref{eqn:factor} gives
\begin{equation}
    \Pq\,\mathcal{R}_{13, 0} ~ = ~ \F_4\left(a_{14}, a_{35} ; q\right) ~ = ~ \dfrac{\left(a_{14}\,a_{35} ; q\right)_\infty}{\left(a_{14} ; q\right)_\infty\left(a_{35} ; q\right)_\infty} \, .
\end{equation}
Unlike the four-point coefficient, this is itself a function with poles at every level. Taking a second pole, in $a_{14}$ or in $a_{35}$, cuts the quadrilateral into two triangles.

\paragraph{Five points in closed form.} The five diagonals of the pentagon cross in a cycle, as in \figref{fig:pentagon}(a). In the order $13$, $24$, $35$, $14$, $25$ each diagonal crosses the next one, the last crosses the first, and there are no other crossings. The sum \eqref{eqn:master} is therefore
\begin{equation}\label{eqn:fivecycle}
    \F_5\left(\mathbf{a} ; q\right) ~ = ~ \sum_{\{m_d\geq 0\}}\;\prod_{d\in\D}\dfrac{a^{m_d}_d}{\left(q ; q\right)_{m_d}}\;\,q^{\,m_{13}m_{24} + m_{24}m_{35} + m_{35}m_{14} + m_{14}m_{25} + m_{25}m_{13}} \, .
\end{equation}
We need one more identity. For $\left|b\right| < 1$ and $\left|z\right| < 1$,
\begin{equation}\label{eqn:heine}
    \sum_{n\geq 0}\dfrac{\left(a ; q\right)_n\left(b ; q\right)_n}{\left(q ; q\right)_n\left(c ; q\right)_n}\,z^n ~ = ~ \dfrac{\left(b ; q\right)_\infty\left(az ; q\right)_\infty}{\left(c ; q\right)_\infty\left(z ; q\right)_\infty}\,\sum_{n\geq 0}\dfrac{\left(c/b ; q\right)_n\left(z ; q\right)_n}{\left(q ; q\right)_n\left(az ; q\right)_n}\,b^n \, ,
\end{equation}
which is Heine's transformation \cite{gasper}. To derive it, write 
\begin{equation}
    \dfrac{\left(b ; q\right)_n}{\left(c ; q\right)_n} ~ = ~ \dfrac{\left(b ; q\right)_\infty\left(c\,q^n ; q\right)_\infty}{\left(c ; q\right)_\infty\left(b\,q^n ; q\right)_\infty} \, ,
\end{equation}
and expand the ratio that depends on $n$ with the $q$-binomial theorem,
\begin{equation}
    \dfrac{\left(c\,q^n ; q\right)_\infty}{\left(b\,q^n ; q\right)_\infty} ~ = ~ \sum_m \dfrac{\left(c/b ; q\right)_m\left(b\,q^n\right)^m}{\left(q ; q\right)_m} \, .
\end{equation}
The sum over $n$ is then again of the form of the $q$-binomial theorem, 
\begin{equation}
    \sum_n \dfrac{\left(a ; q\right)_n\left(z\,q^m\right)^n}{\left(q ; q\right)_n} ~ = ~ \dfrac{\left(az\,q^m ; q\right)_\infty}{\left(z\,q^m ; q\right)_\infty} = \dfrac{\left(az ; q\right)_\infty\left(z ; q\right)_m}{\left(z ; q\right)_\infty\left(az ; q\right)_m} \, ,
\end{equation}
which gives \eqref{eqn:heine} with $m$ as the summation index on the right.

We now carry out four of the five sums in \eqref{eqn:fivecycle}. The sums over $m_{25}$ and $m_{24}$ are of the form \eqref{eqn:onesum}, with $K_{25} = m_{13} + m_{14}$ and $K_{24} = m_{13} + m_{35}$. With $1/\left(x\,q^n ; q\right)_\infty = \left(x ; q\right)_n/\left(x ; q\right)_\infty$ and $\left(x ; q\right)_{m+n} = \left(x ; q\right)_m\left(x\,q^m ; q\right)_n$ they give
\begin{equation}
    \dfrac{\left(a_{25} ; q\right)_{m_{13}}\left(a_{25}\,q^{m_{13}} ; q\right)_{m_{14}}}{\left(a_{25} ; q\right)_\infty}\;\dfrac{\left(a_{24} ; q\right)_{m_{13}}\left(a_{24}\,q^{m_{13}} ; q\right)_{m_{35}}}{\left(a_{24} ; q\right)_\infty} \, .
\end{equation}
The remaining weight of the crossings is $q^{m_{35}m_{14}}$. The sum over $m_{35}$ is the $q$-binomial theorem,
\begin{align}
    \sum_{m_{35}\geq 0}\dfrac{\left(a_{24}\,q^{m_{13}} ; q\right)_{m_{35}}}{\left(q ; q\right)_{m_{35}}}\left(a_{35}\,q^{m_{14}}\right)^{m_{35}} ~ &= ~ \dfrac{\left(a_{24}a_{35}\,q^{m_{13}+m_{14}} ; q\right)_\infty}{\left(a_{35}\,q^{m_{14}} ; q\right)_\infty} \nonumber \\
    &= ~ \dfrac{\left(a_{24}a_{35}\,q^{m_{13}} ; q\right)_\infty\left(a_{35} ; q\right)_{m_{14}}}{\left(a_{35} ; q\right)_\infty\left(a_{24}a_{35}\,q^{m_{13}} ; q\right)_{m_{14}}} \, .
\end{align}
The sum over $m_{14}$ is now of the form of the left-hand side of \eqref{eqn:heine}, with $a = a_{35}$, $b = a_{25}\,q^{m_{13}}$, $c = a_{24}a_{35}\,q^{m_{13}}$ and $z = a_{14}$,
\begin{align}
    & \sum_{m_{14}\geq 0}\dfrac{\left(a_{35} ; q\right)_{m_{14}}\left(a_{25}\,q^{m_{13}} ; q\right)_{m_{14}}}{\left(q ; q\right)_{m_{14}}\left(a_{24}a_{35}\,q^{m_{13}} ; q\right)_{m_{14}}}\,a^{m_{14}}_{14} \nonumber \\
    & \qquad = ~ \dfrac{\left(a_{25}\,q^{m_{13}} ; q\right)_\infty\left(a_{14}a_{35} ; q\right)_\infty}{\left(a_{24}a_{35}\,q^{m_{13}} ; q\right)_\infty\left(a_{14} ; q\right)_\infty}\,\sum_{n\geq 0}\dfrac{\left(a_{24}a_{35}/a_{25} ; q\right)_n\left(a_{14} ; q\right)_n}{\left(q ; q\right)_n\left(a_{14}a_{35} ; q\right)_n}\left(a_{25}\,q^{m_{13}}\right)^n \, .
\end{align}
The factors $\left(a_{24}a_{35}\,q^{m_{13}} ; q\right)_\infty$ cancel, and $\left(a_{25} ; q\right)_{m_{13}}\left(a_{25}\,q^{m_{13}} ; q\right)_\infty = \left(a_{25} ; q\right)_\infty$. The multiplicity $m_{13}$ then appears only in $a^{m_{13}}_{13}\left(a_{24} ; q\right)_{m_{13}}q^{n m_{13}}/\left(q ; q\right)_{m_{13}}$, and its sum is once more the $q$-binomial theorem, 
\begin{equation}
    \dfrac{\left(a_{13}a_{24}\,q^n ; q\right)_\infty}{\left(a_{13}\,q^n ; q\right)_\infty} = \dfrac{\left(a_{13}a_{24} ; q\right)_\infty\left(a_{13} ; q\right)_n}{\left(a_{13} ; q\right)_\infty\left(a_{13}a_{24} ; q\right)_n} \, .
\end{equation}
Collecting the factors, and using \eqref{eqn:four},
\begin{equation}\label{eqn:five}
    \F_5\left(\mathbf{a} ; q\right) ~ = ~ \F_4\left(a_{13}, a_{24} ; q\right)\,\F_4\left(a_{14}, a_{35} ; q\right)\,\sum_{n\geq 0}\dfrac{\left(a_{13} ; q\right)_n\left(a_{14} ; q\right)_n\left(a_{24}a_{35}/a_{25} ; q\right)_n}{\left(q ; q\right)_n\left(a_{13}a_{24} ; q\right)_n\left(a_{14}a_{35} ; q\right)_n}\;a^n_{25} \, .
\end{equation}
The sum is a basic hypergeometric series ${}_3\phi_2$ with the argument $a_{25}$ \cite{gasper}. It converges for $\left|a_{25}\right| < 1$.

The poles in $a_{13}$, $a_{24}$, $a_{14}$ and $a_{35}$ are those of the two factors in front. As $a_{13} \rightarrow 1$ every term of the sum with $n \geq 1$ vanishes, because $\left(a_{13} ; q\right)_n$ contains the factor $1 - a_{13}$, and $\Pq\lim\left(1 - a_{13}\right)\F_5 = \F_4\left(a_{14}, a_{35} ; q\right)$, as found above. The poles in $a_{25}$ arise from the divergence of the sum. As $n \rightarrow \infty$ the coefficient of $a^n_{25}$ tends to a constant, which at $a_{25} = 1$ is $\left(a_{13} ; q\right)_\infty\left(a_{14} ; q\right)_\infty\left(a_{24}a_{35} ; q\right)_\infty/\Pq\left(a_{13}a_{24} ; q\right)_\infty\left(a_{14}a_{35} ; q\right)_\infty$. Hence $\Pq\lim\left(1 - a_{25}\right)\F_5 = \F_4\left(a_{24}, a_{35} ; q\right)$, in agreement with \eqref{eqn:factor} for the triangle $125$ and the quadrilateral $2345$.

The sum \eqref{eqn:fivecycle} is invariant under the rotation $i \rightarrow i + 1$ of the labels, which moves each diagonal of the list to the next one. The form \eqref{eqn:five} singles out the channel $25$. Its four rotations are four further expressions for the same function, each with another channel as the argument of the series. Their equality is the statement that the five-point amplitude is the same function in all five channels. In the chord sum this is manifest. For the series it is a transformation of ${}_3\phi_2$, with which Romans established the duality of the five-point amplitude \cite{Romans:1988qs, Romans:1989di, Geiser:2023qqq}.

Up to a factor that does not depend on the kinematics, \eqref{eqn:five} is the five-point amplitude in the form of Eq.~(4.18) of \cite{Geiser:2023qqq}. That equation is written in the base $Q = 1/q$, with the labels of the footnote in \secref{sec:amplitude} and the variables $\sigma_I = \ln a_I/\ln Q$. Since $\left(x ; Q\right)_n = \left(-x\right)^n Q^{n\left(n-1\right)/2}\left(1/x ; q\right)_n$, a series ${}_3\phi_2$ in the base $Q$ with the parameters $A, B, C$ in the numerator, $D, E$ in the denominator and the argument $z$ is the series in the base $q$ with the inverse parameters and the argument $ABCz/DEQ$. For the parameters of that equation, $1/a_{13}$, $1/a_{14}$, $a_{25}/a_{24}a_{35}$, $1/a_{13}a_{24}$, $1/a_{14}a_{35}$ and $z = Q$, this is the sum in \eqref{eqn:five}. The $q$-gamma functions and the power of $Q$ in front of it are $\left(\left(1-q\right)\Pq\right)^2\F_4\left(a_{13}, a_{24} ; q\right)\F_4\left(a_{14}, a_{35} ; q\right)$, by the same steps that relate Eq.~(4.5) of \cite{Geiser:2023qqq} to \eqref{eqn:four}.

On the locus $a_{ij} = z_i z_j$, \eqref{eqn:spectral} and \eqref{eqn:five} evaluate the integral of five functions \eqref{eqn:wave} over the energy. This integral is Theorem~3.5 of \cite{ISMAIL1987379}.

\subsection{The poles and the sources}\label{sec:polesources}

The poles \eqref{eqn:polepositions} lie at $a_d \geq 1$, outside the polydisk in which the sum \eqref{eqn:master} converges. With a single Hamiltonian, $a_{ij} = z_i z_j = q^{-r}$ requires $\left|z_i\right| \geq 1$ or $\left|z_j\right| \geq 1$, outside the region in which the coherent sums converge. With the probes of \secref{sec:gram}, $\left|a_{ij}\right| \leq t^2 < 1$. In both realisations the poles are singularities of the analytic continuation of the trace in its sources. They are not singularities in the energy of the SYK model, which is integrated over in \eqref{eqn:spectral}.

\section{Unitarity, the accumulating spectrum and the bulk}\label{sec:physical}
 
The BCR amplitude has now been obtained as an averaged trace of operators of the double-scaled SYK model. We first explain why a trace in a unitary quantum mechanics can equal an amplitude that is not unitary. We then show that at four points a trace with two further operators gives the Coon amplitude with an accumulating spectrum. Finally, we express the trace with a single Hamiltonian in the gravitational description, and say what a geometric interpretation still requires.

\subsection{Unitarity}\label{sec:unitarity}

With a single Hamiltonian, the insertion $\mathcal{B}_z\left(H\right)$ is a function of the Hamiltonian of the model. For real $0 < z < 1$ its wavefunction \eqref{eqn:wave} is real. All insertions are diagonal in the same energy basis, and the quantity \eqref{eqn:ordinaryBCR} is the averaged trace of their product, multiplied by the explicit factor of the adjacent pairs. It is the BCR amplitude at $a_{ij} = z_i z_j$ for every $N$. In \eqref{eqn:gramBCR} the insertions are functions of different SYK operators on the same fermions, and the statistics of their couplings supply the independent channel variables. Both are traces with specified insertions. Neither of them is a scattering amplitude of the SYK model, and neither requires an interaction whose perturbative expansion would produce a relativistic amplitude.

Every operator $H_\alpha$ is Hermitian for real couplings, so each member of the ensemble evolves unitarily. The averaged trace is positive in the sense that $\mathbb{E}\operatorname{tr}\big(O^\dagger O\big) \geq 0$ for any operator $O$. Unitarity of a relativistic scattering amplitude is a different condition. It requires that the residue of a pole in elastic scattering, expanded in partial waves, has coefficients that are sums of squares of couplings to intermediate particles of positive norm. Read in this way, the four-point Coon amplitude with $Q > 1$ is not unitary \cite{Geiser:2023qqq, Geiser:2022icl}.\footnote{The other range of the parameter is treated in \secref{sec:fourless}.} There is no contradiction. In the trace the energy of the SYK model is integrated over, and a pole of the BCR amplitude arises when a source is continued to $a_d = q^{-r}$. Its coefficient \eqref{eqn:polecoef} is a function of the remaining sources, and nothing requires it to have a positive expansion in partial waves. The same analytic function can therefore occur in a unitary quantum mechanics, although it is not interpreted as a relativistic scattering amplitude.

\subsection{The accumulating spectrum at four points}\label{sec:fourless}

In \eqref{eqn:mand} the channel variable is linear in the invariant, and the parameter of the amplitude is $Q = 1/q > 1$. The trace determines the function $\F_N$ of the channel variables. It does not fix how they depend on the invariants. With a different relation, the same function at four points is the Coon amplitude whose parameter is $q$ itself.

For a parameter $0 < q < 1$ the masses of the Coon amplitude are
\begin{equation}\label{eqn:lessmasses}
    \tilde{m}^2_r ~ = ~ m^2_0 + \mu^2\,\dfrac{1 - q^r}{1 - q} \, , \qquad r ~ = ~ 0, 1, 2, \ldots \, ,
\end{equation}
which is \eqref{eqn:masslevels} with $Q$ replaced by $q$. They accumulate at $m^2_0 + \mu^2/\left(1-q\right)$. Define
\begin{equation}\label{eqn:lesssigma}
    \sigma_d ~ \coloneqq ~ 1 + \left(q - 1\right)\dfrac{s_d - m^2_0}{\mu^2} \, ,
\end{equation}
so that $\sigma_d = q^r$ at $s_d = \tilde{m}^2_r$. The four-point Coon amplitude for this range of the parameter, in the form of \cite{Figueroa:2022onw} and in units with $\mu^2 = 1$, is $\left(q - 1\right)\Pq\,\mathcal{A}_q$ with
\begin{equation}\label{eqn:lesscoon}
    \mathcal{A}_q\left(s_{13}, s_{24}\right) ~ = ~ q^{\,\ln\sigma_{13}\,\ln\sigma_{24}/\ln^2 q}\;\prod_{n=0}^{\infty}\dfrac{\sigma_{13}\,\sigma_{24} - q^n}{\left(\sigma_{13} - q^n\right)\left(\sigma_{24} - q^n\right)} \, .
\end{equation}
Dividing the numerator of each factor by $\sigma_{13}\sigma_{24}$, and the two factors of its denominator by $\sigma_{13}$ and $\sigma_{24}$, the product is $\left(1/\sigma_{13}\sigma_{24} ; q\right)_\infty/\left(1/\sigma_{13} ; q\right)_\infty\left(1/\sigma_{24} ; q\right)_\infty$. By \eqref{eqn:four} this is $\F_4$ at the channel variables
\begin{equation}\label{eqn:lessinvert}
    a_d ~ = ~ \dfrac{1}{\sigma_d} ~ \eqqcolon ~ q^{h_d} \, .
\end{equation}
With $\ln\sigma_d = - h_d\ln q$ the factor in front is $q^{h_{13}h_{24}}$, and
\begin{equation}\label{eqn:lessF}
    \mathcal{A}_q\left(s_{13}, s_{24}\right) ~ = ~ q^{h_{13}h_{24}}\;\F_4\left(q^{h_{13}}, q^{h_{24}} ; q\right) \, .
\end{equation}
Up to a factor that does not depend on the kinematics, this is also the extension of the four-point BCR amplitude to parameters below one, Eq.~(4.5) of \cite{Geiser:2023qqq}, which is written there with $q$-gamma functions. The parameter of this amplitude is the weight $q$ of an intersection of two chords. Invariants below the lowest pole have $\sigma_d > 1$, that is $0 < a_d < 1$, which is inside the region in which the chord sum converges. The poles $a_d = q^{-r}$ of $\F_4$ are at $\sigma_d = q^r$, which are the masses \eqref{eqn:lessmasses}.

The factor in front makes the coefficients of the poles polynomials in the invariant of the other channel. At $a_{13} = q^{-r}$ the ratio $\left(a_{13}a_{24} ; q\right)_\infty/\left(a_{24} ; q\right)_\infty$ in \eqref{eqn:four} is $\prod_{j=1}^{r}\left(1 - a_{24}\,q^{-j}\right)$, a polynomial of degree $r$ in $a_{24} = 1/\sigma_{24}$. At this pole $h_{13} = - r$, and the factor in front is $q^{-r h_{24}} = \sigma^{r}_{24}$. With \eqref{eqn:coef} for $K = 0$,
\begin{equation}\label{eqn:lessres}
    \Pq\,\lim_{\sigma_{13}\rightarrow q^r}\left(1 - \dfrac{q^r}{\sigma_{13}}\right)\mathcal{A}_q\left(s_{13}, s_{24}\right) ~ = ~ \prod_{j=1}^{r}\dfrac{\sigma_{24} - q^{-j}}{1 - q^{-j}} ~ = ~ \dfrac{\left(q\,\sigma_{24} ; q\right)_r}{\left(q ; q\right)_r} \, ,
\end{equation}
which is a polynomial of degree $r$ in $s_{24}$.

In the chord sum the factor in front completes a product. Inserting \eqref{eqn:master} for four points, with $m = m_{13}$ and $n = m_{24}$,
\begin{equation}\label{eqn:lesschords}
    \mathcal{A}_q\left(s_{13}, s_{24}\right) ~ = ~ \sum_{m, n \geq 0}\dfrac{q^{\left(m + h_{24}\right)\left(n + h_{13}\right)}}{\left(q ; q\right)_m\left(q ; q\right)_n} \, ,
\end{equation}
since $\left(m + h_{24}\right)\left(n + h_{13}\right) = mn + m\,h_{13} + n\,h_{24} + h_{13}h_{24}$. For non-negative integers $h_d$ the exponent is the number of crossings between $m + h_{24}$ chords along the diagonal $13$ and $n + h_{13}$ chords along the diagonal $24$. The channel variables then enter as fixed numbers of additional chords, and the factor $q^{h_{13}h_{24}}$ is the weight of the crossings among them. For general $h_d$ the three terms have the form of the weights of matter chords in the double-scaled SYK model, where the chord of an operator made of $p_A$ fermions contributes $q^{\Delta_A}$, with $\Delta_A = p_A/p$, for each crossing with a chord of the Hamiltonian, and $q^{\Delta_A\Delta_B}$ for a crossing with the chord of a second such operator, Eqs.~(2.9) and (2.10) of \cite{Berkooz:2018jqr}. The corresponding trace is the following. Let $O_A$ and $O_B$ be two operators of the form \eqref{eqn:syk} with $p_A$ and $p_B$ fermions in each term, both even, normalised such that $\mathbb{E}\operatorname{tr}O^2_A = \mathbb{E}\operatorname{tr}O^2_B = 1$, and with couplings that are independent of each other and of those of the probes. In the double-scaled limit $\Delta_A \coloneqq p_A/p$ and $\Delta_B \coloneqq p_B/p$ are held fixed. Let $H$ and $H'$ be two probes with orthogonal vectors, and consider, for $0 < t < 1$,
\begin{equation}\label{eqn:mattertrace}
    \mathcal{T}_t ~ \coloneqq ~ \lim_{\mathrm{DS}}\,\mathbb{E}\operatorname{tr}\Big[O_A\,\mathcal{B}_t\left(H\right)\,O_B\,\mathcal{B}_t\left(H'\right)\,\mathcal{B}_t\left(H\right)\,O_A\,\mathcal{B}_t\left(H'\right)\,O_B\Big] \, .
\end{equation}
The four coherent insertions are the intervals $1$, $2$, $3$ and $4$. Since $H$ and $H'$ have independent couplings, the only bundles are $13$ and $24$, and each chord carries $t^2$, as in \secref{sec:gram}. One chord joins the two insertions of $O_A$, and one chord joins those of $O_B$. Both ends of a chord of the bundle $13$ lie between the two insertions of $O_A$, and they lie on different sides of the chord of $O_B$. For a chord of the bundle $24$ it is the other way around, and the chords of $O_A$ and $O_B$ cross each other. With $m$ chords in the bundle $13$ and $n$ chords in the bundle $24$ there are thus $mn$ crossings of weight $q$, $n$ crossings of weight $q^{\Delta_A}$, $m$ crossings of weight $q^{\Delta_B}$ and one crossing of weight $q^{\Delta_A\Delta_B}$ \cite{Berkooz:2018jqr}. The proof of \eqref{eqn:bridge} is not affected by the two additional chords, because a pair inside a block is not crossed by a chord whose ends lie outside the block. Hence
\begin{equation}
    \mathcal{T}_t ~ = ~ \sum_{m, n\geq 0}\dfrac{t^{2\left(m+n\right)}\,q^{\left(m + \Delta_A\right)\left(n + \Delta_B\right)}}{\left(q ; q\right)_m\left(q ; q\right)_n} ~ = ~ q^{\Delta_A\Delta_B}\,\F_4\big(t^2 q^{\Delta_B}, t^2 q^{\Delta_A} ; q\big) \, .
\end{equation}
For positive $\Delta_A$ and $\Delta_B$ the sum converges at $t = 1$, and by \eqref{eqn:lesschords}
\begin{equation}
    \mathcal{A}_q\left(s_{13}, s_{24}\right) ~ = ~ \lim_{t\rightarrow 1}\mathcal{T}_t \qquad \text{at} \qquad \Delta_A ~ = ~ h_{24} \, , \quad \Delta_B ~ = ~ h_{13} \, .
\end{equation}
In this trace the invariants are carried by the numbers of fermions in the two additional operators, and the sources are fixed. Positive $h_d$ are the invariants below the lowest poles.

For each $q$ and $m_0$, Figueroa and Tourkine determined the largest number of dimensions in which the residues of \eqref{eqn:lesscoon} have positive partial-wave coefficients \cite{Figueroa:2022onw}. For $N \geq 5$ the relation \eqref{eqn:lessinvert} gives $\F_N$ the spectrum \eqref{eqn:lessmasses} in every channel, and the factorisation \eqref{eqn:factor} at the lowest pole holds as before. An $N$-point amplitude with this spectrum is not known, and the continuation of the BCR formula to this range is not consistent with factorisation at five points \cite{Geiser:2023qqq}. Whether a factor exists that plays the role of $q^{h_{13}h_{24}}$ for $N \geq 5$ is open.

\subsection{The bulk}\label{sec:bulk}

The trace with a single Hamiltonian and coherent sources has a precise expression in sine-dilaton gravity. Okuyama identified $B_z\left(\theta\right)$ of \eqref{eqn:wave} with the wavefunction of an end-of-the-world brane in the double-scaled SYK model \cite{Okuyama:2023byh}. The same wavefunction can be obtained from the quantisation of sine-dilaton gravity with a brane, in a particular limit of the parameters of the brane \cite{Blommaert:2025avl}. Their Eq.~(3.48) is \eqref{eqn:wave}, with their $q^2$ identified with our $q$ and their brane parameter $\e^{-i\Phi_h}$ identified with $z$, continued to real $0 < z < 1$. Writing $\langle B_z | \theta\rangle_{\mathrm{grav}}$ for this wavefunction, \eqref{eqn:spectral} reads
\begin{equation}\label{eqn:bulk}
    \Ahat^{(N)}_{1/q}\left(\{z_i z_j\}\right) ~ = ~ \left[\prod_{i=1}^{N}\left(z_i z_{i+1} ; q\right)_\infty\right]\int_0^\pi \dd\mu_q\left(\theta\right)\,\prod_{i=1}^{N}\langle B_{z_i} | \theta\rangle_{\mathrm{grav}} \, .
\end{equation}
The $N$ brane wavefunctions are evaluated at one common energy, multiplied, and integrated once with the measure \eqref{eqn:measure}. This is a quantity in the bulk Hilbert space, with a fixed measure and normalisation. It is not yet a gravitational path integral with $N$ branes. A geometric interpretation requires a rule for sewing the branes together, and such a rule has to explain two features of \eqref{eqn:bulk}. The product inside the integral is symmetric in the labels of the branes, while the factor in front singles out the adjacent pairs and carries the cyclic order.

For the probes of \secref{sec:probe}, the dictionary for a single brane supplies no bulk parameters that represent the overlaps $G_{ij}$ in \eqref{eqn:gramBCR}. Identifying such parameters would extend the bulk expression to independent channel variables.


\section{Field theory and the string as limits}\label{sec:limitingregimes}

The weight $q$ of a crossing interpolates between two regimes of the double-scaled SYK model, and the amplitude has a known counterpart in each of them. As $q \rightarrow 0$ only the chord diagrams without crossings contribute, and the moments of the Hamiltonian are those of a random matrix. We show that the sum over chords then becomes the sum over the planar tree diagrams of a scalar field in the adjoint representation with the interactions $\operatorname{tr}\phi^n$ for all $n \geq 3$, for any number of particles. As $q \rightarrow 1$ at low energies the model reduces to JT gravity \cite{Berkooz:2018jqr}. We show that the reduced gluing then becomes the Veneziano amplitude at four points and, term by term, the amplitude of Bardak\c{c}{\i} and Ruegg at five. At $q = 1$ the integral over the energy of \secref{sec:spectral} writes both as integrals over the density of states of JT gravity of products of wavefunctions of end-of-the-world branes.

\subsection{Random matrices and scalar field theory: $q \rightarrow 0$}\label{sec:free}
The limit $q \rightarrow 0$ is the limit $\lambda \rightarrow \infty$ of \eqref{eqn:DS}. Every crossing contributes a factor $q$ to the moments \eqref{eqn:moments}, so that only the pairings without crossings remain, and the moments are those of the semicircle law.

The same happens in the BCR amplitude. Consider two crossing diagonals $d$ and $e$ with chord
multiplicities $m_d$ and $m_e$. Their contribution to the crossing weight in \eqref{eqn:master} satisfies 
\begin{equation}
    \lim_{q \rightarrow 0} q^{m_d m_e}
    ~=~
    \begin{cases}
        1 \,, & m_d m_e = 0 \,,\\
        0 \,, & m_d m_e > 0 \,.
    \end{cases}
\end{equation}
In other words, two crossing bundles cannot simultaneously be occupied. We may therefore organise the sum over chord multiplicities according to the set of occupied diagonals,
\begin{equation}
    S ~\coloneqq~
    \left\{ d \in \D \,:\, m_d>0 \right\} \,,
\end{equation}
where no two diagonals in $S$ cross. Denoting the collection of all such sets, including the empty set, by $\mathfrak C_N$, and noting that $(q;q)_m \rightarrow 1$ as $q \rightarrow 0$, we obtain
\begin{equation}\label{eqn:qzero}
    \begin{aligned}
        \F_N(\mathbf a;0)
        ~&=~
        \sum_{S\in\mathfrak C_N}
        \prod_{d\in S}
        \sum_{m_d=1}^{\infty} a_d^{m_d}
        \\[4pt]
        ~&=~
        \sum_{S\in\mathfrak C_N}
        \prod_{d\in S}
        \frac{a_d}{1-a_d} \,.
    \end{aligned}
\end{equation}

The geometric series converges for $|a_d|<1$, with the
result elsewhere understood by analytic continuation.

Each configuration of non-crossing diagonals defines a dissection of the $N$-gon, which in turn admits a dual description in terms of a planar tree diagram. Each sub-polygon with $n$ sides corresponds to an $n$-valent interaction vertex, while each internal diagonal corresponds to an internal edge of the tree. The empty set corresponds to an $N$-point contact interaction.

\paragraph{The emergence of scalar propagators.}

From the perspective of the BCR amplitude, the limit $q \rightarrow 0$ corresponds to $Q \rightarrow \infty$. Following \cite{Geiser:2023qqq}, we take this limit while keeping $\Lambda^2\coloneqq\mu^2/Q$ fixed. Introducing the dimensionless Mandelstam variables
\begin{equation}
    \mathsf{s}_d
    ~\coloneqq~
    \frac{s_d-m_0^2}{\Lambda^2} \,,
\end{equation}
the channel variables defined in \eqref{eqn:mand} become
\begin{equation}
    a_d
    ~=~
    1+(1-q)\mathsf{s}_d
    ~\longrightarrow~
    1+\mathsf{s}_d \,.
\end{equation}
Consequently, the contribution of each occupied diagonal in \eqref{eqn:qzero} takes the form
\begin{equation}
    \frac{a_d}{1-a_d}
    ~\longrightarrow~
    -\left(1+\frac{1}{\mathsf{s}_d}\right) \,,
\end{equation}
and the amplitude becomes
\begin{equation}\label{eqn:qzeroexpanded}
    \F_N(\{1+\mathsf{s}_d\};0)
    ~=~
    \sum_{S\in\mathfrak C_N}
    (-1)^{|S|}
    \prod_{d\in S}
    \left(1+\frac{1}{\mathsf{s}_d}\right) \,.
\end{equation}
While the second term in each factor has the form of a scalar propagator, the first is independent of the Mandelstam variables. As a result, a given
product of propagators receives contributions from several distinct configurations of occupied diagonals. We now show that summing over these configurations assigns the same overall weight to every planar tree diagram, independently of its number of internal edges.

\paragraph{The sum over planar trees.}

Expanding the product in \eqref{eqn:qzeroexpanded}, we may organise the resulting terms according to the set $T\subseteq S$ of diagonals contributing a propagator. Since any subset of a set of non-crossing diagonals is itself non-crossing, we obtain

\begin{equation}
    \F_N(\{1+\mathsf{s}_d\};0)
    ~=~
    \sum_{T\in\mathfrak C_N}
    c_T
    \prod_{d\in T}\frac{1}{\mathsf{s}_d} \,,
\end{equation}
where 
\begin{equation}\label{eqn:treecoefficient}
    c_T
    ~\coloneqq~
    \sum_{\substack{S\in\mathfrak C_N\\S\supseteq T}}
    (-1)^{|S|} \,.
\end{equation}
As an illustration, consider the five-point amplitude. A pentagon admits one configuration with no diagonals, five configurations with a single diagonal, and five configurations with two non-crossing diagonals. The coefficient of the contact term is therefore $1-5+5=1$. Each individual diagonal belongs to two triangulations, such that the coefficient of a single propagator is $-1+2=1$. Finally, each
product of two compatible propagators occurs exactly once, with coefficient $1$. Thus, all planar tree diagrams contribute with the same weight. We now establish this result for arbitrary $N$.

To evaluate \eqref{eqn:treecoefficient}, consider a fixed set $T$ containing $k$ diagonals. These diagonals dissect the $N$-gon into $k+1$ polygons with $n_1,\ldots,n_{k+1}$ sides, satisfying
\begin{equation}
    \sum_{i=1}^{k+1} n_i ~=~ N+2k \,,
\end{equation}
where each internal diagonal is counted twice. Any set $S\supseteq T$ is obtained by independently choosing additional non-crossing diagonals within each of these polygons. The sum in
\eqref{eqn:treecoefficient} therefore factorises as
\begin{equation}\label{eqn:treefactorisation}
    c_T
    ~=~
    (-1)^k
    \prod_{i=1}^{k+1}
    \left[
    \sum_{S_i\in\mathfrak C_{n_i}}
    (-1)^{|S_i|}
    \right] \,.
\end{equation}
The remaining sums admit a simple geometric interpretation in terms of the associahedron
\cite{LEE1989551}. For an $n$-gon, configurations of $r$ mutually non-crossing diagonals are in one-to-one correspondence with the faces of dimension $n-3-r$ of the $(n-3)$-dimensional associahedron. Denoting the number of its $j$-dimensional faces by $f_j$, Euler's relation for convex polytopes gives
\begin{equation}
    \sum_{j=0}^{n-3}(-1)^j f_j ~=~ 1 \,,
\end{equation}
where the polytope itself is included. It follows that
\begin{equation}
    \sum_{S\in\mathfrak C_n}(-1)^{|S|}
    ~=~
    \sum_{r=0}^{n-3}(-1)^r f_{n-3-r}
    ~=~
    (-1)^{n-3} \,.
\end{equation}
Substituting this result into
\eqref{eqn:treefactorisation}, we find
\begin{equation}
    \begin{aligned}
        c_T
        ~&=~
        (-1)^{k+\sum_{i=1}^{k+1}(n_i-3)}
        \\[3pt]
        ~&=~
        (-1)^{k+N+2k-3(k+1)}
        \\[3pt]
        ~&=~
        (-1)^{N-3} \,,
    \end{aligned}
\end{equation}
independently of the choice of $T$. We therefore arrive at our final expression
\begin{equation}\label{eqn:fieldtheory}
    \F_N(\{1+\mathsf{s}_d\};0)
    ~=~
    (-1)^{N-3}
    \sum_{T\in\mathfrak C_N}
    \prod_{d\in T}\frac{1}{\mathsf{s}_d}
    \,.
\end{equation}
Up to a kinematics-independent normalisation, this is the ordered tree amplitude of a scalar field in the adjoint representation with interactions $\mathrm{tr}\,\phi^n$ for all $n\geq 3$, as given in Eq.~(5.16) of \cite{Geiser:2023qqq}. The same expression was obtained as the limit of the BCR amplitude for general $N$ in Eq.~(3.25) of \cite{Geiser:2023qqq}. Here its coefficients follow for every $N$ from Euler's relation for the associahedron.

\subsection{JT gravity and the open string: $q \rightarrow 1$}\label{sec:limit}

We now turn to the limit $q \rightarrow 1$, that is $\lambda \rightarrow 0$. We take it first in the closed forms of the reduced gluing at four and five points, and then in the integral over the energy \eqref{eqn:spectral}.

Recall that the poles of the BCR amplitude in each channel $d$ are located at $a_d=q^{-r}$, with $r$ a non-negative integer. As $q\rightarrow 1$, the poles at every fixed level approach $a_d=1$. In order to resolve the pole structure in this limit, we parametrise the channel variables as
\begin{equation}\label{eqn:hdef}
    a_d ~ = ~ q^{h_d}
    \qquad \text{with} \qquad
    h_d \quad \text{fixed} \, .
\end{equation}
The poles are then located at $h_d=-r$, independently of the deformation parameter. Furthermore, using
\eqref{eqn:mand} with $Q=1/q$, we find
\begin{equation}
    h_d
    ~ = ~
    -\dfrac{\ln a_d}{\ln Q}
    ~ = ~
    -\dfrac{
    \ln\left(1+(Q-1)
    \dfrac{s_d-m_0^2}{\mu^2}\right)
    }{\ln Q}
    ~ \longrightarrow ~
    -\dfrac{s_d-m_0^2}{\mu^2} \, .
\end{equation}
Thus, in the undeformed limit, $-h_d$ becomes a linear Regge trajectory.

To evaluate the amplitudes in this limit, it is convenient to express the infinite $q$-Pochhammer symbols in terms of the $q$-Gamma function,
\begin{equation}\label{eqn:qgamma}
    \Gamma_q(x)
    ~ \coloneqq ~
    \dfrac{\Pq(1-q)^{1-x}}{(q^x;q)_\infty}
    \, , \qquad
    \lim_{q\rightarrow 1^-}\Gamma_q(x)
    ~ = ~
    \Gamma(x) \, .
\end{equation}
Similarly, for the finite $q$-Pochhammer symbols,
we have
\begin{equation}\label{eqn:qpochlimit}
    \lim_{q\rightarrow 1^-}
    \dfrac{(q^x;q)_n}{(1-q)^n}
    ~ = ~
    \lim_{q\rightarrow 1^-}
    \prod_{j=0}^{n-1}
    \dfrac{1-q^{x+j}}{1-q}
    ~ = ~
    \prod_{j=0}^{n-1}(x+j)
    ~ = ~
    (x)_n \, ,
\end{equation}
where $(x)_n=\Gamma(x+n)/\Gamma(x)$ denotes the ordinary Pochhammer symbol. We will also make use of the $q$-Beta function,
\begin{equation}\label{eqn:qbeta}
    B_q(x,y)
    ~ \coloneqq ~
    \dfrac{\Gamma_q(x)\Gamma_q(y)}
    {\Gamma_q(x+y)}
    ~ \longrightarrow ~
    \dfrac{\Gamma(x)\Gamma(y)}
    {\Gamma(x+y)}
    ~ \eqqcolon ~
    B(x,y) \, .
\end{equation}

\paragraph{The four-point amplitude.}

Let us first consider the reduced gluing at four points. Substituting \eqref{eqn:hdef} into \eqref{eqn:four} and making use of \eqref{eqn:qgamma},
we obtain
\begin{equation}\label{eqn:venlimit}
    \begin{aligned}
        (1-q)\Pq\;
        \F_4\big(q^{h_{13}},q^{h_{24}};q\big)
        ~ & = ~
        (1-q)\Pq
        \dfrac{
        (q^{h_{13}+h_{24}};q)_\infty
        }{
        (q^{h_{13}};q)_\infty
        (q^{h_{24}};q)_\infty
        }
        \\[6pt]
        ~ & = ~
        \dfrac{
        \Gamma_q(h_{13})\Gamma_q(h_{24})
        }{
        \Gamma_q(h_{13}+h_{24})
        }
        \\[6pt]
        ~ & \longrightarrow ~
        B(h_{13},h_{24}) \, .
    \end{aligned}
\end{equation}
The resulting expression is the Veneziano amplitude \cite{Veneziano:1968yb}, with linear trajectories $-h_{13}$ and $-h_{24}$. Equivalently, using the Euler integral representation of the Beta function, we may write
\begin{equation}\label{eqn:venintegral}
    \mathcal A_{\rm Veneziano} ~ \coloneqq ~ B(h_{13},h_{24})
    ~ = ~ \int_0^1\dd x\; x^{h_{13}-1}(1-x)^{h_{24}-1} \, .
\end{equation}
This is the limit in which the four-point Coon amplitude reduces to the Veneziano amplitude
\cite{Coon:1969yw}.

\paragraph{The five-point amplitude.}

At five points the closed form \eqref{eqn:five} contains, in addition to the infinite $q$-Pochhammer symbols, the one sum that could not be carried out. Proceeding as in the four-point case, we may express the prefactor of this sum in terms of $q$-Beta functions. From \eqref{eqn:five}, we obtain
\begin{equation}\label{eqn:fiveqbeta}
    \begin{aligned}
        \big((1-q)\Pq\big)^2\F_5
        ~ & = ~
        B_q(h_{13},h_{24})
        B_q(h_{14},h_{35})
        \\[4pt]
        &\quad\times
        \sum_{n\geq 0}
        \dfrac{
        (q^{h_{13}};q)_n
        (q^{h_{14}};q)_n
        (q^{h_{34}};q)_n
        }{
        (q;q)_n
        (q^{h_{13}+h_{24}};q)_n
        (q^{h_{14}+h_{35}};q)_n
        }
        \;q^{nh_{25}} \, ,
    \end{aligned}
\end{equation}
where we have introduced the shorthand
\begin{equation}
    h_{34}
    ~ \coloneqq ~
    h_{24}+h_{35}-h_{25} \, .
\end{equation}
The pair $\left(3, 4\right)$ is a side of the pentagon and not a diagonal, so that $h_{34}$ is not a channel variable but a combination of three of them.

The sum in \eqref{eqn:fiveqbeta} is a basic hypergeometric series ${}_3\phi_2$. To understand its behaviour in the undeformed limit, consider a fixed term in the sum. By \eqref{eqn:qpochlimit}, each finite $q$-Pochhammer symbol contributes a factor of $(1-q)^n$, which cancels between the numerator and the denominator. Furthermore, $q^{nh_{25}}\rightarrow 1$ for fixed $n$, while $(q;q)_n/(1-q)^n\rightarrow n!$. Formally taking the limit term by term, we obtain
\begin{equation}\label{eqn:brlimit}
    \begin{aligned}
        \big((1-q)\Pq\big)^2\F_5
        ~ & \longrightarrow ~
        B(h_{13},h_{24})B(h_{14},h_{35})
        \\[4pt]
        &\quad\times
        \sum_{n\geq 0}
        \dfrac{
        (h_{13})_n(h_{14})_n(h_{34})_n
        }{
        n!\,(h_{13}+h_{24})_n
        (h_{14}+h_{35})_n
        }
        \\[6pt]
        ~ & = ~
        B(h_{13},h_{24})B(h_{14},h_{35})
        \\[4pt]
        &\quad\times
        {}_3F_2\left(
        \begin{matrix}
            h_{13},\,h_{14},\,h_{34}\\
            h_{13}+h_{24},\,h_{14}+h_{35}
        \end{matrix}
        \,;1\right) \, .
    \end{aligned}
\end{equation}
The resulting generalised hypergeometric series converges absolutely for $\operatorname{Re}(h_{25})>0$, since the difference between the sums of its lower
and upper parameters is
\begin{equation}
    (h_{13}+h_{24})+(h_{14}+h_{35})
    -(h_{13}+h_{14}+h_{34})
    ~ = ~ h_{25} \, .
\end{equation}

To make contact with the integral representation of the five-point string amplitude, we make use of the identity
\begin{equation}\label{eqn:betashift}
    \begin{aligned}
        \int_0^1\dd x\;
        x^{h+n-1}(1-x)^{h'-1}
        ~ & = ~
        B(h+n,h')
        \\[4pt]
        ~ & = ~
        B(h,h')\dfrac{(h)_n}{(h+h')_n} \, .
    \end{aligned}
\end{equation}
Applying \eqref{eqn:betashift} to each of the two Beta functions in \eqref{eqn:brlimit}, together with their corresponding ratios of Pochhammer symbols, the right-hand side of \eqref{eqn:brlimit}
becomes
\begin{equation}
    \begin{aligned}
        \int_0^1\!\!\int_0^1
        \dd x\,\dd y\;
        &x^{h_{13}-1}(1-x)^{h_{24}-1}
        y^{h_{14}-1}(1-y)^{h_{35}-1}
        \\[-1pt]
        &\times
        \sum_{n\geq 0}
        \dfrac{(h_{34})_n}{n!}(xy)^n \, .
    \end{aligned}
\end{equation}
For positive $h_d$ and $h_{34}$ all terms are positive, so that the sum may be taken inside the integrals. The remaining sum can then be performed using the generalised binomial theorem, 
\begin{equation}
    \sum_{n\geq 0}
    \dfrac{(h_{34})_n}{n!}(xy)^n
    ~ = ~
    (1-xy)^{-h_{34}} \, .
\end{equation}
We thus recover the five-point amplitude of Bardak\c{c}{\i} and Ruegg
\cite{Bardakci:1968rse},
\begin{equation}\label{eqn:brintegral}
    \begin{aligned}
        \mathcal A_{\rm BR}
        ~ = ~
        \int_0^1\!\!\int_0^1
        \dd x\,\dd y\;
        &x^{h_{13}-1}(1-x)^{h_{24}-1}
        \\[-1pt]
        &\times
        y^{h_{14}-1}(1-y)^{h_{35}-1}
        (1-xy)^{-h_{34}} \, ,
    \end{aligned}
\end{equation}
with linear trajectories $-h_d$.

\paragraph{The spectral representation and JT gravity.}

We now obtain the same amplitudes from the integral over the energy \eqref{eqn:spectral}, which holds for a single Hamiltonian. We parametrise the sources and the angle $\theta$ as
\begin{equation}\label{eqn:jtscaling}
    z_i ~ = ~ q^{c_i} \, ,
    \qquad
    \theta ~ = ~ \lambda k \, ,
    \qquad
    \lambda ~ = ~ -\ln q \, ,
\end{equation}
where $\lambda$ is the double-scaling parameter introduced in \eqref{eqn:DS}. The channel variables are then given by
\begin{equation}
    a_{ij}
    ~ = ~
    z_i z_j
    ~ = ~
    q^{c_i+c_j} \, ,
    \qquad
    h_{ij} ~ = ~ c_i+c_j \, .
\end{equation}
As discussed in \secref{sec:locus}, this parametrisation allows us to vary all the channel variables independently at four and five points.
Using $z_i\e^{\pm i\theta}=q^{c_i\mp ik}$, together with the definition of the $q$-Gamma function in \eqref{eqn:qgamma}, the coherent state wavefunctions \eqref{eqn:wave} become
\begin{equation}\label{eqn:qbranewave}
    \begin{aligned}
        B_{z_i}(\theta)
        ~ & = ~
        \dfrac{1}{
        (q^{c_i+ik};q)_\infty
        (q^{c_i-ik};q)_\infty
        }
        \\[4pt]
        ~ & = ~
        \dfrac{(1-q)^{2c_i-2}}{\Pq^2}
        \left|\Gamma_q(c_i+ik)\right|^2 \, .
    \end{aligned}
\end{equation}
Similarly, the spectral measure \eqref{eqn:measure} takes the form
\begin{equation}\label{eqn:qjtmeasure}
    \begin{aligned}
        \dd\mu_q(\theta)
        ~ & = ~
        \dfrac{\lambda\,\dd k}{2\pi}
        \Pq\,(q^{2ik};q)_\infty
        (q^{-2ik};q)_\infty
        \\[4pt]
        ~ & = ~
        \dfrac{\lambda\,\dd k}{2\pi}
        \dfrac{\Pq^3(1-q)^2}
        {|\Gamma_q(2ik)|^2} \, ,
    \end{aligned}
\end{equation}
where $0\leq k\leq\pi/\lambda$. Finally, the contribution associated with each side of the polygon can be written as
\begin{equation}
    (z_i z_{i+1};q)_\infty
    ~ = ~
    \dfrac{
    \Pq(1-q)^{1-c_i-c_{i+1}}
    }{
    \Gamma_q(c_i+c_{i+1})
    } \, .
\end{equation}

Substituting these expressions into \eqref{eqn:spectral} and collecting the powers of $(1-q)$ and $\Pq$, we obtain
\begin{equation}\label{eqn:spectralgamma}
    \begin{aligned}
        &\big((1-q)\Pq\big)^{N-3}
        \Ahat^{(N)}_{1/q}
        \big(\{q^{c_i+c_j}\}\big)
        \\[4pt]
        &\qquad = ~
        \dfrac{\lambda}{1-q}
        \int_0^{\pi/\lambda}
        \dfrac{\dd k}{2\pi}\;
        \dfrac{1}{|\Gamma_q(2ik)|^2}
        \prod_{i=1}^{N}
        \dfrac{
        |\Gamma_q(c_i+ik)|^2
        }{
        \Gamma_q(c_i+c_{i+1})
        } \, ,
    \end{aligned}
\end{equation}
with $c_{N+1}\equiv c_1$. We emphasise that \eqref{eqn:spectralgamma} is an exact identity for $0<q<1$ and arbitrary $N\geq 3$, subject to the restriction $h_{ij}=c_i+c_j$. The factors $\left(1-q\right)\Pq$ in \eqref{eqn:venlimit} and \eqref{eqn:fiveqbeta} are the cases $N = 4$ and $N = 5$ of the factor on the left-hand side.

Let us now examine the behaviour of \eqref{eqn:spectralgamma} as $q\rightarrow 1$. Keeping $k$ and the $c_i$ fixed corresponds to scaling towards the edge of the DSSYK spectrum. In this limit, $\lambda/(1-q)\rightarrow 1$, the upper limit of integration tends to infinity, and the $q$-Gamma functions reduce to ordinary
Gamma functions,
\begin{equation}\label{eqn:jtmeasure}
    \dfrac{1}{|\Gamma_q(2ik)|^2}
    ~ \longrightarrow ~
    \dfrac{1}{|\Gamma(2ik)|^2}
    ~ = ~
    \dfrac{2k\sinh(2\pi k)}{\pi} \, .
\end{equation}
This is the density of states of JT gravity \cite{Berkooz:2018jqr} in our conventions, with integration measure $\dd k/(2\pi)$. Furthermore,
\begin{equation}\label{eqn:jtbrane}
    |\Gamma_q(c_i+ik)|^2
    ~ \longrightarrow ~
    |\Gamma(c_i+ik)|^2
    ~ \eqqcolon ~
    \Psi_{c_i}(k) \, ,
\end{equation}
where $\Psi_{c_i}(k)$ is the wavefunction of an end-of-the-world brane in JT gravity with tension
$c_i-1/2$ \cite{Okuyama:2023byh,Gao:2021uro}.

With these identifications, taking the undeformed limit of the integrand in \eqref{eqn:spectralgamma} gives rise to a product of $N$ end-of-the-world brane wavefunctions integrated against the density of states of JT gravity. We denote the resulting integral by
\begin{equation}\label{eqn:jtintegral}
    \mathcal J_N(\mathbf c)
    ~ \coloneqq ~
    \int_0^\infty
    \dfrac{\dd k}{2\pi}\;
    \dfrac{1}{|\Gamma(2ik)|^2}
    \prod_{i=1}^{N}
    \dfrac{
    |\Gamma(c_i+ik)|^2
    }{
    \Gamma(c_i+c_{i+1})
    }
     \, .
\end{equation}
Rather than assuming that the limit $q\rightarrow 1$ commutes with the energy integral in \eqref{eqn:spectralgamma}, we evaluate \eqref{eqn:jtintegral} directly for $N=3,4$ and $5$, taking $c_i>0$ throughout.

\paragraph{Three and four points.}

At three points, the integral is given by the normalisation of the weight of the continuous dual Hahn polynomials \cite{kls},
\begin{equation}\label{eqn:jtthree}
    \begin{aligned}
        &\int_0^\infty
        \dfrac{\dd k}{2\pi}\;
        \dfrac{
        |\Gamma(c_1+ik)\Gamma(c_2+ik)
        \Gamma(c_3+ik)|^2
        }{
        |\Gamma(2ik)|^2
        }
        \\[4pt]
        &\qquad = ~
        \Gamma(c_1+c_2)
        \Gamma(c_2+c_3)
        \Gamma(c_3+c_1) \, .
    \end{aligned}
\end{equation}
The three Gamma functions on the right-hand side cancel against those associated with the sides of the triangle in \eqref{eqn:jtintegral}. Consequently, $\mathcal J_3=1$, in agreement with $\F_3=1$.

At four points, the corresponding integral is Wilson's integral \cite{Wilson},
\begin{equation}\label{eqn:wilson}
    \int_0^\infty
    \dfrac{\dd k}{2\pi}\;
    \dfrac{
    \prod_{i=1}^{4}|\Gamma(c_i+ik)|^2
    }{
    |\Gamma(2ik)|^2
    }
    ~ = ~
    \dfrac{
    \prod_{i<j}\Gamma(c_i+c_j)
    }{
    \Gamma(c_1+c_2+c_3+c_4)
    } \, .
\end{equation}
The numerator on the right-hand side contains one Gamma function for each pair of vertices of the quadrilateral. Dividing by the four Gamma functions associated with its sides leaves the two factors corresponding to its diagonals. Using $c_1+c_2+c_3+c_4=h_{13}+h_{24}$, we therefore find
\begin{equation}\label{eqn:jtfour}
    \begin{aligned}
        \mathcal J_4(\mathbf c)
        ~ & = ~
        \int_0^\infty
        \dfrac{\dd k}{2\pi}\;
        \dfrac{1}{|\Gamma(2ik)|^2}
        \prod_{i=1}^{4}
        \dfrac{
        |\Gamma(c_i+ik)|^2
        }{
        \Gamma(c_i+c_{i+1})
        }
        \\[5pt]
        ~ & = ~
        \dfrac{
        \Gamma(h_{13})\Gamma(h_{24})
        }{
        \Gamma(h_{13}+h_{24})
        }
        \\[5pt]
        ~ & = ~
        B(h_{13},h_{24}) \, .
    \end{aligned}
\end{equation}
We have thus obtained an integral representation of the Veneziano amplitude \eqref{eqn:venintegral} in terms of four end-of-the-world brane wavefunctions integrated against the density of states of JT gravity.

\paragraph{Five points.}

We now show that an analogous integral representation holds for the five-point amplitude. We will establish the identity
\begin{equation}\label{eqn:jtfive}
    \begin{aligned}
        \mathcal J_5(\mathbf c)
        ~ & = ~
        \int_0^\infty
        \dfrac{\dd k}{2\pi}\;
        \dfrac{1}{|\Gamma(2ik)|^2}
        \prod_{i=1}^{5}
        \dfrac{
        |\Gamma(c_i+ik)|^2
        }{
        \Gamma(c_i+c_{i+1})
        }
        \\[6pt]
        ~ & = ~
        B(h_{13},h_{24})B(h_{14},h_{35})
        \\[4pt]
        &\quad\times
        \sum_{n\geq 0}
        \dfrac{
        (h_{13})_n(h_{14})_n(h_{34})_n
        }{
        n!\,(h_{13}+h_{24})_n
        (h_{14}+h_{35})_n
        } \, ,
    \end{aligned}
\end{equation}
where $h_{ij}=c_i+c_j$. With a single Hamiltonian the combination $h_{34}$ is the exponent of the side $\left(3, 4\right)$,
\begin{equation}
    h_{34}
    ~ = ~
    h_{24}+h_{35}-h_{25}
    ~ = ~
    c_3+c_4 \, .
\end{equation}

Unlike the four-point case, the integral over five brane wavefunctions cannot be evaluated directly using Wilson's integral. Three of the five wavefunctions, together with the density of states of JT gravity, define the orthogonality measure of the continuous dual Hahn polynomials. We may therefore expand the remaining two wavefunctions in this orthogonal basis and
evaluate their overlap.

To this end, let us define the weight
\begin{equation}\label{eqn:hahnweight}
    w(k)
    ~ \coloneqq ~
    \dfrac{
    |\Gamma(c_1+ik)\Gamma(c_3+ik)
    \Gamma(c_4+ik)|^2
    }{
    |\Gamma(2ik)|^2
    } \, ,
\end{equation}
and introduce the notation
\begin{equation}
    \langle f\rangle
    ~ \coloneqq ~
    \int_0^\infty
    \dfrac{\dd k}{2\pi}\;
    w(k)f(k) \, .
\end{equation}
The integral over the five wavefunctions, before dividing by the contributions associated with the sides of the pentagon, is then
$\langle\Psi_{c_2}\Psi_{c_5}\rangle$.

The continuous dual Hahn polynomials associated with this weight are given by \cite{kls}
\begin{equation}\label{eqn:hahn}
    \begin{aligned}
        S_n(k^2)
        ~ \coloneqq ~
        &(c_1+c_3)_n(c_1+c_4)_n
        \\[-1pt]
        &\times
        \sum_{j=0}^{n}
        \dfrac{
        (-n)_j(c_1+ik)_j(c_1-ik)_j
        }{
        j!\,(c_1+c_3)_j(c_1+c_4)_j
        } \, ,
    \end{aligned}
\end{equation}
and satisfy the orthogonality relation
\begin{equation}\label{eqn:hahnorthogonality}
    \begin{aligned}
        \langle S_mS_n\rangle
        ~ = ~
        &\delta_{mn}\,n!\,
        \Gamma(c_1+c_3+n)
        \\[-1pt]
        &\times
        \Gamma(c_1+c_4+n)
        \Gamma(c_3+c_4+n) \, .
    \end{aligned}
\end{equation}

We first compute the overlap of a single brane wavefunction $\Psi_c(k)$ with the polynomial $S_n$. For convenience, let us denote the corresponding four-wavefunction integral by
\begin{equation}\label{eqn:wilsonc}
    \begin{aligned}
        \mathcal W(c)
        ~ & \coloneqq ~
        \langle\Psi_c\rangle
        \\[4pt]
        ~ & = ~
        \dfrac{
        \Gamma(c_1+c_3)
        \Gamma(c_1+c_4)
        \Gamma(c_3+c_4)
        }{
        \Gamma(c_1+c_3+c_4+c)
        }
        \\[-1pt]
        &\qquad\times
        \Gamma(c_1+c)
        \Gamma(c_3+c)
        \Gamma(c_4+c) \, ,
    \end{aligned}
\end{equation}
where we have used Wilson's integral
\eqref{eqn:wilson}.
The advantage of expanding in the continuous dual Hahn polynomials is that each term in \eqref{eqn:hahn} can also be evaluated using
Wilson's integral. Indeed, since
\begin{equation}
    \Gamma(c_1\pm ik)(c_1\pm ik)_j
    ~ = ~
    \Gamma(c_1+j\pm ik) \, ,
\end{equation}
the insertion of $(c_1+ik)_j(c_1-ik)_j$ shifts the parameter
$c_1\rightarrow c_1+j$ in the weight
\eqref{eqn:hahnweight}. Consequently,
\begin{equation}
    \begin{aligned}
        &\big\langle
        \Psi_c(c_1+ik)_j(c_1-ik)_j
        \big\rangle
        \\[4pt]
        &\qquad = ~
        \mathcal W(c)
        \dfrac{
        (c_1+c_3)_j
        (c_1+c_4)_j
        (c_1+c)_j
        }{
        (c_1+c_3+c_4+c)_j
        } \, .
    \end{aligned}
\end{equation}
Substituting this expression into \eqref{eqn:hahn}, we obtain
\begin{equation}
    \begin{aligned}
        \langle\Psi_c S_n\rangle
        ~ = ~
        &\mathcal W(c)
        (c_1+c_3)_n(c_1+c_4)_n
        \\[-1pt]
        &\times
        \sum_{j=0}^{n}
        \dfrac{
        (-n)_j(c_1+c)_j
        }{
        j!\,(c_1+c_3+c_4+c)_j
        } \, .
    \end{aligned}
\end{equation}
The remaining sum is a terminating hypergeometric series, which can be evaluated using the Chu--Vandermonde identity,
\begin{equation}
    \sum_{j=0}^{n}
    \dfrac{(-n)_j(a)_j}{j!\,(b)_j}
    ~ = ~
    \dfrac{(b-a)_n}{(b)_n} \, .
\end{equation}
We thus arrive at a closed-form expression for the overlap of a brane wavefunction with the $n$-th continuous dual Hahn polynomial,
\begin{equation}\label{eqn:hahnstep}
    \langle\Psi_c S_n\rangle
    ~ = ~
    \mathcal W(c)
    \dfrac{
    (c_1+c_3)_n
    (c_1+c_4)_n
    (c_3+c_4)_n
    }{
    (c_1+c_3+c_4+c)_n
    } \, .
\end{equation}

The polynomials $S_n$ form a complete orthogonal basis in the space of functions that are square-integrable with respect to the weight
$w(k)$.\footnote{The weight decays as $\e^{-\pi k}$ times a power of $k$, so that its moments $s_n$ in the variable $k^2$ grow as $(2n)!/\pi^{2n}$ times a power of $n$. Consequently,
$\sum_n s_n^{-1/(2n)}$ diverges, satisfying Carleman's condition for the moment problem on the half-line. The moment problem is therefore
determinate, and the polynomials are dense.} Since both $\Psi_{c_2}$ and $\Psi_{c_5}$ belong to this space, we may expand them in this basis and use orthogonality to write
\begin{equation}\label{eqn:hahnexpansion}
    \langle\Psi_{c_2}\Psi_{c_5}\rangle
    ~ = ~
    \sum_{n\geq 0}
    \dfrac{
    \langle\Psi_{c_2}S_n\rangle
    \langle\Psi_{c_5}S_n\rangle
    }{
    \langle S_n^2\rangle
    } \, .
\end{equation}
Substituting \eqref{eqn:hahnorthogonality} and \eqref{eqn:hahnstep} into this expression gives
\begin{equation}\label{eqn:hahnresult}
    \begin{aligned}
        \langle\Psi_{c_2}\Psi_{c_5}\rangle
        ~ = ~
        &\dfrac{
        \mathcal W(c_2)\mathcal W(c_5)
        }{
        \Gamma(h_{13})
        \Gamma(h_{14})
        \Gamma(h_{34})
        }
        \\[4pt]
        &\times
        \sum_{n\geq 0}
        \dfrac{
        (h_{13})_n(h_{14})_n(h_{34})_n
        }{
        n!\,(h_{13}+h_{24})_n
        (h_{14}+h_{35})_n
        } \, ,
    \end{aligned}
\end{equation}
where we have used
\begin{equation}
    \begin{aligned}
        c_1+c_2+c_3+c_4
        ~ & = ~ h_{13}+h_{24} \, ,
        \\
        c_1+c_3+c_4+c_5
        ~ & = ~ h_{14}+h_{35} \, .
    \end{aligned}
\end{equation}
Finally, using the explicit expression for $\mathcal W(c)$ in \eqref{eqn:wilsonc}, the prefactor of the sum can be written as
\begin{equation}
    \begin{aligned}
        &\dfrac{
        \mathcal W(c_2)\mathcal W(c_5)
        }{
        \Gamma(h_{13})
        \Gamma(h_{14})
        \Gamma(h_{34})
        }
        \\[4pt]
        &\qquad = ~
        B(h_{13},h_{24})B(h_{14},h_{35})
        \prod_{i=1}^{5}\Gamma(c_i+c_{i+1}) \, .
    \end{aligned}
\end{equation}
Dividing by the five Gamma functions associated with the sides of the pentagon therefore establishes \eqref{eqn:jtfive}. We have thus recovered the Bardak\c{c}{\i}--Ruegg amplitude directly from
the integral over the density of states of JT gravity.

The summation index $n$ of the five-point series thus has two origins. In the chord sum it is the index that Heine's transformation \eqref{eqn:heine} introduces in place of the multiplicity $m_{14}$. In the integral over the energy it labels the continuous dual Hahn polynomials, which are orthogonal with respect to the density of states of JT gravity times three of the five brane wavefunctions.

\paragraph{Interpretation.}

The identities \eqref{eqn:jtfour} and
\eqref{eqn:jtfive} establish that the Veneziano and Bardak\c{c}{\i}--Ruegg amplitudes admit a common spectral representation in terms of end-of-the-world branes in JT gravity. Denoting the density of states, in our conventions, by
\begin{equation}
    \rho_{\rm JT}(k)
    ~ \coloneqq ~
    \dfrac{1}{2\pi|\Gamma(2ik)|^2}
    ~ = ~
    \dfrac{k\sinh(2\pi k)}{\pi^2} \, ,
\end{equation}
we may summarise our results, with $h_{ij} = c_i + c_j$ and the amplitudes of \eqref{eqn:venintegral} and \eqref{eqn:brintegral}, as
\begin{equation}\label{eqn:JTstring}
    \begin{aligned}
        &\int_0^\infty \dd k\;
        \rho_{\rm JT}(k)
        \prod_{i=1}^{N}
        \dfrac{\Psi_{c_i}(k)}
        {\Gamma(c_i+c_{i+1})}
        ~ = ~
        \begin{cases}
            1 \, ,
            & N=3 \, ,
            \\[4pt]
            \mathcal A_{\rm Veneziano} \, ,
            & N=4 \, ,
            \\[4pt]
            \mathcal A_{\rm BR} \, ,
            & N=5 \, .
        \end{cases}
    \end{aligned}
\end{equation}

In this representation, each vertex of the $N$-gon is associated with a brane wavefunction, while each side contributes an inverse Gamma function. The latter comes from the chords between adjacent intervals. It is the inverse of the function of two intervals, normalised as in \eqref{eqn:spectralgamma}, in the limit $q \rightarrow 1$,
\begin{equation}
    \dfrac{(1-q)^{1-h}\Pq}
    {(q^h;q)_\infty}
    ~ = ~
    \Gamma_q(h)
    ~ \longrightarrow ~
    \Gamma(h) \, .
\end{equation}
Thus, the division by the contributions of adjacent intervals in the original chord diagram description translates directly into the
normalisation of the product of brane wavefunctions in the JT spectral representation.

The integrals above converge for $c_i>0$, in which case all $h_{ij}=c_i+c_j$ are positive and the corresponding Mandelstam invariants lie below the lowest poles. The poles at $h_d=-r$ are reached by analytic continuation in the $c_i$, as in \secref{sec:polesources}.

 While the spectral representation \eqref{eqn:spectralgamma} holds at arbitrary multiplicity for $0<q<1$, we have not evaluated
the corresponding JT integral \eqref{eqn:jtintegral} for $N\geq 6$. Furthermore, at five points we have not established that the
limit $q\rightarrow 1$ commutes with either the infinite sum in \eqref{eqn:brlimit} or the energy integral in \eqref{eqn:spectralgamma}. At three and four points, both sides of
\eqref{eqn:spectralgamma} are known in closed form for arbitrary $q$, and no such interchange is required. The five-point identity \eqref{eqn:jtfive} has been established directly
at $q=1$, independently of either limiting procedure.


\section{Outlook}\label{sec:outlook}

The identification of the BCR amplitudes with traces in the double-scaled SYK model raises interesting questions on both sides. Here, we end with some of these questions.

The first is the amplitude with an accumulating spectrum for more than four particles. For $N \geq 5$ the function $\F_N$ has its poles at the masses \eqref{eqn:lessmasses} once its variables are inverted as in \eqref{eqn:lessinvert}, and it factorises on the lowest pole of every channel. What is missing is the analogue of the factor $q^{h_{13}h_{24}}$ in \eqref{eqn:lessF}, without which the coefficients of the higher poles are not polynomials in the invariants. At four points this factor is the weight of the crossing of two chords that belong to two additional operators, and the invariants are carried by the numbers of fermions in these operators, \eqref{eqn:mattertrace}. It is natural to ask whether traces with more operators of this kind give the amplitudes for more particles. If they do, the unitarity of an amplitude with this spectrum, which has so far been studied at four points only \cite{Figueroa:2022onw, Chakravarty:2022vrp, Bhardwaj:2022lbz, Jepsen:2023sia}, could be examined at every multiplicity.

The second concerns the states that are exchanged. We have computed the coefficient of every pole, \eqref{eqn:polecoef}, but only at the lowest pole have we written it as a product of two amplitudes, \eqref{eqn:factor}. At the level $r$ the coefficient is a sum over the configurations in which at most $r$ chords cross the channel. To exhibit factorisation it has to be written as a sum over intermediate states of products of two amplitudes in which these states are external. The operator formalism of the BCR amplitudes provides such states, and it is built on oscillators with the commutation relation of the chord operators \cite{Coon:1972te, Yu:1972fz, Baker:1972zv}. One would like to identify its states and vertices with states and operators of the model. The chords that cross a channel join different pairs of insertions, so that this requires the Hilbert space of chords of several kinds, about which little is known \cite{Berkooz:2024lgq}. Rules for loop diagrams of the BCR amplitudes were proposed as well \cite{Baker:1971jr}, and we do not know which quantity of the model, if any, corresponds to a loop.

The third is the gravitational description. A geometry with $N$ branes whose path integral is the integral \eqref{eqn:bulk} has not been found. The limit $q \rightarrow 1$ may be the right place to look for one. In JT gravity the path integral with end-of-the-world branes has been studied in \cite{Gao:2021uro}, and the quantity that a geometry with four branes would have to reproduce is the Veneziano amplitude in the form \eqref{eqn:jtfour}. For the several operators that are needed from six points on, a bulk meaning of their overlaps has to be found first.

The fourth concerns the string. In the limit $q \rightarrow 1$ we have recovered the Veneziano amplitude and, term by term, the five-point amplitude of the open string, and the limit of the $N$-point amplitude is treated in a separate paper \cite{GS2027}. At $q = 1$ the amplitude has two representations of a different nature: an integral over the positions of the particles on the boundary of the worldsheet, as in \eqref{eqn:brintegral}, and an integral over the energy of JT gravity with branes, as in \eqref{eqn:jtfive}. We do not know of a direct relation between the two. For $q < 1$ the amplitudes are sums over chords, and no integral over a worldsheet is known. It would be interesting to know whether the chord diagrams can be related to a worldsheet in this case.

A further question is what plays the role of the momenta. In the trace \eqref{eqn:gramBCR} the channel variable of a diagonal is $a_{ij} = t^2\,v_i\cdot v_j = t^2\big(1 - \tfrac{1}{2}\left|v_i - v_j\right|^2\big)$, which is linear in the squared distance between two unit vectors. The variable \eqref{eqn:mand} is linear in the invariant $s_d$ in the same way, and $s_d$ is, up to a sign, the squared distance between two of the points $x_i$ defined by $p_i = x_{i+1} - x_i$. The vectors of coefficients of the SYK operators thus enter the trace as the points $x_i$ enter the amplitude, at spacelike separations. It would be interesting to know if this is more than a formal correspondence.

The last question is whether the amplitudes of this family have a single origin. At four points the function \eqref{eqn:four} is also the half-index of a supersymmetric gauge theory in three dimensions \cite{Ambrosino:2026ddt}. In that description $q$ is the fugacity of the rotations, the number of chords in a channel is the charge of a monopole or the number of vortices, the two channel variables are fugacities of global symmetries, and the symmetry between the channels is the mirror symmetry that exchanges them. The same half-index is a partition function of the open topological string, whose coupling fixes $q$ \cite{Ambrosino:2026ddt}. The double-scaled SYK model, in turn, belongs to a triality with a Chern--Simons theory with the gauge group $SL(2, \mathbb{C})$ and with the Schur half-indices of a gauge theory in four dimensions \cite{Gaiotto:2024kze}. The symmetry between the channels therefore has three explanations: the cyclicity of the trace, mirror symmetry and, at $Q = 1$, the conformal symmetry of the worldsheet. One would like to know whether there is one theory from which these descend, and in which the traces of several SYK operators, which give the amplitudes for any number of particles, can be computed. The topological string and Chern--Simons theory are where one would look for it. If it exists, the BCR amplitudes belong to a string theory after all, although to a topological one, and the parameter that deforms the Veneziano amplitude is fixed by its coupling.

\section*{Acknowledgements}
We are supported by the Delta-Institute for Theoretical Physics (D-ITP) that is funded by the Dutch Ministry of Education, Culture and Science (OCW).

\bibliography{references}

\end{document}